\documentclass[12pt]{article}

\usepackage{amsmath,amssymb,amsthm,mathtools,bm,bbm,mathrsfs}
\usepackage{array,booktabs,makecell,multirow}
\usepackage{algorithm}
\usepackage[noend]{algpseudocode}
\usepackage{natbib}
\usepackage{url}
\setcitestyle{aysep={}}
\usepackage[dvipsnames]{xcolor}
\usepackage[colorlinks=true,allcolors=blue]{hyperref}
\usepackage{graphicx}
\usepackage{setspace}
\usepackage{float}
\usepackage[top=0.9in,bottom=0.9in,left=1.0in,right=1.0in]{geometry}
\usepackage[labelsep=period,justification=centering,singlelinecheck=false]{caption}
\usepackage{subcaption}
\usepackage[hang,flushmargin]{footmisc}
\usepackage{authblk}
\usepackage{titlesec}
\titlelabel{\thetitle.\ }
\usepackage{enumitem}
\usepackage{microtype}
\usepackage{pdflscape}
\usepackage{placeins}

\allowdisplaybreaks
\numberwithin{equation}{section}
\newtheorem{theorem}{Theorem}
\newtheorem{lemma}{Lemma}
\newtheorem{proposition}{Proposition}
\newtheorem{corollary}{Corollary}
\newtheorem{remark}{Remark}

\newtheorem{assumption}{Assumption}

\makeatletter
\newcommand{\appendixnumbering}{%
  \numberwithin{equation}{section}%
  \numberwithin{theorem}{section}%
  \@for\@tempa:=lemma,proposition,corollary,remark,definition\do{%
    \expandafter\let\csname c@\@tempa\endcsname\c@theorem
    \expandafter\def\csname the\@tempa\endcsname{\thetheorem}%
    \expandafter\def\csname theH\@tempa\endcsname{\theHtheorem}%
  }%
}
\makeatother

\newcommand{\E}{\mathbb E}
\newcommand{\R}{\mathbb R}
\newcommand{\1}{\mathbbm 1}
\newcommand{\norm}[1]{\left\lVert #1\right\rVert}
\newcommand{\abs}[1]{\left\lvert #1\right\rvert}
\newcommand{\op}{\mathrm{op}}

\newcommand{\eps}{\varepsilon}

\newcommand{\Sphere}{\mathbb S}
\newcommand{\Proj}[1]{P_{#1}}
\newcommand{\Retr}{\mathsf R}
\newcommand{\Tinv}{\mathcal J}
\newcommand{\Var}{\operatorname{Var}}
\newcommand{\Cov}{\operatorname{Cov}}

\title{SS-BGD: A Sphere Sieve Batch Gradient Descent Algorithm for Selective-Labels Models\footnote{An earlier version of this paper was circulated under the title ``Inference on High Dimensional Selective Labeling Models''. We are thankful to a Co-Editor, the Associate Editor, and three anonymous referees for their careful reading and constructive comments, which have substantially improved the paper. We are also grateful to Xiaohong Chen and seminar participants at Arizona, Boston University,    Cal Polytechnic, Cal Tech, Georgia, Georgia State, the Montreal Econometrics Series, U Penn, UCLA, and Washington University for helpful comments and discussions.}}
\author[1]{Shakeeb Khan}
\author[2]{Elie Tamer}
\author[3]{Qingsong Yao}
\affil[1]{Department of Economics, Boston College}
\affil[2]{Department of Economics, Harvard University}
\affil[3]{Department of Economics, Louisiana State University}
\date{First Version: Oct 2024. This Version: Dec 2026}
\begin{document}
\maketitle
\vskip -.5in

{\footnotesize\singlespace
\begin{center}
    {\bfseries Abstract} 
\end{center}

\noindent 
We study semiparametric estimation of selective-labels models, in which a
binary outcome is observed only for the individuals selected by an
earlier binary decision and the joint distribution of the unobserved
individual shocks is left unspecified. We propose a {\it sphere sieve batch
gradient descent algorithm} (SS-BGD) that estimates the selection and
outcome index coefficients by iterating on the unit sphere based on a
novel profiled moment. The profiled moment is orthogonal to the direction
at which it is evaluated and has a negative inner product with the true
direction, so each update increases the alignment with the truth. In each
iteration, the unknown nonparametric components of the profiled moment
are approximated by the method of sieves, and the iteration requires only one
sieve least-squares regression and  elementary matrix products and
subtractions, so no optimization solver is used at any
step. We show that the population iteration enters a neighborhood of the
truth from any starting direction in a fixed region and contracts there,
that the sample iterates are $\sqrt{n}$-consistent and asymptotically
normal, including the correction for the generated selection index, and
that a plug-in covariance estimator requiring one extra projection per
equation is consistent. In simulations with fifty regressors per equation
and nonnormal disturbances, the estimator removes the second-stage bias of
 parametric procedures such as  two-step nonlinear least squares and joint maximum
likelihood estimators, and furthermore, the plug-in intervals have coverage close to
the nominal level. In an application using data from
the Stanford Open Policing Project that involved $2.6$ million police stops , both equations are estimated in close to
two minutes in total using our proposed algorithm.


}

\newpage
\normalsize

\section{Introduction}\label{sec:introduction}

In many empirical settings a binary outcome is observed only when an earlier
decision allows it to be observed. A judge's bail release decision determines
whether pretrial misconduct can be observed, a physician's testing
decision determines whether a diagnosis is recorded, and a police
officer's search decision determines whether contraband can be
discovered. The machine-learning literature calls this the
\emph{selective-labels problem}
\citep{lakkarujuetal2017,kleinbergetal,asheshsl,liu2026identification}.
Econometrically, it is a sample-selection problem \citep{gronau,heckman1974} in
which both the selection decision and the latent outcome are binary.

Formally, the selective-labels model is defined as 
\begin{align}
 &D_i=\1\{Z_i^{\top}\delta_0-U_i\geq0\},\label{sel_eq}\\
 &Y_i^*=\1\{X_i^{\top}\beta_0-V_i\geq0\},\qquad Y_i=D_i\,Y_i^*.\label{out_eq}
\end{align}
$D_i$ is the selection indicator, equal to one if individual $i$ is
selected and to zero otherwise; $Y_i^*$ is the binary latent outcome of
interest; and $Y_i$ is the observed outcome, which coincides with $Y_i^*$
when $D_i=1$ and is set to zero when $D_i=0$, in which case $Y_i^*$ is
not observed. $Z_i\in\R^{p_Z}$ and $X_i\in\R^{p_X}$ are the regressors
of the selection and outcome equations, which may share components, and
$\delta_0$ and $\beta_0$ are the corresponding true coefficient vectors. The
random shocks $U_i$ and $V_i$ are unobserved and are independent of $(Z_i,X_i)$, and their
joint distribution is left unspecified. Only the directions of
$\delta_0$ and $\beta_0$ are identified, so we normalize both parameters to the unit spheres, i.e., 
$\norm{\delta_0}=\norm{\beta_0}=1$; intercepts are absorbed by the
distributions of the disturbances. The econometrician observes a random
sample $\{(Z_i,X_i,D_i,Y_i)\}_{i=1}^n$. 

To see the sample-selection nature of this model, write $A_{0i}=Z_i^{\top}\delta_0$
and $B_{0i}=X_i^{\top}\beta_0$. Then 
\begin{align}
 &\mathbb{P}(D_i=1\mid Z_i,X_i)=F_0(A_{0i}),\\
 &\mathbb{P}(Y_i^*=1\mid Z_i,X_i,D_i=1)
 =F_{U,V}(A_{0i},B_{0i})/F_0(A_{0i})
 =G_0(A_{0i},B_{0i}),
\end{align}
where $F_0$ is the marginal distribution function of $U_i$ and $F_{U,V}$
is the joint distribution function of $(U_i,V_i)$. Unless $U_i$ and
$V_i$ are independent, $G_0$ depends on the selection index $A_{0i}$ as
well as on $B_{0i}$. This dependence is what a selection correction accounts for, and
ignoring it can produce selection bias
\citep{heckman1974,ahn1993,abhausmankhan}.

This paper studies semiparametric estimation of
\eqref{sel_eq} and  \eqref{out_eq} with $F_0$ and $G_0$ unknown. A
standard method is to approximate the unknown marginal and joint distribution functions by the method of sieves
\citep{chen2007large} or kernel estimation \citep{ichimura2010characterization}, and to optimize a plug-in least-squares or likelihood
criterion.
The main difficulty associated with this plug-in M-estimation approach is that the resulting criterion is nonconvex in the index parameters, and its
global optimization is computationally demanding or even infeasible when
$p_Z$ and $p_X$ are large \citep*{khanetal2021}.

The main contribution of this paper is that we propose a computationally efficient algorithm for this selective-labels model that uses no optimization solver. Starting from
initial directions, the estimates of $\delta_0$ and $\beta_0$ are updated
iteratively until a stopping rule is satisfied. Each update consists of one least-squares projection followed by elementary matrix products and subtractions, so an iteration requires no more than one linear regression, making the algorithm  scalable to samples with millions of observations and dozens of regressors. In the simulations of
\autoref{sec:simulation}, with 50 regressors in each equation
and  50,000 observations, the estimation of both equations
takes around 30 seconds in total; in the application of \autoref{sec:application}, with
$2.6$ million observations, the two stages take $72$ and $58$ seconds respectively.

The core of the algorithm is a novel \textit{profiled moment function}: a vector-valued
function of a candidate direction built from the conditional means of
the response and the regressors given a  candidate index, which
under a mild variation condition vanishes only at the true direction or
its negative so that the direction is identified up to sign. We show that the profiled moment is orthogonal to the
direction at which it is evaluated, and  its inner product with the
true direction is the negative of an expected conditional covariance. At the direction other than the truth, the inner product is strictly negative under some positive conditional variation condition; see \autoref{prop:cov_geometry} for more details. Consequently, subtracting the
profiled moment multiplied by a fixed step size from the current direction and normalizing back to the sphere  
strictly increases the alignment with the truth. In particular, the population
iteration started in a fixed region around the truth stays in the region,
enters a neighborhood of the truth in finitely many steps, and contracts
there. 
The conditional mean function of the outcome in the profiled moment is
estimated by sieve least squares, whose coefficients are available in
closed form by least squares projection. The normal  equations of the fit residualize the
regressors automatically, so sieve estimation of the conditional means of the regressors is not needed, which is a crucial computational feature of the algorithm. Under uniform sieve-approximation conditions, we
show that the estimators produced by the sample iteration are
$\sqrt{n}$-consistent and asymptotically normal, and we provide a plug-in
covariance estimator that only requires one additional least-squares projection
per stage. 
Our  algorithm is a  batch gradient-descent-type iteration. Each update moves the current direction against the sample profiled moment and renormalizes, and the negative of the population profiled moment is a descent direction for the misalignment with the truth. Consequently, we call the new algorithm the \textit{sphere sieve batch gradient descent} (SS-BGD). 

This paper contributes to several strands of literature. First, it
contributes to the sample-selection literature that begins with
\citet{gronau} and \citet{heckman1974}; semiparametric and nonparametric
treatments include \citet{ahn1993}, \citet{neweyetal}, \citet{neweyej},
\citet{lewbel2007endogenous}, \citet{abhausmankhan}, and \citet{klein2015estimation}. Selective-labels settings arise in pretrial
release \citep{lakkarujuetal2017,arnold2018racial,kleinbergetal,rambachan2024identifying}
and in medical testing \citep{chan2022selection,mullainathan2022diagnosing};
our contribution to this literature is a scalable estimator that corrects
for selection in the selective-labels model without specifying the joint
distribution of the disturbances. Since the first stage of the algorithm
estimates a semiparametric binary-choice model, the paper also adds to
that literature \citep{manski1975maximum,han1987non,powell1989semiparametric,ichimura1993semiparametric,klein1993efficient};
see \citet{khanetal2021} for a more detailed review.
 
This paper also contributes to a recent and growing literature on
algorithm-based estimation of econometric models. As large data sets
become more frequently available, conventional estimation strategies that optimize a
criterion function over the full sample become computationally
burdensome or infeasible, and estimators are instead constructed by
iteration. \citet{chen2025sgmm} and \citet{chen2025slim} consider online
estimation of linear and nonlinear GMM models; \citet{lee2026sauss}
propose an online algorithm for limited dependent variable models whose
criterion must be evaluated by simulation; \citet{fan2026iterative} study
iterative estimation of multinomial regression models. The closest works to ours are \citet*{khanetal2021} and \citet*{chen2026fast}.
\citet{khanetal2021} estimate semiparametric monotone index models by batch
gradient descent. \citet{chen2026fast} develop a framework for fast online
inference on semiparametric models, with the monotone index model as the leading
case: the estimators are averages of online iterates computed in one pass over
the data, and inference is conducted by random scaling. \citet{chen2026fast}'s algorithm is
designed for data that arrive sequentially, whereas ours is a batch procedure in which every iteration uses
the full sample. Two features further  distinguish our approach from both papers.
First, the updates in \citet{khanetal2021} and the second-phase updates in
\citet{chen2026fast} are gradient steps on a loss function, whereas we treat the
update direction as a profiled moment function that need not be the gradient of
any criterion. Our convergence argument only uses the fact that the moment is
orthogonal to the current direction and has a negative inner product with
the true direction. Second, we normalize the parameters to the unit
sphere in every update, so that no coefficient has to
be fixed in advance to resolve the scale indeterminacy of the index.
Since every iterate is a unit direction, the convergence analysis takes
place on a fixed compact set. 

The remainder of the paper is arranged as follows. \autoref{sec:model_algorithm} presents the model and algorithms. \autoref{sec:theory} develops population and sample self-mapping, finite entry, local contraction, statistical rates, and asymptotic linearity. \autoref{sec:inference} gives feasible covariance estimation and Wald inference. \autoref{sec:simulation} reports the Monte Carlo design and results; \autoref{sec:application} presents the empirical application. \autoref{sec:conclusion} concludes. The appendices provide the proofs.

\section{The Model and Proposed Algorithm}\label{sec:model_algorithm}\label{sec:model}

\subsection{The semiparametric selective-labels model}\label{sec:dgp}

Let the observed data be i.i.d. copies of $
W_i=(D_i,Y_i,Z_i,X_i)$ with $Y_i=D_iY_i^*,
$ 
where $D_i$ and $Y_i^*$ are generated by \eqref{sel_eq} and \eqref{out_eq}.
The vectors $Z_i\in\R^{p_Z}$ and $X_i\in\R^{p_X}$ may contain common and
equation-specific regressors.  The dimensions $p_Z$ and $p_X$ are fixed 
integers.  Identification of the outcome direction requires conditional
regressor variation, as discussed in \autoref{sec:2.1.2} and \autoref{sec:theory}. 

For any $p\ge2$, define the unit sphere in $\R^p$ as 
\begin{equation}
 \Sphere^{p-1}=\{\theta\in\R^p:\norm\theta=1\}.
 \label{eq:sphere_definition}
\end{equation}
We normalize the two coefficient vectors in the selection and outcome equations by
\begin{equation}
 \delta_0\in\mathbb{S}^{p_Z-1},
 \qquad
 \beta_0\in\mathbb{S}^{p_X-1}.
 \label{eq:sphere_normalization}
\end{equation}
Suppose $(U_i,V_i)$ is independent of $(Z_i,X_i)$.  Define $
 A_{0i}=Z_i^{\top}\delta_0$ and $ B_{0i}=X_i^{\top}\beta_0.$ 
Recall that $(U_i,V_i)$ has joint CDF $F_{U,V}$ and $U_i$ has marginal CDF $F_U$, both of which are unknown. Writing $F_0=F_U$, independence gives
\begin{align}
 &\mathbb{P}(D_i=1| Z_i,X_i)
 =F_0(A_{0i}),\\
 &\mathbb{P}(Y_i^*=1| Z_i,X_i,D_i=1)
 =G_0(A_{0i},B_{0i})
 =F_{U,V}(A_{0i},B_{0i})/F_0(A_{0i}).
\end{align}
The link $F_0$ is nondecreasing, and the selected-response surface $G_0$ is
increasing in its second argument whenever the joint disturbance density is
positive on the relevant support since for any fixed $a$, $F_{U,V}(a,\cdot)$ is a nondecreasing function.  These monotonicity properties motivate the updates in our algorithm for estimating $\delta_0$ and $\beta_0$. 

\subsubsection{Normalization and sphere geometry}

For any vector $\theta$, define $p_{\theta}$ as its dimension. For $\theta\in\Sphere^{p_\theta-1}$, define
\begin{equation}\label{tangent_space}
 \mathcal T_\theta
 :=\{h\in\R^{p_\theta}:\theta^{\top}h=0\},
 \qquad
 \Proj{\theta}:=I_{p_\theta}-\theta\theta^{\top}.
\end{equation}
Here, $\mathcal T_\theta$ is the tangent space of the unit sphere at
$\theta$, and $\Proj{\theta}$ is the orthogonal projector onto
$\mathcal T_\theta$. In particular, for any vector $v\in\mathbb{R}^{p_{\theta}}$, there exists a unique pair $v_1, v_2\in\mathbb{R}^{p_{\theta}}$ such that $v = v_1 + v_2$, $v_1 = c\theta$ for some $c\in \mathbb{R}$, $v_2^{\top}\theta = 0$, and $v_2 = P_{\theta}v$. 

For a nonzero vector $x$, define the sphere retraction
\begin{equation}
 \Retr(x)=\frac{x}{\norm x}.
 \label{eq:sphere_retraction}
\end{equation}
\subsubsection{Population profiled moments and identification}
\label{sec:2.1.2}

For $\delta\in\Sphere^{p_Z-1}$, define $
 A_i(\delta)=Z_i^{\top}\delta$ and $
 F(a;\delta)=\E[D_i| A_i(\delta)=a]$. For $\beta\in\Sphere^{p_X-1}$, define $
 B_i(\beta)=X_i^{\top}\beta$ and $
 G(a,b;\beta)
 =\E[Y_i| D_i=1,A_{0i}=a,B_i(\beta)=b]$.  Also define   $
 \mu_1(a;\delta)
 =\E[Z_i| A_i(\delta)=a]$ and $
 \mu_2(a,b;\beta)
 =\E[X_i| D_i=1,A_{0i}=a,B_i(\beta)=b].$ 
  The \textit{population profiled moments} of the first- and  second-stage updates  are defined as  
\begin{equation}
 M_1(\delta)
 =\E\!\left[(Z_i - \mu_1(A_i(\delta);\delta))(F(A_i(\delta);\delta)-D_i)\right],
 \label{eq:population_delta_moment}
\end{equation}
 and
\begin{equation}
 M_2(\beta)
 =\E\!\left[
 (X_i-\mu_2(A_{0i},B_i(\beta);\beta))(G(A_{0i},B_i(\beta);\beta)-Y_i)
 | D_i=1
 \right].
 \label{eq:population_beta_moment}
\end{equation}
The next proposition describes the geometric properties of the profiled moments. 
\begin{proposition}\label{prop:cov_geometry}
Suppose that $\mathbb{P}(D_i=1)>0$, $\E\norm{Z_i}^2<\infty$, and
$\E[\norm{X_i}^2| D_i=1]<\infty$. For every $\delta\in\Sphere^{p_Z-1}$ and
$\beta\in\Sphere^{p_X-1}$, the following results hold
\begin{align}
 \delta^{\top}M_1(\delta)
 &=0,
 \label{eq:delta_tangent}\\
 \delta_0^{\top}M_1(\delta)
 &=-\E\!\left[
 \Cov\!\left(A_{0i},F_0(A_{0i})| A_i(\delta)\right)
 \right]
 \leq 0,
 \label{eq:delta_cov_identity}\\
 \beta^{\top}M_2(\beta)
 &=0,
 \label{eq:beta_tangent}\\
 \beta_0^{\top}M_2(\beta)
 &=-\E\!\left[
 \Cov\!\left(
 B_{0i},G_0(A_{0i},B_{0i})
 | D_i=1,A_{0i},B_i(\beta)
 \right)|\, D_i=1
 \right]
 \leq 0.
 \label{eq:beta_cov_identity}
\end{align}
Moreover, we have that 
\begin{align}
 \delta_0^{\top}M_1(\delta)<0
 &\Longleftrightarrow
 \E\!\left[\Var(F_0(A_{0i})\mid A_i(\delta))\right]>0,
 \label{eq:delta_strict_cov}\\
 \beta_0^{\top}M_2(\beta)<0
 &\Longleftrightarrow
 \E\!\left[\Var\!\left(G_0(A_{0i},B_{0i})
 \mid D_i=1,A_{0i},B_i(\beta)\right)\mid D_i=1\right]>0.
 \label{eq:beta_strict_cov}
\end{align}
The profiled moments also satisfy
\begin{align}
& M_1(-\delta)=M_1(\delta), \ 
  M_1(\delta_0)=M_1(-\delta_0)=0,
 \label{eq:selection_antipodal_moment}\\
& M_2(-\beta)=M_2(\beta), \ 
  M_2(\beta_0)=M_2(-\beta_0)=0.
 \label{eq:outcome_antipodal_moment}
\end{align}
\end{proposition}
\begin{remark}
    (\ref{eq:delta_tangent})--(\ref{eq:beta_cov_identity}) show that the profiled moment is orthogonal to the direction at which the moment is evaluated, while its inner product with the true direction is the negative of an expected conditional covariance. Monotonicity of $F_0$ and  $G_0$ in its second argument makes the covariance nonnegative; it is also strictly positive  if and only if conditioning on the candidate index leaves some additional variation in the true response probability, as stated in (\ref{eq:delta_strict_cov}) and (\ref{eq:beta_strict_cov}). Finally, the profiled moments cannot identify the sign of the parameter because they are invariant to a sign flip of the input parameter. Consequently, given strict conditional variation, the true parameters $\delta_0$ and $\beta_0$ can be identified based on the profiled moments  over any subsets of the unit spheres that exclude $-\delta_0$ and $-\beta_0$.  Our initial value assumption described below will make this point clear. 
\end{remark}

\subsection{Legendre polynomials and transformed indices}

The conditional-covariance inequalities in \autoref{prop:cov_geometry} motivate updates based on sample analogues of $M_1$ and $M_2$. However, the conditional mean functions $F(a;\delta)$, $\mu_1(a;\delta)$,  $G(a, b;\beta)$, and $\mu_2(a,b;\beta)$ are   unknown. We propose to approximate them using Legendre polynomials on $[-1,1]$. To use this common domain $[-1,1]$ without adapting to the scale of index, define the invertible transformation
\begin{equation}
 t(x)=\frac{2}{\pi}\arctan(x)\in(-1,1),
 \qquad
 t'(x)=\frac{2}{\pi(1+x^2)}.
 \label{eq:arctan_compactification}
\end{equation}
A function $h(u)$ with arbitrary support can be written as
$h(u) = h(t^{-1}(t(u)))$ for $t(u)\in(-1,1)$ and, under the smooth extension conditions in
 \autoref{sec:theory}, $h(t^{-1}(\cdot))$ can be approximated by polynomials on $[-1,1]$.  The same
transformation is used in both stages, and no observation is trimmed.

Let $L_j$ denote the $j$-th Legendre polynomial on $[-1,1]$, with
$L_0(u)=1$, $L_1(u)=u$, and $
 jL_j(u)=(2j-1)uL_{j-1}(u)-(j-1)L_{j-2}(u),  j\ge2.$ 
Define the normalized Legendre polynomial as 
\begin{equation}
 \ell_j(u)=\sqrt{\frac{2j+1}{2}}L_j(u),
 \qquad -1\le u\le1,
 \label{eq:normalized_legendre}
\end{equation}
so that
$\int_{-1}^1\ell_j(u)\ell_k(u)\,du=\1\{j=k\}$.  Write
\begin{equation}
 p_{1,q}(u)=\{\ell_0(u),\ldots,\ell_q(u)\}^{\top},
 \qquad
 p_{2,q}(u,v)=p_{1,q}(u)\otimes p_{1,q}(v).
 \label{eq:tensor_basis}
\end{equation}
 \autoref{app:legendre} establishes
\begin{equation}
 \sup_{u,v}\norm{p_{2,q}(u,v)}\lesssim q^2,
 \quad
 \sup_{u,v}\norm{\nabla p_{2,q}(u,v)}\lesssim q^4,
 \quad
 \sup_{u,v}\norm{\nabla^2p_{2,q}(u,v)}\lesssim q^6.
 \label{eq:legendre_envelopes}
\end{equation}
The analogous univariate bounds are $O(q)$, $O(q^3)$, and
$O(q^5)$.

\subsection{First-stage SS-BGD estimation}
\label{sec:first_step}\label{sec:estimation}

Let $q_{1n}$ be the first-stage sieve order.  For
$\delta\in\Sphere^{p_Z-1}$, define
\begin{align}
 \widehat\Gamma_{1,n}(\delta)
 &=\frac1n\sum_{i=1}^n
 p_{1,q_{1n}}(t(A_i(\delta)))
 p_{1,q_{1n}}(t(A_i(\delta)))^{\top},
 \label{eq:first_gram}\\
 \widehat\pi_{1,n}(\delta)
 &=\widehat\Gamma_{1,n}(\delta)^{-1}
 \frac1n\sum_{i=1}^n
 p_{1,q_{1n}}(t(A_i(\delta)))D_i,
 \label{eq:first_coeff}\\
 \widehat F_n(a;\delta)
 &=p_{1,q_{1n}}(t(a))^{\top}\widehat\pi_{1,n}(\delta),
 \label{eq:first_fit}\\
 \widehat M_{1,n}(\delta)
 &=\frac1n\sum_{i=1}^n
 Z_i(\widehat F_n(A_i(\delta);\delta)-D_i).
 \label{eq:first_sample_moment}
\end{align}
Also define
\begin{align}
 \widehat B_{1,n}(\delta)
 &=\widehat\Gamma_{1,n}(\delta)^{-1}
 \frac1n\sum_{i=1}^n
 p_{1,q_{1n}}(t(A_i(\delta)))Z_i^{\top},
 \label{eq:first_Bhat}\\
 \widehat\mu_{1,n}(a;\delta)
 &=\widehat B_{1,n}(\delta)^{\top}p_{1,q_{1n}}(t(a)).
 \label{eq:first_muhat_est}
\end{align}
The least-squares normal equations yield an exact residualization identity.  

\begin{lemma}
\label{lem:equivalence_first_stage}
Whenever $\widehat\Gamma_{1,n}(\delta)$ is nonsingular, we have that 
\begin{equation}
 \widehat M_{1,n}(\delta)
 =\frac1n\sum_{i=1}^n
 (Z_i-\widehat\mu_{1,n}(A_i(\delta);\delta))
 (\widehat F_n(A_i(\delta);\delta)-D_i).
 \label{eq:first_exact_residualization}
\end{equation}
\end{lemma}
 \autoref{lem:equivalence_first_stage} makes $\widehat M_{1,n}$ the direct sample
counterpart of $M_1$ and motivates the first-stage update proposed in Algorithm \ref{alg:firststage}.

\begin{algorithm}[H]
\caption{First-stage sphere sieve BGD (SS-BGD)}
\label{alg:firststage_sphere}\label{alg:firststage}
\begin{algorithmic}[1]
\State Given $\{(Z_i,D_i)\}_{i=1}^n$, choose $q_{1n}$,
$\gamma_1>0$, an initial direction
$\widehat\delta^0\in\Sphere^{p_Z-1}$, and $\tau_{1,n}>0$.
\For{$k=0,1,2,\ldots$}
\State Compute \eqref{eq:first_gram}--\eqref{eq:first_sample_moment} at
$\widehat\delta^k$.
\State Update
\[
 \widehat\delta^{k+1}
 =\Retr
 (\widehat\delta^k-\gamma_1
   \widehat M_{1,n}(\widehat\delta^k)).
\]
\State Stop when either
$\norm{\widehat\delta^{k+1}-\widehat\delta^k}\le\tau_{1,n}$ or
$\norm{\Proj{\widehat\delta^k}
\widehat M_{1,n}(\widehat\delta^k)}\le\tau_{1,n}$.
\EndFor
\State Output $\widehat\delta=\widehat\delta^{k+1}$.
\end{algorithmic}
\end{algorithm}
The retraction keeps every update on the sphere.  An attractive computational feature of Algorithm \ref{alg:firststage} is that although   $M_1$ involves both
$F(\cdot;\delta)$ and the $p_Z$-dimensional conditional mean
$\mu_1(\cdot;\delta)$, the update only explicitly estimates $F$. 
 \autoref{lem:equivalence_first_stage} supplies the \textit{automatic}  residualization of $Z_i$
  through profiling, which is computationally friendly especially   when $p_Z$ is
large and is analogous to the automatic orthogonalization result in
\citet{chen2026fast}.

\subsection{Second-stage SS-BGD estimation}\label{sec:second_step}

Let $S_n=\sum_{i=1}^nD_i$ and freeze
$\widehat A_i=Z_i^{\top}\widehat\delta$ after
Algorithm~\ref{alg:firststage_sphere}.  Let $q_{2n}$ be the second-stage sieve order.  On the event $S_n>0$, define
\begin{align}
 &\widehat\Gamma_{2,n}(\widehat\delta,\beta)
 =\frac1{S_n}\sum_{i=1}^nD_i
 p_{2,q_{2n}}(t(\widehat A_i),t(B_i(\beta)))
 p_{2,q_{2n}}(t(\widehat A_i),t(B_i(\beta)))^{\top},
 \label{eq:sample_gram}\\
 &\widehat\pi_{2,n}(\widehat\delta,\beta)
 =\widehat\Gamma_{2,n}(\widehat\delta,\beta)^{-1}
 \frac1{S_n}\sum_{i=1}^nD_i
 p_{2,q_{2n}}(t(\widehat A_i),t(B_i(\beta)))Y_i,
 \label{eq:sieve_coeff}\\
 &\widehat G_n(a,b;\widehat\delta,\beta)
 =p_{2,q_{2n}}(t(a),t(b))^{\top}
 \widehat\pi_{2,n}(\widehat\delta,\beta),
 \label{eq:sieve_g}\\
 &\widehat M_{2,n}(\beta;\widehat\delta)
 =\frac1{S_n}\sum_{i=1}^nD_iX_i
 (\widehat G_n(\widehat A_i,B_i(\beta);
                   \widehat\delta,\beta)-Y_i).
 \label{eq:sample_profile_score}
\end{align}
Also define
\begin{align}
 &\widehat B_{2,n}(\widehat\delta,\beta)
 =\widehat\Gamma_{2,n}(\widehat\delta,\beta)^{-1}
 \frac1{S_n}\sum_{i=1}^nD_i
 p_{2,q_{2n}}(t(\widehat A_i),t(B_i(\beta)))X_i^{\top},
 \label{eq:Bhat}\\
 &\widehat\mu_{2,n}(a,b;\widehat\delta,\beta)
 =\widehat B_{2,n}(\widehat\delta,\beta)^{\top}
 p_{2,q_{2n}}(t(a),t(b)).
 \label{eq:muhat}
\end{align}

The same normal-equation argument gives exact residualization of the selected-sample moment. 

\begin{lemma}
\label{lem:equivalence_second_stage}
Whenever $S_n>0$ and
$\widehat\Gamma_{2,n}(\widehat\delta,\beta)$ is nonsingular, we have that 
\begin{align}
 \widehat M_{2,n}(\beta;\widehat\delta)
 ={}&\frac1{S_n}\sum_{i=1}^nD_i
 (X_i-\widehat\mu_{2,n}(\widehat A_i,B_i(\beta);
                         \widehat\delta,\beta))
 (\widehat G_n(\widehat A_i,B_i(\beta);
                 \widehat\delta,\beta)-Y_i).
 \label{eq:exact_residualization}
\end{align}
\end{lemma}
The second-stage update follows the same construction, with the estimated selection index held fixed. 

\begin{algorithm}[H]
\caption{Second-stage sphere sieve BGD (SS-BGD)}
\label{alg:sieve_sphere}\label{alg:sieve}
\begin{algorithmic}[1]
\State Given $\{(Z_i,D_i,X_i,Y_i)\}_{i=1}^n$, choose $q_{2n}$,
$\gamma_2>0$, an initial direction
$\widehat\beta^0\in\Sphere^{p_X-1}$, and $\tau_{2,n}>0$.
\State Freeze $\widehat A_i=Z_i^{\top}\widehat\delta$ and its univariate basis
among observations with $D_i=1$.
\For{$k=0,1,2,\ldots$} 
\State Form $p_{2,q_{2n}}(t(\widehat A_i),t(B_i(\widehat\beta^k)))$ and
compute \eqref{eq:sieve_coeff} and
$\widehat M_{2,n}(\widehat\beta^k;\widehat\delta)$.
\State Update
\[
 \widehat\beta^{k+1}
 =\Retr
 (\widehat\beta^k-\gamma_2
   \widehat M_{2,n}(\widehat\beta^k;\widehat\delta)).\]
\State Stop when either
$\norm{\widehat\beta^{k+1}-\widehat\beta^k}\le\tau_{2,n}$ or
$\norm{\Proj{\widehat\beta^k} 
\widehat M_{2,n}(\widehat\beta^k;\widehat\delta)}\le\tau_{2,n}$.
\EndFor
\State Output $\widehat\beta=\widehat\beta^{k+1}$.
\end{algorithmic}
\end{algorithm}

\subsection{Fixed points and stopping criteria}

\begin{lemma}
\label{lem:fixed_point_tangent}
Let $\theta\in\Sphere^{p-1}$, $m\in\R^p$, and $\gamma>0$.  Suppose
$1-\gamma\theta^{\top}m>0$.  Then
\begin{equation}
 \theta=\Retr(\theta-\gamma m) 
 \quad\Longleftrightarrow\quad
 \Proj{\theta}m=0.
 \label{eq:fixed_tangent_equiv}
\end{equation}
If, on a set of iterates,
$1-\gamma\theta^{\top}m\ge a_0>0$ and
$\gamma\norm{m}\le C_0$, there are constants $0<c<C<\infty$ such that
\begin{equation}
 c\gamma\norm{\Proj{\theta}m}
 \le\norm{\Retr(\theta-\gamma m)-\theta}
 \le C\gamma\norm{\Proj{\theta}m}.
 \label{eq:increment_tangent_equiv}
\end{equation}
\end{lemma}
A finite-sieve residual need not be exactly orthogonal to the untransformed raw index, so the
full Euclidean profiled moment need not vanish at a fixed point of the sample update.  The relevant estimating
equation is its tangent projection.   \autoref{lem:fixed_point_tangent} shows
that, on the local contraction neighborhoods to be introduced below, the increment and tangent-score stopping
rules are equivalent up to fixed constants.

\section{Asymptotic Properties of SS-BGD}\label{sec:theory}

This section studies the statistical properties of the SS-BGD algorithms.  Under the stated conditions, we show that the population update
stays within a well-defined global region  and each update strictly increases the alignment with the truth when the current direction differs from the truth. The iterates enter a fixed local neighborhood after finitely
many iterations. Uniform empirical  approximation transfers the above self-mapping and finite
entry properties to the sample update with probability approaching one. Finally, local
contraction  gives the linear expansions of the fixed point and asymptotic normality that will be used for inference.

\subsection{Additional notation}\label{sec:3.1}

For any symmetric matrix $A$, we use $\lambda_{\max}(A)$ and $\lambda_{\min}(A)$ to denote the maximum and minimum eigenvalues of matrix $A$.  For a unit vector $\theta\in\Sphere^{p-1}$, let $Q_\theta$ be any
$p\times(p-1)$ matrix satisfying
$Q_\theta^{\top}Q_\theta=I_{p-1}$ and
$Q_\theta Q_\theta^{\top}=\Proj{\theta}$.
The columns of $Q_\theta$ form an orthonormal basis of the tangent space
$\mathcal T_\theta$ defined in \autoref{sec:model_algorithm}.
Any tangent direction $h\in\mathcal T_\theta$ can be written 
as $h=Q_\theta a$ for a unique $a\in\R^{p-1}$.
We call $a$ the \textit{coordinate vector} of $h$ with respect to
the basis $Q_\theta$.
Since $Q_\theta^{\top}h=Q_\theta^{\top}Q_\theta a=a$,
$Q_\theta^{\top}$ extracts the coordinates of any tangent direction
in this basis.  
For any $p\times p$ matrix $A$, if $Q_\theta^{\top}AQ_\theta$ is
nonsingular, define  
  \begin{equation}
 \Tinv_\theta(A)
 =Q_\theta(Q_\theta^{\top}AQ_\theta)^{-1}Q_\theta^{\top}.
 \label{eq:tangent_inverse}
\end{equation} 
$ \Tinv_\theta(A)$ does not depend on which orthonormal basis $Q_\theta$ is used.  Moreover, 
$\Tinv_\theta(A)Ah=h$ for every $h\in\mathcal T_\theta$ and 
$\Tinv_\theta(A)\theta=0$.

At the truth, define
\begin{align}
 \xi_{1i}
 &=Z_i-\mu_1(A_{0i};\delta_0), \ \   
\eps_{1i}=D_i-F_0(A_{0i}),
 \label{eq:first_residuals}\\
 \xi_{2i}
 &=X_i-\mu_2(A_{0i},B_{0i};\beta_0), \ \ 
 \eps_{2i}=Y_i-G_0(A_{0i},B_{0i}).
 \label{eq:second_residuals}
\end{align}
Define
\begin{equation}
 \nu_2(a,b;\delta,\beta)
 =\E[Z_i| D_i=1,A_i(\delta)=a,B_i(\beta)=b]
 \label{eq:nu2_definition}
\end{equation}
and
\begin{equation}
 \zeta_{2i}=Z_i-\nu_2(A_{0i},B_{0i};\delta_0,\beta_0).
 \label{eq:zeta_cross}
\end{equation}
 $\xi_{1i}$ is orthogonal  to $\delta_0$ almost surely, that is, $\delta_0^{\top}\xi_{1i} =0$ almost surely; similarly,
$\xi_{2i}$ and $\zeta_{2i}$ are orthogonal to $\beta_0$ and $\delta_0$, respectively,
under the conditional law given $D_i=1$. So these random
vectors  lie in the tangent spaces of $\delta_0$ and $\beta_0$, i.e., $\mathcal{T}_{\delta_0}$ and $\mathcal{T}_{\beta_0}$ defined in (\ref{tangent_space}).  Define
\begin{align}
 \Phi_1
 &=\E\!\left[F_0'(A_{0i})
     \xi_{1i}\xi_{1i}^{\top}\right],
 \label{eq:Psi_delta}\\
 \Phi_2
 &=\E\!\left[\partial_2G_0(A_{0i},B_{0i})
     \xi_{2i}\xi_{2i}^{\top}| D_i=1\right],
 \label{eq:Psi_beta}\\
 \Sigma_{21}
 &=\E\!\left[\partial_1G_0(A_{0i},B_{0i})
     \xi_{2i}\zeta_{2i}^{\top}| D_i=1\right].
 \label{eq:Sigma_sphere}
\end{align}
$\Phi_1$ and $\Phi_2$ measure the 
weighted variations  of random vectors in the tangent spaces of
$\delta_0$ and $\beta_0$, respectively.  Similarly, $\Sigma_{21}$ is a weighted
cross-moment matrix between $\xi_{2i}$ in the tangent space of $\beta_0$
and $\zeta_{2i}$ in the tangent space of $\delta_0$.

We next define the \textit{global convergence regions} and
\textit{local neighborhoods}. Throughout the remainder of the paper, fix $c_H\in(-1,1)$ and
$0<r_1,r_2<\sqrt{2}$  satisfying $1-r_j^2/2>c_H$ for $j=1,2$. Define
\begin{align}
 \mathcal H_1(c_H)
 &=\{\delta\in\Sphere^{p_Z-1}:\delta^{\top}\delta_0\ge c_H\},
 &
 \mathcal C_1(r_1)
 &=\{\delta\in\Sphere^{p_Z-1}:\norm{\delta-\delta_0}\le r_1\},
 \label{eq:delta_regions}\\
 \mathcal H_2(c_H)
 &=\{\beta\in\Sphere^{p_X-1}:\beta^{\top}\beta_0\ge c_H\},
 &
 \mathcal C_2(r_2)
 &=\{\beta\in\Sphere^{p_X-1}:\norm{\beta-\beta_0}\le r_2\}.
 \label{eq:beta_regions}
\end{align}
Interiors of these sets are always taken relative to the
corresponding unit sphere. 
To ease notation, for $j\in\{1,2\}$, write $\theta_1=\delta$, $\theta_{10}=\delta_0$,
$\theta_2=\beta$, and $\theta_{20}=\beta_0$.  When  the stage need not be specified,
we use $\theta$ to denote a generic current direction and $\theta_0$  the truth.
We call $\mathcal H_j(c_H)$ the \emph{global convergence region}, over which the population SS-BGD update will be a self-map, meaning that an update taking any direction  in this region as input will output a direction in the same region. Since $
 \norm{\theta+\theta_0}^2=2(1+\theta^{\top}\theta_0)
$ and $
 \norm{\theta-\theta_0}^2=2(1-\theta^{\top}\theta_0),$ we can equivalently express the global convergence region as $
 \mathcal H_j(c_H)
 =\{\theta_j:\norm{\theta_j}=1,
 \norm{\theta_j+\theta_{j0}}\ge\sqrt{2(1+c_H)}\}$ or $
 \mathcal H_j(c_H)
 =\{\theta_j:\norm{\theta_j}=1,
          \norm{\theta_j-\theta_{j0}}\le\sqrt{2(1-c_H)}\}.$  So the global convergence region is the collection of directions whose distance from the truth is bounded by $\sqrt{2(1-c_H)}$, or equivalently, whose distance from the negative truth is at least $\sqrt{2(1+c_H)}$. 
Increasing $c_H$ shrinks the admissible region.  We call $\mathcal C_j(r_j)$ a \textit{local neighborhood} of radius $r_j$.
The radii $r_1,r_2$ will be chosen jointly in
\autoref{prop:primitive_geometry}; the uniform conditions below apply to fixed $r_1$ and $r_2$.

For parameter sets $\mathcal D_1\subseteq\Sphere^{p_Z-1}$ and
$\mathcal D_2\subseteq\Sphere^{p_X-1}$, define the raw-index supports
  \begin{align}
 &\mathcal S_1(\mathcal D_1)
 =\overline{\bigcup_{\delta\in\mathcal D_1}
   \operatorname{supp}(A_i(\delta))},
 \label{eq:first_index_support}\\
 &\mathcal S_2(\mathcal D_1,\mathcal D_2)
 =\overline{\bigcup_{\substack{\delta\in\mathcal D_1\\
                                \beta\in\mathcal D_2}}
   \operatorname{supp}((A_i(\delta),B_i(\beta))| D_i=1)}.
 \label{eq:second_index_support}
\end{align} 
Here   $\operatorname{supp}(A_i(\delta))$ is the support of the law of
$A_i(\delta)$, while the support in \eqref{eq:second_index_support} is taken
under the conditional law given $D_i=1$.  The bounded-regressor condition
below makes these closed union supports compact.  In particular,
$\mathcal S_1(\{\delta_0\})$ and
$\mathcal S_2(\{\delta_0\},\{\beta_0\})$ are the supports of the true first- and second-stage
indices.

For a differentiable map  $m:\Sphere^{p-1}\to\R^k$, define its tangent
derivative operator  at $\theta$ as $D_Tm(\theta)$, where 
\begin{equation}
 D_Tm(\theta)[h]
 =\left.\frac{d}{du}
 m(\Retr(\theta+uh))\right|_{u=0},
 \qquad h\in\mathcal T_\theta.
 \label{eq:tangent_differential_definition}
\end{equation}
$D_Tm(\theta)[h]$ gives the vector of directional derivatives of each component of $m$ at $\theta$ when the input moves over the sphere along tangent direction $h$. 
Since $\theta^{\top}h=0$,  differentiating
$\Retr(\theta+uh)=(\theta+uh)/\sqrt{1+u^2\Vert h\Vert^2}$ with respect to $u$ at zero gives $h$.
Thus $D_Tm(\theta)[h] = \partial_{\theta}m(\theta)h$, where
$\partial_{\theta}m(\theta)$ is the derivative of a differentiable extension of $m(\theta)$
to a  neighborhood ball of $\theta$. The operator norm of $D_Tm(\theta)$ is defined as
\begin{equation}
 \norm{D_Tm(\theta)}_{\op}
 :=\sup_{h\in\mathcal T_\theta,\norm{h}=1}
 \norm{D_Tm(\theta)[h]}.
 \label{eq:tangent_operator_norm}
\end{equation}
For a two-argument map, $D_{T,\delta}$ and $D_{T,\beta}$ denote the partial
tangent derivatives obtained by varying only the indicated argument.

When $m$ is an $\Sphere^{p-1}\to\Sphere^{p-1}$ map, there holds 
$D_Tm(\theta)[h]\in\mathcal T_{m(\theta)}$.  To show this, note that for arbitrary $\theta\in \mathbb{S}^{p-1}, u$, and $h\in\mathcal{T}_{\theta}$, 
$\norm{m(\Retr(\theta+uh))}^2=1$, and differentiation at $u=0$ gives
$m(\theta)^{\top}D_Tm(\theta)[h]=0$.  Let $Q_\theta$ and
$Q_{m(\theta)}$ be orthonormal basis matrices for the input and output tangent
spaces.  We define the \textit{coordinate matrix} of the derivative as the unique
$(p-1)\times(p-1)$ matrix $J_Tm(\theta)$ satisfying
\begin{equation}
 J_Tm(\theta)a
 =Q_{m(\theta)}^{\top}D_Tm(\theta)[Q_\theta a],
 \qquad a\in\R^{p-1}.
 \label{eq:tangent_coordinate_matrix}
\end{equation}
Intuitively,   
$J_Tm(\theta)$ describes how differentiation transforms the coordinate
vector of a tangent direction at $\theta$.  For a map with more than one sphere-valued
argument, $J_{T,\delta}$ and $J_{T,\beta}$ denote the coordinate matrices of
the corresponding partial tangent derivatives.

Algorithm~\ref{alg:sieve} uses $\widehat\delta$ as the plug-in estimator of
$\delta_0$.  To analyze the effect of this generated first-stage direction,
extend the second-stage profiles to arbitrary $(\delta,\beta)$ by defining
\begin{align}
 &G(a,b;\delta,\beta)
 =\E[Y_i| D_i=1,A_i(\delta)=a,B_i(\beta)=b],
 \label{eq:generic_G_profile}\\
 &\mu_2(a,b;\delta,\beta)
 =\E[X_i| D_i=1,A_i(\delta)=a,B_i(\beta)=b],
 \label{eq:generic_mu2_profile}\\
 &M_2(\beta;\delta)
 =\E\!\left[
 (X_i-\mu_2(A_i(\delta),B_i(\beta);\delta,\beta))
(G(A_i(\delta),B_i(\beta);\delta,\beta)-Y_i)
 \,\middle|\,D_i=1\right].
 \label{eq:generic_M2_profile}
\end{align}
Thus $G(a,b;\delta_0,\beta)=G(a,b;\beta)$,
$\mu_2(a,b;\delta_0,\beta)=\mu_2(a,b;\beta)$, and
$M_2(\beta;\delta_0)=M_2(\beta)$ as defined in
 \autoref{sec:model_algorithm}.  Moreover, iterated expectations give 
\begin{equation}
 \beta^{\top}M_2(\beta;\delta)=0
 \qquad
 \text{for every }(\delta,\beta)\in
 \Sphere^{p_Z-1}\times\Sphere^{p_X-1}.
 \label{eq:generic_beta_tangency}
\end{equation}
We finally introduce some notation for sieve approximation. To ease notation, write the compactified indices as
\begin{equation}
 A_i^t(\delta)=t(A_i(\delta)),
 \qquad
 B_i^t(\beta)=t(B_i(\beta)).
 \label{eq:compactified_index_notation}
\end{equation}
For a compact set $\mathcal X\subseteq\R^d$, let
$L^\infty(\mathcal X)$ denote the space of Lebesgue-measurable functions
$f:\mathcal X\to\R$ that are essentially bounded, with  norm $\norm{f}_{L^\infty(\mathcal X)}
 =\operatorname*{ess\,sup}_{x\in\mathcal X}\abs{f(x)}.$ 
For an integer $s\ge0$ and a multi-index
$\alpha=(\alpha_1,\ldots,\alpha_d)\in\mathbb N_0^d$, write
$|\alpha|=\sum_{j=1}^d\alpha_j$ and let $\partial^\alpha f$ denote the
corresponding   derivative on the interior of $\mathcal X$. After compactification, $\mathcal{X}$ will be chosen as the interval $[-1,1]$ or the square $[-1,1]^2$ in the following analysis. Define the Sobolev class
 \begin{equation}
 W^{s,\infty}(\mathcal X)
 =\left\{
 h\in L^\infty(\mathcal X):
 \partial^\alpha h\in L^\infty(\mathcal X)
 \text{ for every }|\alpha|\le s
 \right\},
 \label{eq:sobolev_space_definition}
\end{equation}
with norm $\norm{h}_{W^{s,\infty}(\mathcal X)}
 =\max_{|\alpha|\le s}
 \norm{\partial^\alpha h}_{L^\infty(\mathcal X)}.$ 
For a vector-valued function
$h=(h_1,\ldots,h_m)^\top:\mathcal X\to\R^m$, membership is defined
componentwise and $\norm{h}_{W^{s,\infty}(\mathcal X)}
 =\max_{1\le j\le m}\norm{h_j}_{W^{s,\infty}(\mathcal X)}.$

\subsection{Sufficient conditions}
We now state sufficient conditions for the  statistical properties of the SS-BGD algorithm.

\begin{assumption}
\label{ass:fixed_sampling}
The observations are i.i.d. and satisfy \eqref{sel_eq} and
\eqref{out_eq}, with $(U_i,V_i)$ independent of $(Z_i,X_i)$.
The dimensions $p_Z,p_X\ge2$ are fixed,
$\norm{Z_i}\le C_Z$ and $\norm{X_i}\le C_X$ almost surely, and
$P_D=\mathbb{P}(D_i=1)\ge\underline P_D>0$.
\end{assumption}
\begin{remark}
The bounded-regressor assumption simplifies the uniform concentration
arguments and the formulation of the bounded-extension and uniform sieve
conditions. Extending the analysis to unbounded regressors with
sub-Gaussian or sub-exponential tails would require corresponding
modifications to these conditions and to the concentration arguments.
\end{remark}

\begin{assumption}
\label{ass:index_regular}
Let $s_1,s_2\ge2$ be fixed integers and let $C<\infty$ be a constant such that the following hold uniformly over
 $\delta\in\mathcal H_1(c_H)$ in the first stage and
 $(\delta,\beta)\in\mathcal C_1(r_1)\times\mathcal H_2(c_H)$
 in the second stage, and over the corresponding compactified
 index domains.
\begin{enumerate}[label=(\roman*),leftmargin=2em]
 \item For every $\delta\in\mathcal H_1(c_H)$,
 $F(t^{-1}(\cdot);\delta)$ and $\mu_1(t^{-1}(\cdot);\delta)$
 admit $W^{s_1,\infty}([-1,1])$ extensions with norms at most $C$.
 For every
 $(\delta,\beta)\in\mathcal C_1(r_1)\times\mathcal H_2(c_H)$,
 $G(t^{-1}(\cdot),t^{-1}(\cdot);\delta,\beta)$,
 $\mu_2(t^{-1}(\cdot),t^{-1}(\cdot);\delta,\beta)$, and
 $\nu_2(t^{-1}(\cdot),t^{-1}(\cdot);\delta,\beta)$
 admit $W^{s_2,\infty}([-1,1]^2)$ extensions with norms at most $C$.

\item For the extensions chosen in (i), the following tangent derivative
bounds hold.
 For every unit direction $h\in\mathcal T_\delta$,
 $D_TF(t^{-1}(\cdot);\delta)[h]$ and
 $D_T\mu_1(t^{-1}(\cdot);\delta)[h]$
 have $W^{1,\infty}([-1,1])$ norms at most $C$.
 Likewise, the first tangent derivatives of the extensions of
 $G$, $\mu_2$, and $\nu_2$ with respect to $\delta$ or $\beta$
 have $W^{1,\infty}([-1,1]^2)$ norms at most $C$
 for every unit direction tangent to the corresponding parameter.
 The second-order tangent derivatives of $F$ and $\mu_1$
 with respect to $\delta$, and those of $G$, $\mu_2$, and $\nu_2$
 with respect to $\delta$ twice, $\beta$ twice, or once with
 respect to each of $\delta$ and $\beta$, have operator norms
 at most $C$.
\end{enumerate}
\end{assumption}

\begin{remark}
Bounded regressors make $\mu_1$, $\mu_2$, and $\nu_2$ uniformly bounded
on their actual index supports. Moreover, due to boundedness, the compactified supports lie strictly inside $[-1,1]$ and $[-1,1]^2$. As a result, values assigned by an
extension near or at the boundary do not represent conditional
means at arbitrarily large realized indices.
\end{remark}
Define
\begin{equation}
 p_{1n,i}(\delta)=p_{1,q_{1n}}(A_i^t(\delta)),
 \qquad
 p_{2n,i}(\delta,\beta)
 =p_{2,q_{2n}}(A_i^t(\delta),B_i^t(\beta)).
 \label{eq:sieve_vector_shorthand}
\end{equation}
Define the population Gram matrices
\begin{align}
 &\Gamma_{1,n}(\delta)
 =\E[p_{1n,i}(\delta)p_{1n,i}(\delta)^{\top}],
 \label{eq:population_raw_gram_first}\\
 &\Gamma_{2,n}(\delta,\beta)
 =\E[p_{2n,i}(\delta,\beta)
        p_{2n,i}(\delta,\beta)^{\top}\mid D_i=1].
 \label{eq:population_raw_gram_second}
\end{align}
When the support of the index is bounded,  the smallest eigenvalues of the Gram matrices 
may decline  exponentially as the sieve orders increase even when the index has density bounded away from zero over the support. We only require that $\Gamma_{1,n}(\delta)$ and $\Gamma_{2,n}(\delta, \beta)$ are nonsingular for all candidate $\delta$ and $\beta$. Define
\begin{equation}
 \mathcal R_{1n}(\delta)=\Gamma_{1,n}(\delta)^{-1/2},
 \qquad
 \mathcal R_{2n}(\delta,\beta)=\Gamma_{2,n}(\delta,\beta)^{-1/2},
 \label{eq:population_normalization}
\end{equation}
 and 
\begin{align}
 \overline p_{1n}(a;\delta)
 &=\mathcal R_{1n}(\delta)p_{1,q_{1n}}(t(a)),
 &\overline p_{1n,i}(\delta)
 &=\overline p_{1n}(A_i(\delta);\delta),
 \label{eq:stable_basis_first}\\
 \overline p_{2n}(a,b;\delta,\beta)
 &=\mathcal R_{2n}(\delta,\beta)
   p_{2,q_{2n}}(t(a),t(b)),
 &\overline p_{2n,i}(\delta,\beta)
 &=\overline p_{2n}(A_i(\delta),B_i(\beta);\delta,\beta).
 \label{eq:stable_basis_second}
\end{align}
We impose the following assumption on sieve stability and sieve approximation errors. 
\begin{assumption}
\label{ass:sieve_stability}
The first-stage conditions below hold uniformly over $\delta\in\mathcal H_1(c_H)$ and the second-stage conditions hold uniformly over $(\delta,\beta)\in\mathcal C_1(r_1)\times\mathcal H_2(c_H)$: 
\begin{enumerate}[label=(\roman*),leftmargin=2em]
 \item $\Gamma_{1,n}(\delta)$ and $\Gamma_{2,n}(\delta,\beta)$ are nonsingular, so the normalization in
\eqref{eq:population_normalization} gives 
 \begin{align}
  &\E[\overline p_{1n,i}(\delta)\overline p_{1n,i}(\delta)^{\top}]
  =I_{q_{1n}+1},
  \label{eq:stable_gram_first}\\
   &\E[\overline p_{2n,i}(\delta,\beta)
             \overline p_{2n,i}(\delta,\beta)^{\top}\mid D_i=1]
 =I_{(q_{2n}+1)^2}.
  \label{eq:stable_gram_second}
 \end{align}
 \item Let $\partial^k$ denote any pure or mixed derivative
of total order $k\in\{0,1,2\}$ with respect to the raw-index arguments
$a$ or $(a,b)$, holding the direction and the corresponding matrix
$\mathcal R_{jn}$ fixed. There hold
   \begin{align}
  &\sup_{\substack{\delta\in\mathcal H_1(c_H)\\
                   a\in\mathcal S_1(\{\delta\})}}
  \norm{\partial^k\overline p_{1n}(a;\delta)}
  \lesssim q_{1n}^{1+2k},
  \label{eq:stable_basis_envelope_first}\\
  &\sup_{\substack{\delta\in\mathcal C_1(r_1),\,\beta\in\mathcal H_2(c_H)\\
                   (a,b)\in\mathcal S_2(\{\delta\},\{\beta\})}}
  \norm{\partial^k\overline p_{2n}(a,b;\delta,\beta)}
  \lesssim q_{2n}^{2+2k}.
  \label{eq:stable_basis_envelope_second}
 \end{align} 
\item Let $f_{1,n}$ and $f_{2,n}$ denote the population least-squares
sieve projections of $f$ under the first-stage and selected
second-stage laws, respectively. Write $ 
 e_{1n,i}^{f}(\delta)
 =(f_{1,n}-f)(A_i(\delta);\delta)$ for 
 $f\in\{F,\mu_1\}$ and $
 e_{2n,i}^{f}(\delta,\beta)
 =(f_{2,n}-f)(A_i(\delta),B_i(\beta);\delta,\beta)$ for $
 f\in\{G,\mu_2,\nu_2\}$. Also write $ 
 \norm{V}_2=\bigl(\E\norm{V}^2\bigr)^{1/2}
$ and $
 \norm{V}_{2,D}
 =\bigl(\E[\norm{V}^2\mid D_i=1]\bigr)^{1/2}.$ There hold
\begin{align}
 &\sup_{\delta\in\mathcal H_1(c_H)}
 \max_{f\in\{F,\mu_1\}}
 \norm{e_{1n,i}^{f}(\delta)}_2
 \lesssim q_{1n}^{-s_1},
  \ \ \sup_{\substack{\delta\in\mathcal C_1(r_1)\\
                  \beta\in\mathcal H_2(c_H)}}
 \max_{f\in\{G,\mu_2,\nu_2\}}
 \norm{e_{2n,i}^{f}(\delta,\beta)}_{2,D}
 \lesssim q_{2n}^{-s_2},
 \\[4pt]
 &\sup_{\substack{\delta\in\mathcal H_1(c_H)\\
                  v^\top\delta=0,\ \norm{v}=1}}
 \max_{f\in\{F,\mu_1\}}
 \norm{D_T e_{1n,i}^{f}(\delta)[v]}_2
 \lesssim q_{1n}^{-(s_1-1)},
 \\[4pt]
 & \sup_{\substack{\delta\in\mathcal C_1(r_1),\
                  \beta\in\mathcal H_2(c_H)\\
                  v^\top\delta=w^\top\beta=0, \ 
                  \norm{v}^2+\norm{w}^2=1}}
 \max_{f\in\{G,\mu_2,\nu_2\}}
 \norm{D_T e_{2n,i}^{f}(\delta,\beta)[v,w]}_{2,D}
\lesssim q_{2n}^{-(s_2-1)}.
\end{align}
\end{enumerate}
\end{assumption}
We also impose the following assumptions on the conditional variation of the index at arbitrary parameters. 
\begin{assumption}
\label{ass:variation}
\begin{enumerate}[label=(\roman*),leftmargin=2em]
 \item $F_0$ and $G_0$ are twice continuously differentiable on open
 neighborhoods of their respective true-index supports. On those supports,
 \begin{align}
  0\le F_0'(a)\le\overline f<\infty,
  &\qquad a\in\mathcal S_1(\{\delta_0\}),\\
  0\le\partial_2G_0(a,b)\le\overline g<\infty,
  &\qquad (a,b)\in
  \mathcal S_2(\{\delta_0\},\{\beta_0\}).
 \end{align}
 The derivative $\partial_1G_0$ and the second derivatives of $F_0$
 and $G_0$ are bounded on the same sets.
 Moreover, $F_0$ is $\overline f$-Lipschitz on
 $\mathcal S_1(\{\delta_0\})$ and, for every $a$, $G_0(a,\cdot)$ is
 $\overline g$-Lipschitz on
 $\{b:(a,b)\in\mathcal S_2(\{\delta_0\},\{\beta_0\})\}$.
 \item The following inequalities hold 
 \begin{align}
  \lambda_{\min}\!\left[
  Q_{\delta_0}^{\top}\Phi_1Q_{\delta_0}
  \right]&\ge v_1>0,
  \label{eq:local_variation_delta}\\
  \lambda_{\min}\!\left[
  Q_{\beta_0}^{\top}\Phi_2Q_{\beta_0}
  \right]&\ge v_2>0.
  \label{eq:local_variation_beta}
 \end{align}
 \item For every $\delta\in\mathcal H_1(c_H)\setminus\{\delta_0\}$
 and every $\beta\in\mathcal H_2(c_H)\setminus\{\beta_0\}$,
 respectively,
 \begin{align}
  &\E\!\left[\Var(F_0(A_{0i})\mid A_i(\delta))\right]>0,
  \label{eq:global_variation_delta}\\
  &\E\!\left[\Var(G_0(A_{0i},B_{0i})
     \mid D_i=1,A_{0i},B_i(\beta))\mid D_i=1\right]>0.
  \label{eq:global_variation_beta}
 \end{align}
\end{enumerate}
\end{assumption}
\begin{remark}

The Lipschitz condition in \autoref{ass:variation}(i) follows from
the stated derivative bounds when $\mathcal S_1(\{\delta_0\})$ is an
interval and, for every $a$, the set
$\{b:(a,b)\in\mathcal S_2(\{\delta_0\},\{\beta_0\})\}$ is an interval.
Otherwise, it further controls differences across gaps in these sets.
\end{remark}

Define the uniform approximation rates for the levels of the profiled moments
\begin{align}
 \eta_{1n}
 &=q_{1n}^{-s_1}
   +q_{1n}^{3/2}\sqrt{\log(n)/n}
   +q_{1n}^{3}\log(n)/n,
 \label{eq:eta1n}\\
 \eta_{2n}
 &=q_{2n}^{-s_2}
   +q_{2n}^{3}\sqrt{\log(n)/n}
   +q_{2n}^{6}\log(n)/n.
 \label{eq:eta2n}
\end{align}
Note that these uniform bounds can be conservative because they control every candidate direction that the iteration can visit. We impose the following condition on the rates. 

\begin{assumption} 
\label{ass:sieve_growth}
The sieve orders satisfy
\begin{equation}
 q_{1n}\to\infty,
 \quad q_{2n}\to\infty,
 \quad q_{1n}^{9}\frac{\log n}{n}
             +q_{2n}^{14}\frac{\log n}{n}\to0.
 \label{eq:sieve_rate_zero}
\end{equation}
\end{assumption}

 Define the primitive upper-curvature constants $
 \overline\lambda_1=4\overline f C_Z^2$ and 
 $\overline\lambda_2=4\overline g C_X^2.$ 
We next provide the assumption on the fixed step sizes $\gamma_1$ and $\gamma_2$ and the stopping criteria. 

\begin{assumption} 
\label{ass:numerical}

\begin{enumerate}[label=(\roman*),leftmargin=2em]
 \item The step sizes $\gamma_1,\gamma_2$ are fixed and positive, and satisfy
   \begin{equation}
   \gamma_j<\frac{2}{\overline\lambda_j}, 
  \qquad j=1,2.
  \label{eq:primitive_step_sizes}
 \end{equation} 
 \item The positive stopping tolerances satisfy
 $\tau_{1,n}+\tau_{2,n}\to0$.
\end{enumerate}
\end{assumption}

We finally make an assumption on the starting values of the SS-BGD algorithms. 
\begin{assumption} 
\label{ass:initialization}
There exists $\epsilon>0$ such that with probability approaching one, 
\begin{equation}
 \widehat\delta^0\in\mathcal{H}_{1}(c_H+\epsilon),
 \quad
 \widehat\beta^0 \in\mathcal{H}_{2}( c_H + \epsilon).
 \label{eq:global_initialization}
\end{equation}
\end{assumption}
\begin{remark}
    Note that since $c_H$ and $\epsilon$ are both fixed positive constants, \autoref{ass:initialization} does not require any consistent estimators as starting values. 
\end{remark}
\subsection{Global population self-mapping, entry, and local contraction}

This section studies the geometric properties of population SS-BGD updates. Define the infeasible population updates as 
  \begin{align}
\mathcal U_1(\delta)
 &=\Retr(\delta-\gamma_1 M_1(\delta)),
 \label{eq:population_update_delta}\\
 \mathcal U_2(\beta;\delta)
 &=\Retr(\beta-\gamma_2 M_2(\beta;\delta)).
 \label{eq:population_update_beta}
\end{align} 
Write $\mathcal U_2(\beta)=\mathcal U_2(\beta;\delta_0)$ for the oracle outcome update. The following proposition describes the movement of the population SS-BGD update on the global convergence region of each stage. 

\begin{proposition}
\label{thm:global_sphere_stability}
Suppose that \autoref{ass:fixed_sampling}, \ref{ass:index_regular},
\ref{ass:variation}, and \ref{ass:numerical}(i) hold. 
Then for every
$\theta_j\in\mathcal H_j(c_H)\setminus\{\theta_{j0}\}$, there holds $\theta_{j0}^{\top}\mathcal U_j(\theta_j)
 >\theta_{j0}^{\top}\theta_j.$ Consequently,   $\mathcal U_j(\mathcal H_j(c_H))\subseteq\operatorname{int}(\mathcal H_j(c_H))$, and  
  \begin{equation}
\omega_j (c_H)
 :=\inf_{\theta_j\in\mathcal H_j(c_H)}
 (\theta_{j0}^{\top}\mathcal U_j(\theta_j)-c_H)>0.
 \label{eq:population_global_selfmap}
\end{equation} 
For any $r>0$ satisfying
$1-r^2/2>c_H$, there is a constant $\kappa_j(r)>0$ such that $
 \theta_{j0}^{\top}\mathcal U_j(\theta_j)
 -\theta_{j0}^{\top}\theta_j
 \ge\kappa_j(r)$ 
for every   $
 \theta_j\in
 \mathcal H_j(c_H)\setminus
 \operatorname{int}(\mathcal C_j(r)).$ 
 Therefore, a population trajectory starting in
$\mathcal H_j(c_H)$ enters $\mathcal C_j(r)$ after at most
\begin{equation}
 K_j(r)
 =\left\lceil\frac{1-c_H}{\kappa_j(r)}\right\rceil+1
 \label{eq:population_entry_bound}
\end{equation}
iterations.  
\end{proposition}

Since the population alignment strictly increases, each population SS-BGD update decreases the distance between the current direction and the truth, and population entry into a spherical neighborhood of the truth is permanent. Within a sufficiently small fixed neighborhood, we can additionally establish contraction behavior of the population SS-BGD updates. To do this, we first provide some  geometric results that are local to the truth.

\begin{proposition}
\label{prop:primitive_geometry}
Suppose that \autoref{ass:fixed_sampling}, \ref{ass:index_regular},
\ref{ass:variation}(i)--(ii), and \ref{ass:numerical}(i) hold. Then the population profiled moments are continuously differentiable with
locally Lipschitz tangent derivatives on a neighborhood of the truths.  There hold
\begin{align}
 D_TM_1(\delta_0)[h]
 &=\Phi_1 h, \qquad 
 h\in\mathcal T_{\delta_0},
 \label{eq:delta_profile_derivative}\\
 D_{T,\beta}M_2(\beta_0;\delta_0)[h]
 &=\Phi_2 h, \qquad 
 h\in\mathcal T_{\beta_0},
 \label{eq:beta_profile_derivative}\\
 D_{T,\delta}M_2(\beta_0;\delta_0)[h]
 &=\Sigma_{21} h, \qquad 
 h\in\mathcal T_{\delta_0}.
 \label{eq:cross_profile_derivative}
\end{align}
Moreover, 
\begin{align}
 v_1 I_{p_Z-1}
 &\preceq Q_{\delta_0}^{\top}\Phi_1 Q_{\delta_0}
 \preceq\overline\lambda_1 I_{p_Z-1},
 \label{eq:primitive_curvature_delta}\\
 v_2 I_{p_X-1}
 &\preceq Q_{\beta_0}^{\top}\Phi_2 Q_{\beta_0}
 \preceq\overline\lambda_2 I_{p_X-1}.
 \label{eq:primitive_curvature_beta}
\end{align}
At the truth which is a fixed point of the population SS-BGD update, the tangent-coordinate matrices of the
population updates are
\begin{align}
 J_T\mathcal U_1(\delta_0)
 &=I_{p_Z-1}
   -\gamma_1 Q_{\delta_0}^{\top}\Phi_1 Q_{\delta_0},
 \label{eq:local_map_delta}\\
 J_{T,\beta}\mathcal U_2(\beta_0;\delta_0)
 &=I_{p_X-1}
   -\gamma_2 Q_{\beta_0}^{\top}\Phi_2 Q_{\beta_0}.
 \label{eq:local_map_beta}
\end{align}
The radii $r_1,r_2$ can be chosen jointly so that, for some constants
$\rho_1,\rho_2\in(0,1)$ and all
$\delta_1,\delta_2\in\mathcal C_1(r_1)$ and
$\beta_1,\beta_2\in\mathcal C_2(r_2)$,
the following contraction and self-mapping properties hold on these local neighborhoods:
\begin{align}
 \norm{\mathcal U_1(\delta_1)-\mathcal U_1(\delta_2)}
 &\le\rho_1\norm{\delta_1-\delta_2},
 \label{eq:population_contraction_delta}\\
 \norm{\mathcal U_2(\beta_1;\delta_0)-\mathcal U_2(\beta_2;\delta_0)}
 &\le\rho_2\norm{\beta_1-\beta_2},
 \label{eq:population_contraction_beta}\\
 \norm{\mathcal U_2(\beta_1;\delta_1)-\beta_0}& <r_2,
 \label{eq:population_selfmap_beta_uniform}\\
 \norm{\mathcal U_2(\beta_1;\delta_1)-\mathcal U_2(\beta_2;\delta_1)}
&  \le\rho_2\norm{\beta_1-\beta_2}.
 \label{eq:population_contraction_beta_uniform}
\end{align}
\end{proposition}

\eqref{eq:delta_profile_derivative}--%
\eqref{eq:cross_profile_derivative} give the tangent derivatives of
the profiled moments at the truth. 
Since the profiled moments are tangent to the current directions
and vanish at the truth, differentiating the population updates
gives the tangent-coordinate representations in
\eqref{eq:local_map_delta} and \eqref{eq:local_map_beta}.
These matrices describe, to the first order, how one update changes
the coordinate vector of a tangent deviation from the truth.
The curvature bounds in
\eqref{eq:primitive_curvature_delta} and
\eqref{eq:primitive_curvature_beta}, together with the step-size
conditions, make these update derivatives contractive.
Equations \eqref{eq:population_contraction_delta} and
\eqref{eq:population_contraction_beta} establish the corresponding
contraction properties in neighborhoods of the truths.
Finally, \eqref{eq:population_selfmap_beta_uniform} and
\eqref{eq:population_contraction_beta_uniform} ensure that, for every
fixed $\delta\in\mathcal C_1(r_1)$, the second-stage update maps
$\mathcal C_2(r_2)$ into itself and is contractive there, with a
contraction constant uniform over these first-stage directions.

From now on, fix the $r_1,r_2$ chosen jointly in
 \autoref{prop:primitive_geometry} and write
\begin{equation}
 \mathcal C_1=\mathcal C_1(r_1),
 \qquad
 \mathcal C_2=\mathcal C_2(r_2). \label{eq:fixed_local_contraction_regions}
\end{equation}
$\mathcal{C}_1$ and $\mathcal{C}_2$ are then the local neighborhoods that will be considered in all subsequent local
results. Note that once $r_1,r_2$ are fixed, the contraction constants $\rho_1,\rho_2$ are also fixed. All the fixed constants are only for theoretical development and need not be tuned when implementing the algorithm.   
Combining \autoref{thm:global_sphere_stability} and \ref{prop:primitive_geometry} gives the following population convergence chain. 

\begin{theorem}
\label{cor:population_convergence_chain}
Suppose that the conditions of  \autoref{thm:global_sphere_stability} and
 \ref{prop:primitive_geometry} hold.  For each stage, let
$\theta_j^0\in\mathcal H_j(c_H)$ and iterate via $ 
 \theta_j^{k+1}=\mathcal U_j(\theta_j^k)$ for any $k\geq 0$. 
Let $
 K_{j,0}=\inf\{k\ge0:\theta_j^k\in\mathcal C_j\}$ 
denote the first entry time.  Then
\begin{enumerate}[label=(\roman*),leftmargin=2em]
 \item $\theta_j^k\in\mathcal H_j(c_H)$ for every $k\ge0$;
 \item $K_{j,0}\le K_j(r_j)<\infty$;
 \item For every $k\ge0$,
 \begin{equation}
  \norm{\theta_j^{K_{j,0}+k}-\theta_{j0}}
  \le\rho_j^k\norm{\theta_j^{K_{j,0}}-\theta_{j0}},
  \label{eq:population_chain_geometric}
 \end{equation}
 where $\rho_1$ and $\rho_2$ are defined in \autoref{prop:primitive_geometry}. 
\end{enumerate}
\end{theorem}

\subsection{Uniform approximation of the profiled moments}

The results for the population updates  establish entry into a local neighborhood of the truth and geometric convergence  there.  To transfer all the population results to the feasible algorithm, it is sufficient that the sample profiled
moments  approximate their population counterparts uniformly over every
parameter value that a trajectory may visit.  

For a pair $(\delta,\beta)$, let
$\widehat M_{2,n}(\beta;\delta)$ denote the second-stage profiled moment in
\eqref{eq:sample_profile_score} after replacing $\widehat\delta$ by $\delta$. Define the normalized sample Gram matrices as
$
 \widehat{\overline\Gamma}_{1,n}(\delta)
 =\frac{1}n\sum_{i=1}^n
   \overline p_{1n,i}(\delta)\overline p_{1n,i}(\delta)^{\top}$ and $
 \widehat{\overline\Gamma}_{2,n}(\delta,\beta)
  =\frac{1}{S_n}\sum_{i=1}^nD_i
   \overline p_{2n,i}(\delta,\beta)
   \overline p_{2n,i}(\delta,\beta)^{\top}.$   We have the following results on the stability of the Gram matrices and the uniform sieve approximation error.

\begin{proposition}
\label{thm:uniform_profiles_lowlevel}
Suppose that \autoref{ass:fixed_sampling}, \ref{ass:index_regular},
\ref{ass:sieve_stability}, and \ref{ass:sieve_growth} hold. Then with probability approaching one,
\begin{align}
 \frac12I_{q_{1n}+1}
 \preceq\widehat{\overline\Gamma}_{1,n}(\delta)
 \preceq\frac32I_{q_{1n}+1}, \qquad 
 \frac12I_{(q_{2n}+1)^2}
 \preceq\widehat{\overline\Gamma}_{2,n}(\delta,\beta)
 \preceq\frac32I_{(q_{2n}+1)^2}
\end{align}
hold uniformly over $\delta\in\mathcal H_1(c_H)$ in the first display and over
 $(\delta,\beta)\in\mathcal C_1\times\mathcal H_2(c_H)$ in the second.
  Moreover, we have that 
  \begin{align}
 &\sup_{\delta\in\mathcal H_1(c_H)}
 \norm{\widehat M_{1,n}(\delta)-M_1(\delta)}
=O_p(\eta_{1n}),
 \label{eq:uniform_score_delta_low}\\
 &\sup_{\delta\in\mathcal H_1(c_H)}
 \norm{D_T\widehat M_{1,n}(\delta)-D_TM_1(\delta)}_{\op}=O_p\!\left(q_{1n}^{-(s_1-1)}+q_{1n}^{9/2}\sqrt{\frac{\log n}{n}}+q_{1n}^{6}\frac{\log n}{n}\right),
\label{eq:uniform_derivative_delta_low}\\
 &\sup_{\delta\in\mathcal C_1,
                  \beta\in\mathcal H_2(c_H)}
 \norm{\widehat M_{2,n}(\beta;\delta)-M_2(\beta;\delta)}
 =O_p(\eta_{2n}),
 \label{eq:uniform_score_beta_low}\\
 &\sup_{\delta\in\mathcal C_1,
                  \beta\in\mathcal H_2(c_H)}
 \norm{D_{T,\beta}\widehat M_{2,n}(\beta;\delta)
       -D_{T,\beta}M_2(\beta;\delta)}_{\op}=O_p\!\left(q_{2n}^{-(s_2-1)}+q_{2n}^{7}\sqrt{\frac{\log n}{n}}+q_{2n}^{10}\frac{\log n}{n}\right),
\label{eq:uniform_derivative_betabeta_low}\\
&\sup_{\delta\in\mathcal C_1,
                  \beta\in\mathcal H_2(c_H)}
 \norm{D_{T,\delta}\widehat M_{2,n}(\beta;\delta)
       -D_{T,\delta}M_2(\beta;\delta)}_{\op}
 =O_p\!\left(q_{2n}^{-(s_2-1)}+q_{2n}^{7}\sqrt{\frac{\log n}{n}}+q_{2n}^{10}\frac{\log n}{n}\right).
\label{eq:uniform_derivative_betadelta_low}
\end{align} 
\end{proposition}
By \autoref{thm:uniform_profiles_lowlevel}, with probability
approaching one, the normalized empirical Gram matrices
$\widehat{\overline{\Gamma}}_{1,n}(\delta)$ and
$\widehat{\overline{\Gamma}}_{2,n}(\delta,\beta)$ are nonsingular
simultaneously over their respective parameter domains.
Since the normalization is an invertible change of basis,
the raw empirical Gram matrices in \eqref{eq:first_gram}
and \eqref{eq:sample_gram} are also nonsingular on the same
event, and the corresponding least-squares coefficients
are uniquely defined. For the tangent derivative
approximations, bounds on the operator norm of the errors
suffice, since they control for the approximation errors
uniformly over all unit tangent directions.

 \subsection{Sample global self-mapping, entry, and local contraction}

Using the uniform approximation results from the previous section, we can study the properties of the sample updates. 
Define the sample maps
  \begin{align}
 \widehat{\mathcal U}_{1,n}(\delta)
 &=\Retr(\delta-\gamma_1\widehat M_{1,n}(\delta)),
 \label{eq:sample_update_delta}\\
 \widehat{\mathcal U}_{2,n}(\beta;\delta)
 &=\Retr(\beta-\gamma_2\widehat M_{2,n}(\beta;\delta)).
 \label{eq:sample_update_beta}
\end{align} 
We have the following results. 
\begin{proposition}
\label{thm:sample_global_entry}
Suppose that \autoref{ass:fixed_sampling}--\ref{ass:numerical} hold.
The following statements hold.
\begin{enumerate}[label=(\roman*),leftmargin=2em]
 \item With probability approaching one, the first-stage sample update maps every direction in $\mathcal{H}_1(c_H)$ into $\mathcal{H}_1(c_H)$, and moreover, 
   \begin{equation}
 \inf_{\delta\in\mathcal H_1(c_H)}
  (\delta_0^{\top}\widehat{\mathcal U}_{1,n}(\delta)-c_H)
  \ge\frac{1}{2}\omega_1(c_H)>0.
  \label{eq:sample_global_selfmap_delta}
 \end{equation} On
 $\mathcal H_1(c_H)\setminus
 \operatorname{int}(\mathcal C_1)$, the alignment gain is at least
 $\kappa_1(r_1)/2$, and the stopping rule is not met.
 Consequently, every first-stage trajectory initialized in
 $\mathcal H_1(c_H)$ remains there and enters $\mathcal C_1$ after
 at most $\overline K_1$ iterations, where 
 \begin{equation}
  \overline K_1
  =\left\lceil\frac{2(1-c_H)}{\kappa_1(r_1)}\right\rceil+1.
  \label{eq:sample_entry_bound_delta}
 \end{equation}
 \item For every sequence $\delta_n\in\Sphere^{p_Z-1}$ satisfying
 $\norm{\delta_n-\delta_0}=o_p(1)$, the following holds with probability
 approaching one. Uniformly over
 $\beta\in\mathcal H_2(c_H)$, the outcome sample map  with plug-in 
 $\delta_n$ satisfies
   \begin{equation}
 \inf_{\beta\in\mathcal H_2(c_H)}
  (\beta_0^{\top}\widehat{\mathcal U}_{2,n}(\beta;\delta_n)-c_H)
  \ge\frac{1}{2}\omega_2(c_H)>0.
  \label{eq:sample_global_selfmap_beta}
 \end{equation} 
 Thus it maps $\mathcal H_2(c_H)$ into $\mathcal H_2(c_H)$.  On
 $\mathcal H_2(c_H)\setminus
 \operatorname{int}(\mathcal C_2)$, the alignment gain is at least
 $\kappa_2(r_2)/2$, the stopping rule is not met, and every
 outcome trajectory initialized in $\mathcal H_2(c_H)$ remains there and
 enters $\mathcal C_2$ after at most
 \begin{equation}
  \overline K_2
  =\left\lceil\frac{2(1-c_H)}{\kappa_2(r_2)}\right\rceil+1
  \label{eq:sample_entry_bound_beta}
 \end{equation}
 iterations.
\end{enumerate}
\end{proposition}

\autoref{thm:sample_global_entry} is the sample counterpart of the population global self-mapping and
entry results.  The uniform sample approximation error   is small relative to the lower-bounded inward
margin of the population map on $\mathcal H_j(c_H)$ and relative to the fixed
alignment gain on the compact transition region.  Thus sampling noise cannot
move a trajectory out of the global region and it cannot trigger the
stopping rule before the trajectory enters the same local neighborhood used
for contraction. 

The next result establishes self-mapping and contraction after entry into the local neighborhood. 

\begin{proposition}
\label{thm:sample_contraction}
Suppose \autoref{ass:fixed_sampling}, \ref{ass:index_regular},
\ref{ass:sieve_stability}, \ref{ass:variation}(i)--(ii),
\ref{ass:sieve_growth}, and \ref{ass:numerical} hold. For the fixed local
neighborhoods defined in \eqref{eq:fixed_local_contraction_regions}, there exist
constants $\overline\rho_1,\overline\rho_2\in(0,1)$ such that  on an event of probability approaching one, the following hold. 
\begin{enumerate}[label=(\roman*),leftmargin=2em]
 \item the first-stage sample update maps $\mathcal C_1$ into itself and is a contraction with modulus $\overline\rho_1$; uniformly for $\delta\in\mathcal C_1$, the second-stage sample update maps $\mathcal C_2$ into itself and is a contraction  with modulus
 $\overline\rho_2$;
 \item the first-stage map has a unique fixed point
 $\widehat\delta_n^\dagger\in\mathcal C_1$, and for every
 $\delta\in\mathcal C_1$ the second-stage map has a unique fixed point
 $\widehat\beta_n^\dagger(\delta)\in\mathcal C_2$.  These fixed points
 solve the following equations:
   \begin{align}
  \Proj{\widehat\delta_n^\dagger}
  \widehat M_{1,n}(\widehat\delta_n^\dagger)&=0,
  \label{eq:sample_fixed_score_delta}\\
 \Proj{\widehat\beta_n^\dagger(\delta)}
  \widehat M_{2,n}(\widehat\beta_n^\dagger(\delta);\delta)&=0.
  \label{eq:sample_fixed_score_beta}
 \end{align} 
 \item if $\widehat\delta^{K_1}\in\mathcal C_1$, then
 \begin{equation}
  \norm{\widehat\delta^{K_1+k}-\widehat\delta_n^\dagger}
  \le\overline\rho_1^k
  \norm{\widehat\delta^{K_1}-\widehat\delta_n^\dagger},
  \qquad k\ge0.
  \label{eq:delta_iteration_to_fixed}
 \end{equation}
 Moreover, for any frozen $\delta\in\mathcal C_1$, if an outcome
 trajectory satisfies $\widehat\beta^{K_2}\in\mathcal C_2$, then
 \begin{equation}
  \norm{\widehat\beta^{K_2+k}-
        \widehat\beta_n^\dagger(\delta)}
  \le\overline\rho_2^k
  \norm{\widehat\beta^{K_2}-
        \widehat\beta_n^\dagger(\delta)},
  \qquad k\ge0.
  \label{eq:beta_iteration_to_fixed}
 \end{equation}
 For every strictly positive stopping tolerance, the increment
 stopping rule is consequently met after finitely many post-entry iterations.
\end{enumerate}
\end{proposition}

\autoref{thm:sample_contraction} is a high-probability sample analogue of \autoref{prop:primitive_geometry}. 
    The local results are conditional on entry: once an iterate is
in $\mathcal C_j$, all subsequent iterates remain there. Within the local neighborhood, the contraction gives geometric
convergence to the unique sample fixed point, so the
increment stopping rule is met after finitely many iterations for every positive tolerance.

Combining global entry and local contraction gives the convergence rates of the SS-BGD estimators. 

\begin{theorem}
\label{thm:sphere_consistency}
Suppose that \autoref{ass:fixed_sampling}--\ref{ass:numerical} hold. The local sample fixed points satisfy
\begin{align}
 &\norm{\widehat\delta_n^\dagger-\delta_0}
 =O_p(n^{-1/2}+q_{1n}^{-2s_1}),
 \label{eq:fixed_delta_rate}\\
&\norm{\widehat\beta_n^\dagger(\widehat\delta_n^\dagger)-\beta_0}
 =O_p(n^{-1/2}+q_{1n}^{-2s_1}+q_{2n}^{-2s_2}).
 \label{eq:fixed_beta_rate}
\end{align}
If \autoref{ass:initialization} also holds, we have that 
\begin{align}
  &\norm{\widehat\delta-\delta_0}
=O_p(n^{-1/2}+q_{1n}^{-2s_1}+\tau_{1,n}),
 \label{eq:delta_rate_final}\\
 &\norm{\widehat\beta_n^\dagger(\widehat\delta)-\beta_0}
 =O_p(n^{-1/2}+q_{1n}^{-2s_1}+q_{2n}^{-2s_2}+\tau_{1,n}),
 \label{eq:actual_beta_fixed_rate}\\
 &\norm{\widehat\beta-\beta_0}
 =O_p(n^{-1/2}+q_{1n}^{-2s_1}+q_{2n}^{-2s_2}
        +\tau_{1,n}+\tau_{2,n}).
 \label{eq:beta_rate_final}
\end{align}
\end{theorem}

\subsection{Asymptotic distribution}

This section develops the asymptotic linear representation of the SS-BGD estimators. We  impose the following additional rate conditions.

\begin{assumption}[Squared-bias undersmoothing and numerical accuracy]
\label{ass:rootn_lowlevel}
The sieve orders and positive stopping tolerances satisfy
\begin{align}
 \sqrt n\,q_{1n}^{-2s_1}\to0, \quad 
 \sqrt n\,q_{2n}^{-2s_2}\to0, \quad 
 \sqrt n(\tau_{1,n}+\tau_{2,n})\to0.
\end{align}
\end{assumption}

Define the influence functions of the two stages
\begin{align}
\varphi_{1i}
=\Tinv_{\delta_0}(\Phi_1)\xi_{1i}\eps_{1i}, \qquad 
\varphi_{2i}
=\Tinv_{\beta_0}(\Phi_2)
\left[P_D^{-1}D_i\xi_{2i}\eps_{2i}
-\Sigma_{21}\varphi_{1i}\right].
\end{align}
We have the following asymptotic linear representation for the first- and second-stage estimators. 
\begin{theorem}
\label{thm:sphere_ALR}
Suppose that the assumptions in \autoref{thm:sphere_consistency} including \autoref{ass:initialization} hold.
If \autoref{ass:rootn_lowlevel} also holds, then
\begin{align}
\sqrt n(\widehat\delta-\delta_0)
&=\frac{1}{\sqrt n}\sum_{i=1}^n\varphi_{1i}+o_p(1),
\label{eq:firststage_ALR_sphere}\\
\sqrt n(\widehat\beta-\beta_0)
&=\frac{1}{\sqrt n}\sum_{i=1}^n\varphi_{2i}+o_p(1).
\label{eq:secondstage_ALR_sphere}
\end{align} 
\end{theorem}
We can see that the first linear representation is driven only by the residualized selection score. However, since the selection direction is estimated, the
outcome representation contains both its own residualized selected-sample score
and the correction $-\Sigma_{21}\varphi_{1i}$ induced by first-stage estimation.  Using this asymptotic linear representation, we can further obtain the asymptotic normality of the estimators. Define
\begin{equation}
 \varphi_i
 =\begin{pmatrix}\varphi_{1i}\\\varphi_{2i}\end{pmatrix},
 \qquad
 V=\E(\varphi_i\varphi_i^{\top}).
 \label{eq:V_population}
\end{equation}
The following result gives the asymptotic distribution of the SS-BGD estimators. 

\begin{corollary}
\label{cor:joint_clt}
Under the conditions of  \autoref{thm:sphere_ALR}, there holds 
\begin{equation}
\sqrt n
\begin{pmatrix}
\widehat\delta-\delta_0\\
\widehat\beta-\beta_0
\end{pmatrix}
\Longrightarrow N(0,V).
\label{eq:joint_clt}
\end{equation}
\end{corollary}
Note that the above asymptotic joint distribution is degenerate because  the covariance matrix $V$ is singular due to the fact that
$\delta_0^{\top}\varphi_{1i}=0$ and
$\beta_0^{\top}\varphi_{2i}=0$ almost surely.

\section{Inference}\label{sec:inference}

The asymptotic linear representations and normal distribution established in \autoref{thm:sphere_ALR} and \autoref{cor:joint_clt}
lead to feasible plug-in inference after  the algorithm-based estimators have been constructed.  This section discusses the consistent estimation of the covariance matrix  $V$. 
Throughout this section, all first-stage quantities are evaluated at the
reported $\widehat\delta$, and all second-stage quantities are evaluated at
$(\widehat\delta,\widehat\beta)$.  The sieve orders are the same as those used
for estimation.

\subsection{Feasible residualized Jacobians}\label{sec:feasible_jacobians}
We first define quantities constructed using $\widehat \delta$ and $\widehat\beta$. Let $
 \widehat A_i=Z_i^{\top}\widehat\delta$, $\widehat B_i=X_i^{\top}\widehat\beta$, and $
 \widehat P_D=S_n/n,$ where recall that $S_n=\sum_{i=1}^nD_i$.  
Let $P_{1n}$ be the   $n\times \left(q_{1n}+1\right)$ matrix with $i$-th row
  $p_{1,q_{1n}}(t(\widehat A_i))^{\top}$. Then $
 \widehat\pi_{1,n}(\widehat\delta)
 =(P_{1n}^{\top}P_{1n})^{-1}P_{1n}^{\top}D$ and $
 \widehat B_{1,n}(\widehat\delta)
 =(P_{1n}^{\top}P_{1n})^{-1}P_{1n}^{\top}Z,$ where $D$ and $Z$ stack $D_i$ and $Z_i^{\top}$ over $i$, and $ \widehat\pi_{1,n}(\widehat\delta)$ and $\widehat B_{1,n}(\widehat\delta)$ are defined in \autoref{sec:estimation}.
For each observation, write
  $ 
 \widehat F_i
 =\widehat F_n(\widehat A_i;\widehat\delta)$ and $
 \widehat\mu_{1i}
 =\widehat\mu_{1,n}(\widehat A_i;\widehat\delta).$ 
The raw-index derivative of the fitted selection probability is defined as $
 \widehat F_i^{\prime}
 =t'(\widehat A_i)
 p_{1,q_{1n}}'(t(\widehat A_i))^{\top}
 \widehat\pi_{1,n}(\widehat\delta).$ 
Define  $ 
 \widehat\xi_{1i}
 =\Proj{\widehat\delta}(Z_i-\widehat\mu_{1i}).$ 
The projector is asymptotically redundant because
$\delta_0^{\top}\xi_{1i}=0$ pointwise, but the above projection removes any finite-sieve component that is parallel to $\widehat\delta$.

For the second stage, restrict all the calculations to observations
with $D_i=1$.  Let $P_{2n}$ be the   $S_n\times \left((q_{2n}+1)^2\right)$ matrix with selected rows $ 
 p_{2,q_{2n}}(t(\widehat A_i),t(\widehat B_i))^{\top}.$ 
 Writing $Y_s,X_s,Z_s$ for the selected rows, the quantities defined in \autoref{sec:second_step} are given by  $ 
 \widehat\pi_{2,n}(\widehat\delta,\widehat\beta)
 =(P_{2n}^{\top}P_{2n})^{-1}P_{2n}^{\top}Y_s$ and $
 \widehat B_{2,n}(\widehat\delta,\widehat\beta)
 =(P_{2n}^{\top}P_{2n})^{-1}P_{2n}^{\top}X_s$; in addition, define $\widehat\nu_{2,n}(a,b;\widehat\delta,\widehat\beta)
 =Z_s^{\top}P_{2n}(P_{2n}^{\top}P_{2n})^{-1}
   p_{2,q_{2n}}(t(a),t(b)).$ 
For $i$ with $D_i = 1$, write $
 \widehat G_i
 =\widehat G_n(\widehat A_i,\widehat B_i;
                  \widehat\delta,\widehat\beta),$ $
 \widehat\mu_{2i}
 =\widehat\mu_{2,n}(\widehat A_i,\widehat B_i;
                      \widehat\delta,\widehat\beta),
$ and $
 \widehat\nu_{2i}
 =\widehat\nu_{2,n}(\widehat A_i,\widehat B_i;
                      \widehat\delta,\widehat\beta)
 $. 
The raw-index partial derivatives of the fitted selected-response surface with respect to the first- and second-stage indices are
denoted by superscripts $(a)$ and $(b)$: $ 
\widehat G_i^{(a)}
=t'(\widehat A_i)
   \partial_1p_{2,q_{2n}}(t(\widehat A_i),t(\widehat B_i))^{\top}
   \widehat\pi_{2,n}(\widehat\delta,\widehat\beta)$ and $\widehat G_i^{(b)}
 =t'(\widehat B_i)
   \partial_2p_{2,q_{2n}}(t(\widehat A_i),t(\widehat B_i))^{\top}
   \widehat\pi_{2,n}(\widehat\delta,\widehat\beta).$ 
Define the tangent residuals $
 \widehat\xi_{2i}
 =\Proj{\widehat\beta}(X_i-\widehat\mu_{2i})$ and $
 \widehat\zeta_{2i}
 =\Proj{\widehat\delta}(Z_i-\widehat\nu_{2i})$.

The feasible Jacobian and generated-index matrices are defined as
\begin{align}
 \widehat\Phi_1
 &=\frac{1}n\sum_{i=1}^n
 \widehat F_i^{\prime}
 \widehat\xi_{1i}\widehat\xi_{1i}^{\top},
 \label{eq:Psi_delta_hat}\\
 \widehat\Phi_2
 &=\frac{1}{S_n}\sum_{i=1}^nD_i
 \widehat G_i^{(b)}
 \widehat\xi_{2i}\widehat\xi_{2i}^{\top},
 \label{eq:Psi_beta_hat}\\
 \widehat\Sigma_{21}
 &=\frac{1}{S_n}\sum_{i=1}^nD_i
 \widehat G_i^{(a)}
 \widehat\xi_{2i}\widehat\zeta_{2i}^{\top}.
 \label{eq:Sigma_hat}
\end{align}
The following theorem shows that the above feasible quantities are consistent for their population counterparts.
\begin{theorem}
\label{thm:feasible_jacobians}
Suppose that the assumptions of  \autoref{thm:sphere_ALR} hold with
$s_1\ge4$ and $s_2\ge5$. Then
\begin{align}
 &\norm{\widehat\Phi_1-\Phi_1}_{\op}=o_p(1), \qquad\norm{\widehat\Phi_2-\Phi_2}_{\op} =o_p(1),
 \label{eq:Psi_consistency}\\
 &\norm{\widehat\Sigma_{21}-\Sigma_{21}}_{\op}=o_p(1),
 \qquad \widehat P_D-P_D=o_p(1).
 \label{eq:Sigma_consistency}
\end{align}
Moreover, with probability approaching one, the tangent blocks of
$\widehat\Phi_1$ and $\widehat\Phi_2$ are positive definite and
\begin{align}
 \norm{\mathcal J_{\widehat \delta}(\widehat\Phi_1)-
       \Tinv_{\delta_0}(\Phi_1)}_{\op}&=o_p(1),
 \label{eq:Jdelta_consistency}\\
 \norm{\mathcal J_{\widehat \beta}(\widehat \Phi_2)-
       \Tinv_{\beta_0}(\Phi_2)}_{\op}&=o_p(1).
 \label{eq:Jbeta_consistency}
\end{align}

\end{theorem}

\subsection{Covariance estimation and plug-in inference}
\label{sec:plugin_if}

Let 
 $\widehat\eps_{1i} =D_i-\widehat F_i$  and $
 \widehat\eps_{2i}=Y_i-\widehat G_i$ for $D_i=1.$
The feasible influence functions are given by 
 $\widehat\varphi_{1i}
 =\mathcal J_{\widehat \delta}(\widehat\Phi_1)
   \widehat\xi_{1i}\widehat\eps_{1i}$ and $
 \widehat\varphi_{2i}
 =\mathcal J_{\widehat \beta}(\widehat\Phi_2)[\widehat P_D^{-1}D_i
   \widehat\xi_{2i}\widehat\eps_{2i}
   -\widehat\Sigma_{21}\widehat\varphi_{1i}].$
The selected-score product is defined to be zero when $D_i=0$.
Stack
\begin{equation}
 \widehat\varphi_i
 =\begin{pmatrix}
   \widehat\varphi_{1i}\\
   \widehat\varphi_{2i}
  \end{pmatrix},
 \qquad
 \overline{\widehat\varphi}
 =\frac{1}n\sum_{i=1}^n\widehat\varphi_i,
 \label{eq:stacked_IF_hat}
\end{equation}
and define the covariance estimator as 
\begin{equation}
 \widehat V
 =\frac{1}n\sum_{i=1}^n
 (\widehat\varphi_i-\overline{\widehat\varphi})
 (\widehat\varphi_i-\overline{\widehat\varphi})^{\top}.
 \label{eq:Vhat_ambient}
\end{equation}
Thus $\widehat V/n$ estimates the first-order asymptotic covariance of
$(\widehat\delta^{\top},\widehat\beta^{\top})^{\top}$.  Let $\widehat V_{11}$,
$\widehat V_{12}$, and $\widehat V_{22}$ denote the
corresponding blocks of $\widehat V$.
Note that the estimator \eqref{eq:Vhat_ambient} is invariant to the choice of
tangent bases.
We have the following result.

\begin{theorem}
\label{thm:plugin_covariance}
Under the conditions of \autoref{thm:feasible_jacobians}, there hold 
\begin{align}
 \frac{1}n\sum_{i=1}^n
 \norm{\widehat\varphi_{1i}-\varphi_{1i}}^2
 &=o_p(1),
 \label{eq:L2_IF_delta}\\
 \frac{1}n\sum_{i=1}^n
 \norm{\widehat\varphi_{2i}-\varphi_{2i}}^2
 &=o_p(1).
 \label{eq:L2_IF_beta}
\end{align}
Consequently,
\begin{equation}
 \norm{\widehat V-V}_{\op}=o_p(1).
 \label{eq:Vhat_consistency}
\end{equation}
\end{theorem}

\autoref{thm:plugin_covariance} shows that the feasible influence functions converge to their population counterparts in
empirical mean square.  Averaging their outer products therefore consistently
estimates the joint covariance, including both cross-equation sampling
dependence and the generated-selection-index correction.

Given the consistent estimator of $V$, we can conduct plug-in inference for $\delta_0$ and $\beta_0$. Let  $
 \vartheta_0=(\delta_0^{\top}, \beta_0^{\top})^{\top}$ and $ \widehat\vartheta=(\widehat \delta^{\top}, \widehat\beta^{\top})^{\top}$. 
Although $V$ is singular, any low-dimensional   function of the true parameter vector allows for ordinary first-order inference when its asymptotic variance matrix is strictly positive definite. We can then use a Wald statistic to provide a test for such a function.

\begin{theorem}
\label{thm:wald_inference}
Suppose that all the conditions in \autoref{thm:plugin_covariance} hold. Then

\begin{enumerate}[label=(\roman*),leftmargin=2em]
\item Let $\mathcal{F}:\R^{p_Z+p_X}\to\R^m$ be continuously differentiable in a
neighborhood of $\vartheta_0$ with Jacobian $\partial \mathcal F$,  and suppose that 
$\partial \mathcal F(\vartheta_0)V(\partial \mathcal F(\vartheta_0))^{\top}$ is positive definite.  If the null hypothesis is
$H_0: \mathcal{F}(\vartheta_0)=f_0$, define $\widehat {\partial \mathcal{F}}=\partial \mathcal{F}(\widehat\vartheta)$ and
  \begin{equation}
  W_n(\mathcal{F},f_0)
 =n(\mathcal F(\widehat\vartheta)-f_0)^{\top}
 (\widehat {\partial \mathcal F}\widehat V(\widehat {\partial \mathcal F})^{\top})^{-1}
 (\mathcal{F}(\widehat\vartheta)-f_0).
 \label{eq:general_wald}
 \end{equation} 
Then under $H_0$,
\begin{equation}
 W_n(\mathcal{F},f_0)\Longrightarrow\chi_m^2.
 \label{eq:general_wald_limit}
\end{equation}

\item For a fixed vector $a$
with $a^{\top}Va>0$,
  \begin{equation}
 \frac{\sqrt n\,a^{\top}(\widehat\vartheta-\vartheta_0)}{(a^{\top}\widehat Va)^{1/2}}
 \Longrightarrow N(0,1).
 \label{eq:linear_contrast_normal}
\end{equation} 
\end{enumerate}
\end{theorem}

\section{Monte Carlo Simulation}\label{sec:simulation}\label{mcsimulations}

\subsection{Design and implementation}\label{sec:mc:design}

\textit{The Setup.} This section conducts extensive Monte Carlo simulations to evaluate the finite-sample performance of the proposed SS-BGD algorithms. We consider the data generating process
\begin{equation}\label{eq:mc:dgp}
D_i = \1\{Z_i^{\top}\delta_0 - U_i \geq 0\},
\quad
Y_i = D_i \cdot \1\{X_i^{\top}\beta_0 - V_i \geq 0\}.
\end{equation}Each stage has $p=50$ regressors, half of which are  standardized $\chi^2(1)$ variables with zero mean and unit variance and the other half Rademacher variables. The two equations share the first ten  continuous regressors and all discrete regressors, and for each equation the regressors are independent of each other.   The true $\delta_0$ and $\beta_0$ are equally spaced grids normalized to the unit sphere, with forty-eight nonzero coordinates on the common magnitude grid $k/\sqrt{9800}$, $k=1,\dots,24$ (a $24{:}1$ range of signal strengths, each magnitude once per regressor block) and two exact zeros. The disturbances $U_i$ and $V_i$ are generated as
\begin{equation}\label{eq:mc:err}
U_i = \sigma e_{1i}, \qquad V_i = \rho U_i + \sqrt{1-\rho^2}\,\sigma e_{2i},
\qquad \sigma = \mathrm{SNR}^{-1/2}.
\end{equation}
$e_{1i}, e_{2i}$ are i.i.d.\ standardized draws from one of three laws: a skew normal with shape $\alpha=5$ (skewness $0.85$), the mixture $0.25\,N(-3,0.5^2)+0.75\,N(1,1)$ (skewness $-0.58$), and $N(0,1)$. The first two setups of $e_{1i}$ and $e_{2i}$ use nonnormal marginal disturbances and  non-Gaussian dependence; when $\rho=0$, the disturbances are independent by construction. Setup 3 makes $(U,V)$ exactly bivariate normal, so the parametric benchmarks are correctly specified. SNR  is the  signal-to-noise ratio,  that is, the variance of each index relative to that of its disturbance.  In the simulation, we consider $\rho \in \{-0.8,$ $-0.5,$ $-0.2,$ $0,$ $0.2,$ $0.5,$ $0.8\}$ at $\mathrm{SNR}=1$ and $\mathrm{SNR} \in \{0.5, 2\}$ at $\rho=-0.8$. For each setup, we consider two sample sizes $n \in \{25{,}000, 50{,}000\}$. The above combinations of setups  amount to a total of 54 designs, each of which is analyzed by $R=1{,}000$ replications. Common random numbers are used across $\rho$ cells so the first-stage data do not change with $\rho$.

\textit{Competing Methods and Implementations.} We compare  the two-step nonlinear least squares based on bivariate-normal selection probabilities (2NLS),   the joint MLE based on bivariate-probit selection likelihood (MLE), and the proposed SS-BGD methods. The first two methods are parametric, and their estimated slopes are normalized to the unit sphere to make all estimators comparable.  Legendre sieves in arctan-compactified indices are used with order $(q_{1n}, q_{2n})=(20, 9)$ when $n = 25{,}000$ and $(q_{1n}, q_{2n}) = (25, 10)$ when $n = 50{,}000$. Unit step sizes $\gamma_1 = \gamma_2 = 1$ are used. The initial values of both stages are chosen as the Probit estimators, where for the second stage Probit estimation is applied to the selected individuals. We also choose tolerance  $10^{-6}$ at both stages, which is applied to the increment after a minimum of $50$ iterations. For inference,  coordinatewise SS-BGD standard errors are computed based on  \autoref{sec:inference}. Finally, all simulations and empirical applications below are implemented in MATLAB R2024b and executed on a Dell XPS 16 with an Intel Core Ultra 9 185H processor (16 cores, 2.5 GHz) and 64 GB of RAM.

For each stage of estimation, we report  the relative absolute bias that is averaged  across nonzero coefficients  and the average over all fifty coordinates of the per-coefficient root mean squared error. The relative bias measures the bias of each estimate relative to the magnitude of the true coefficient.  We also report the  average relative bias of different groups of coefficients based on the magnitude of the true coefficients. For inference we report the per-coefficient coverage  rates of nominal $95\%$ confidence intervals (average, minimum, maximum over coordinates) and ``r.SE,''  which is the mean over coordinates of the average plug-in standard error divided by the Monte Carlo standard deviation of the estimates.

\begin{table}[t]
\setstretch{1}\footnotesize\centering
\setlength{\tabcolsep}{3pt}
\caption{First-stage estimates of $\delta_0$: average relative bias and RMSE.}
\label{tab:delta}
\begin{tabular*}{\textwidth}{@{\extracolsep{\fill}} ll ccc ccc ccc @{}}
\toprule
 & & \multicolumn{3}{c}{\makecell{Setup 1\\skew normal}} & \multicolumn{3}{c}{\makecell{Setup 2\\asymmetric mixture}} & \multicolumn{3}{c}{\makecell{Setup 3\\joint normal}} \\
\cmidrule(lr){3-5} \cmidrule(lr){6-8} \cmidrule(lr){9-11}
$n$ & SNR & \multicolumn{1}{c}{2NLS} & \multicolumn{1}{c}{MLE} & \multicolumn{1}{c}{SS-BGD} & \multicolumn{1}{c}{2NLS} & \multicolumn{1}{c}{MLE} & \multicolumn{1}{c}{SS-BGD} & \multicolumn{1}{c}{2NLS} & \multicolumn{1}{c}{MLE} & \multicolumn{1}{c}{SS-BGD} \\
\midrule
\multicolumn{11}{@{}l}{\textit{Panel A: average relative bias}} \\
25{,}000 & 0.5 & 0.0108 & 0.0282 & 0.0068 & 0.0201 & 0.0422 & 0.0066 & 0.0048 & 0.0045 & 0.0046 \\
 & 1 & 0.0072 & 0.0216 & 0.0048 & 0.0111 & 0.0241 & 0.0040 & 0.0039 & 0.0041 & 0.0039 \\
 & 2 & 0.0047 & 0.0142 & 0.0036 & 0.0059 & 0.0117 & 0.0029 & 0.0026 & 0.0027 & 0.0024 \\
\addlinespace
50{,}000 & 0.5 & 0.0078 & 0.0272 & 0.0038 & 0.0204 & 0.0419 & 0.0035 & 0.0030 & 0.0029 & 0.0028 \\
 & 1 & 0.0048 & 0.0197 & 0.0025 & 0.0122 & 0.0251 & 0.0028 & 0.0024 & 0.0022 & 0.0022 \\
 & 2 & 0.0029 & 0.0120 & 0.0018 & 0.0058 & 0.0121 & 0.0020 & 0.0020 & 0.0017 & 0.0019 \\
\midrule
\multicolumn{11}{@{}l}{\textit{Panel B: root mean squared error}} \\
25{,}000 & 0.5 & 0.0126 & 0.0122 & 0.0122 & 0.0131 & 0.0140 & 0.0127 & 0.0123 & 0.0117 & 0.0121 \\
 & 1 & 0.0095 & 0.0091 & 0.0091 & 0.0099 & 0.0099 & 0.0094 & 0.0095 & 0.0089 & 0.0091 \\
 & 2 & 0.0075 & 0.0070 & 0.0070 & 0.0078 & 0.0072 & 0.0072 & 0.0075 & 0.0069 & 0.0071 \\
\addlinespace
50{,}000 & 0.5 & 0.0089 & 0.0088 & 0.0086 & 0.0095 & 0.0107 & 0.0089 & 0.0087 & 0.0083 & 0.0085 \\
 & 1 & 0.0067 & 0.0066 & 0.0064 & 0.0071 & 0.0074 & 0.0067 & 0.0067 & 0.0063 & 0.0064 \\
 & 2 & 0.0053 & 0.0050 & 0.0049 & 0.0055 & 0.0052 & 0.0051 & 0.0053 & 0.0048 & 0.0050 \\
\bottomrule
\end{tabular*}
\par\vspace{3pt}\begin{minipage}{\textwidth}\footnotesize\textit{Notes:} Average relative bias is the mean over the 48 nonzero coefficients of $|\widehat{\mathrm E}[\hat\delta_j]-\delta_{0j}|/|\delta_{0j}|$, and RMSE is the mean over all 50 coefficients of $(\widehat{\mathrm E}(\hat\delta_j-\delta_{0j})^2)^{1/2}$, both of which are computed from $R=1{,}000$ replications. 2NLS is the two-step estimator built on bivariate-normal selection probabilities, MLE the joint maximum-likelihood estimator of the bivariate-probit selection model, and SS-BGD the proposed estimator; the parametric estimators are correctly specified in Setup~3 and misspecified in Setups 1 and 2. All cells use $\rho=-0.8$. The first-stage data are common across $\rho$ (common random numbers), so the 2NLS and SS-BGD first-stage estimates are identical across $\rho$; the MLE first stage varies with $\rho$ through the joint likelihood by at most $0.0092$ in bias and $0.0004$ in RMSE across the seven $\rho$ cells at SNR $=1$.\end{minipage}
\end{table}

\begin{table}[t!]
\setstretch{1}\footnotesize\centering
\setlength{\tabcolsep}{3pt}\renewcommand{\arraystretch}{0.9}
\caption{Second-stage estimates of $\beta_0$: average relative bias and RMSE.}
\label{tab:beta}
\label{tab:beta_bias}
\label{tab:beta_rmse}
\begin{tabular*}{\textwidth}{@{\extracolsep{\fill}} llc ccc ccc ccc @{}}
\toprule
 & & & \multicolumn{3}{c}{\makecell{Setup 1\\skew normal}} & \multicolumn{3}{c}{\makecell{Setup 2\\asymmetric mixture}} & \multicolumn{3}{c}{\makecell{Setup 3\\joint normal}} \\
\cmidrule(lr){4-6} \cmidrule(lr){7-9} \cmidrule(lr){10-12}
$n$ & SNR & $\rho$ & \multicolumn{1}{c}{2NLS} & \multicolumn{1}{c}{MLE} & \multicolumn{1}{c}{SS-BGD} & \multicolumn{1}{c}{2NLS} & \multicolumn{1}{c}{MLE} & \multicolumn{1}{c}{SS-BGD} & \multicolumn{1}{c}{2NLS} & \multicolumn{1}{c}{MLE} & \multicolumn{1}{c}{SS-BGD} \\
\midrule
\multicolumn{12}{@{}l}{\textit{Panel A: average relative bias}} \\
25{,}000 & 1 & $-0.8$ & 0.0601 & 0.1668 & 0.0061 & 0.1488 & 0.1830 & 0.0130 & 0.0143 & 0.0068 & 0.0136 \\
 &  & $-0.5$ & 0.0458 & 0.2066 & 0.0057 & 0.1419 & 0.1768 & 0.0080 & 0.0113 & 0.0080 & 0.0113 \\
 &  & $-0.2$ & 0.0134 & 0.0659 & 0.0062 & 0.0700 & 0.0970 & 0.0072 & 0.0089 & 0.0069 & 0.0098 \\
 &  & $\phantom{-}0.0$ & 0.0108 & 0.0240 & 0.0074 & 0.0177 & 0.0287 & 0.0086 & 0.0090 & 0.0084 & 0.0095 \\
 &  & $\phantom{-}0.2$ & 0.0179 & 0.0170 & 0.0093 & 0.0245 & 0.0317 & 0.0116 & 0.0072 & 0.0073 & 0.0073 \\
 &  & $\phantom{-}0.5$ & 0.0456 & 0.0437 & 0.0094 & 0.0222 & 0.1128 & 0.0170 & 0.0118 & 0.0075 & 0.0085 \\
 &  & $\phantom{-}0.8$ & 0.0491 & 0.0633 & 0.0100 & 0.0322 & 0.0413 & 0.0245 & 0.0150 & 0.0070 & 0.0077 \\
\addlinespace
 & 0.5 & $-0.8$ & 0.1096 & 0.2441 & 0.0145 & 0.2609 & 0.2996 & 0.0308 & 0.0210 & 0.0091 & 0.0208 \\
 & 2 & $-0.8$ & 0.0202 & 0.0968 & 0.0037 & 0.0615 & 0.0887 & 0.0056 & 0.0087 & 0.0048 & 0.0075 \\
\addlinespace
50{,}000 & 1 & $-0.8$ & 0.0606 & 0.1642 & 0.0064 & 0.1404 & 0.1811 & 0.0056 & 0.0046 & 0.0040 & 0.0038 \\
 &  & $-0.5$ & 0.0469 & 0.2059 & 0.0035 & 0.1411 & 0.1783 & 0.0049 & 0.0050 & 0.0031 & 0.0035 \\
 &  & $-0.2$ & 0.0145 & 0.0672 & 0.0035 & 0.0684 & 0.0969 & 0.0043 & 0.0033 & 0.0027 & 0.0028 \\
 &  & $\phantom{-}0.0$ & 0.0079 & 0.0216 & 0.0040 & 0.0183 & 0.0302 & 0.0043 & 0.0036 & 0.0034 & 0.0037 \\
 &  & $\phantom{-}0.2$ & 0.0176 & 0.0176 & 0.0037 & 0.0211 & 0.0296 & 0.0067 & 0.0048 & 0.0046 & 0.0045 \\
 &  & $\phantom{-}0.5$ & 0.0446 & 0.0441 & 0.0050 & 0.0319 & 0.1192 & 0.0058 & 0.0053 & 0.0044 & 0.0043 \\
 &  & $\phantom{-}0.8$ & 0.0452 & 0.0635 & 0.0058 & 0.0144 & 0.0474 & 0.0070 & 0.0090 & 0.0033 & 0.0070 \\
\addlinespace
 & 0.5 & $-0.8$ & 0.1184 & 0.2453 & 0.0096 & 0.2502 & 0.2987 & 0.0148 & 0.0091 & 0.0042 & 0.0079 \\
 & 2 & $-0.8$ & 0.0198 & 0.0950 & 0.0038 & 0.0574 & 0.0896 & 0.0040 & 0.0027 & 0.0028 & 0.0030 \\
\midrule
\multicolumn{12}{@{}l}{\textit{Panel B: root mean squared error}} \\
25{,}000 & 1 & $-0.8$ & 0.0118 & 0.0133 & 0.0112 & 0.0161 & 0.0160 & 0.0146 & 0.0128 & 0.0119 & 0.0126 \\
 &  & $-0.5$ & 0.0129 & 0.0156 & 0.0123 & 0.0159 & 0.0157 & 0.0144 & 0.0134 & 0.0127 & 0.0132 \\
 &  & $-0.2$ & 0.0136 & 0.0137 & 0.0132 & 0.0145 & 0.0144 & 0.0142 & 0.0137 & 0.0131 & 0.0135 \\
 &  & $\phantom{-}0.0$ & 0.0139 & 0.0136 & 0.0135 & 0.0139 & 0.0138 & 0.0139 & 0.0138 & 0.0131 & 0.0135 \\
 &  & $\phantom{-}0.2$ & 0.0139 & 0.0135 & 0.0136 & 0.0138 & 0.0137 & 0.0135 & 0.0138 & 0.0132 & 0.0135 \\
 &  & $\phantom{-}0.5$ & 0.0138 & 0.0133 & 0.0133 & 0.0141 & 0.0142 & 0.0134 & 0.0137 & 0.0130 & 0.0133 \\
 &  & $\phantom{-}0.8$ & 0.0126 & 0.0122 & 0.0121 & 0.0149 & 0.0133 & 0.0141 & 0.0132 & 0.0122 & 0.0128 \\
\addlinespace
 & 0.5 & $-0.8$ & 0.0154 & 0.0178 & 0.0140 & 0.0230 & 0.0231 & 0.0204 & 0.0165 & 0.0156 & 0.0165 \\
 & 2 & $-0.8$ & 0.0094 & 0.0098 & 0.0091 & 0.0115 & 0.0109 & 0.0108 & 0.0102 & 0.0094 & 0.0099 \\
\addlinespace
50{,}000 & 1 & $-0.8$ & 0.0086 & 0.0108 & 0.0079 & 0.0123 & 0.0128 & 0.0104 & 0.0090 & 0.0084 & 0.0089 \\
 &  & $-0.5$ & 0.0093 & 0.0128 & 0.0086 & 0.0121 & 0.0125 & 0.0101 & 0.0095 & 0.0090 & 0.0093 \\
 &  & $-0.2$ & 0.0096 & 0.0100 & 0.0093 & 0.0105 & 0.0107 & 0.0100 & 0.0097 & 0.0093 & 0.0096 \\
 &  & $\phantom{-}0.0$ & 0.0098 & 0.0097 & 0.0095 & 0.0099 & 0.0100 & 0.0098 & 0.0098 & 0.0094 & 0.0096 \\
 &  & $\phantom{-}0.2$ & 0.0099 & 0.0097 & 0.0096 & 0.0099 & 0.0100 & 0.0096 & 0.0098 & 0.0094 & 0.0096 \\
 &  & $\phantom{-}0.5$ & 0.0098 & 0.0095 & 0.0094 & 0.0101 & 0.0108 & 0.0095 & 0.0097 & 0.0091 & 0.0094 \\
 &  & $\phantom{-}0.8$ & 0.0091 & 0.0089 & 0.0086 & 0.0106 & 0.0096 & 0.0099 & 0.0093 & 0.0086 & 0.0090 \\
\addlinespace
 & 0.5 & $-0.8$ & 0.0116 & 0.0147 & 0.0098 & 0.0181 & 0.0190 & 0.0145 & 0.0116 & 0.0110 & 0.0116 \\
 & 2 & $-0.8$ & 0.0067 & 0.0076 & 0.0064 & 0.0084 & 0.0083 & 0.0077 & 0.0072 & 0.0066 & 0.0070 \\
\bottomrule
\end{tabular*}
\par\vspace{3pt}\begin{minipage}{\textwidth}\footnotesize\textit{Notes:}  The rows with SNR $=0.5$ and $2.0$ hold $\rho$ fixed at $-0.8$.\end{minipage}
\end{table}

\begin{table}[t!]
\setstretch{1}\scriptsize\centering
\setlength{\tabcolsep}{3pt}
\caption{Second-stage average relative bias by coefficient magnitude.}
\label{tab:mag}
\begin{tabular*}{\textwidth}{@{\extracolsep{\fill}} lc ccc ccc ccc ccc @{}}
\toprule
 & & \multicolumn{6}{c}{$n=25{,}000$} & \multicolumn{6}{c}{$n=50{,}000$} \\
\cmidrule(lr){3-8} \cmidrule(lr){9-14}
 & & \multicolumn{3}{c}{$|\beta_{0j}|\ge\mathrm{med}$} & \multicolumn{3}{c}{$|\beta_{0j}|<\mathrm{med}$} & \multicolumn{3}{c}{$|\beta_{0j}|\ge\mathrm{med}$} & \multicolumn{3}{c}{$|\beta_{0j}|<\mathrm{med}$} \\
\cmidrule(lr){3-5} \cmidrule(lr){6-8} \cmidrule(lr){9-11} \cmidrule(lr){12-14}
SNR & $\rho$ & \multicolumn{1}{c}{2NLS} & \multicolumn{1}{c}{MLE} & \multicolumn{1}{c}{SS-BGD} & \multicolumn{1}{c}{2NLS} & \multicolumn{1}{c}{MLE} & \multicolumn{1}{c}{SS-BGD} & \multicolumn{1}{c}{2NLS} & \multicolumn{1}{c}{MLE} & \multicolumn{1}{c}{SS-BGD} & \multicolumn{1}{c}{2NLS} & \multicolumn{1}{c}{MLE} & \multicolumn{1}{c}{SS-BGD} \\
\midrule
\multicolumn{14}{@{}l}{\textit{Panel A: Setup 1 (skew normal)}} \\
1 & $-0.8$ & 0.0053 & 0.0165 & 0.0036 & 0.1149 & 0.3171 & 0.0086 & 0.0066 & 0.0176 & 0.0020 & 0.1146 & 0.3108 & 0.0109 \\
 & $-0.5$ & 0.0034 & 0.0161 & 0.0042 & 0.0883 & 0.3971 & 0.0073 & 0.0037 & 0.0173 & 0.0023 & 0.0901 & 0.3946 & 0.0047 \\
 & $-0.2$ & 0.0044 & 0.0083 & 0.0046 & 0.0225 & 0.1235 & 0.0078 & 0.0050 & 0.0094 & 0.0025 & 0.0239 & 0.1251 & 0.0045 \\
 & $\phantom{-}0.0$ & 0.0052 & 0.0116 & 0.0046 & 0.0164 & 0.0364 & 0.0103 & 0.0058 & 0.0128 & 0.0027 & 0.0099 & 0.0304 & 0.0053 \\
 & $\phantom{-}0.2$ & 0.0048 & 0.0122 & 0.0045 & 0.0309 & 0.0219 & 0.0141 & 0.0056 & 0.0132 & 0.0026 & 0.0296 & 0.0219 & 0.0048 \\
 & $\phantom{-}0.5$ & 0.0033 & 0.0083 & 0.0040 & 0.0880 & 0.0792 & 0.0148 & 0.0038 & 0.0090 & 0.0023 & 0.0854 & 0.0793 & 0.0077 \\
 & $\phantom{-}0.8$ & 0.0029 & 0.0039 & 0.0031 & 0.0952 & 0.1226 & 0.0170 & 0.0025 & 0.0043 & 0.0020 & 0.0878 & 0.1228 & 0.0096 \\
\addlinespace
0.5 & $-0.8$ & 0.0095 & 0.0231 & 0.0060 & 0.2098 & 0.4652 & 0.0231 & 0.0118 & 0.0251 & 0.0031 & 0.2250 & 0.4655 & 0.0162 \\
2 & $-0.8$ & 0.0026 & 0.0099 & 0.0025 & 0.0378 & 0.1836 & 0.0049 & 0.0024 & 0.0105 & 0.0014 & 0.0371 & 0.1795 & 0.0062 \\
\midrule
\multicolumn{14}{@{}l}{\textit{Panel B: Setup 2 (asymmetric mixture)}} \\
1 & $-0.8$ & 0.0210 & 0.0241 & 0.0063 & 0.2767 & 0.3419 & 0.0198 & 0.0184 & 0.0226 & 0.0032 & 0.2625 & 0.3396 & 0.0081 \\
 & $-0.5$ & 0.0184 & 0.0212 & 0.0056 & 0.2654 & 0.3324 & 0.0105 & 0.0163 & 0.0195 & 0.0030 & 0.2658 & 0.3371 & 0.0068 \\
 & $-0.2$ & 0.0101 & 0.0139 & 0.0053 & 0.1299 & 0.1800 & 0.0090 & 0.0083 & 0.0129 & 0.0029 & 0.1284 & 0.1809 & 0.0057 \\
 & $\phantom{-}0.0$ & 0.0115 & 0.0211 & 0.0049 & 0.0240 & 0.0363 & 0.0123 & 0.0115 & 0.0209 & 0.0026 & 0.0250 & 0.0395 & 0.0060 \\
 & $\phantom{-}0.2$ & 0.0125 & 0.0230 & 0.0044 & 0.0364 & 0.0403 & 0.0189 & 0.0124 & 0.0227 & 0.0023 & 0.0298 & 0.0365 & 0.0112 \\
 & $\phantom{-}0.5$ & 0.0073 & 0.0123 & 0.0040 & 0.0372 & 0.2133 & 0.0301 & 0.0056 & 0.0109 & 0.0021 & 0.0582 & 0.2276 & 0.0095 \\
 & $\phantom{-}0.8$ & 0.0051 & 0.0070 & 0.0042 & 0.0594 & 0.0756 & 0.0447 & 0.0032 & 0.0050 & 0.0024 & 0.0256 & 0.0897 & 0.0115 \\
\addlinespace
0.5 & $-0.8$ & 0.0386 & 0.0425 & 0.0122 & 0.4832 & 0.5567 & 0.0494 & 0.0346 & 0.0401 & 0.0064 & 0.4657 & 0.5573 & 0.0232 \\
2 & $-0.8$ & 0.0091 & 0.0115 & 0.0034 & 0.1139 & 0.1659 & 0.0077 & 0.0075 & 0.0106 & 0.0018 & 0.1073 & 0.1685 & 0.0063 \\
\midrule
\multicolumn{14}{@{}l}{\textit{Panel C: Setup 3 (joint normal)}} \\
1 & $-0.8$ & 0.0048 & 0.0036 & 0.0045 & 0.0237 & 0.0100 & 0.0226 & 0.0025 & 0.0020 & 0.0024 & 0.0067 & 0.0061 & 0.0053 \\
 & $-0.5$ & 0.0050 & 0.0041 & 0.0048 & 0.0176 & 0.0120 & 0.0179 & 0.0027 & 0.0022 & 0.0025 & 0.0072 & 0.0040 & 0.0046 \\
 & $-0.2$ & 0.0050 & 0.0042 & 0.0048 & 0.0128 & 0.0096 & 0.0148 & 0.0028 & 0.0025 & 0.0026 & 0.0039 & 0.0030 & 0.0030 \\
 & $\phantom{-}0.0$ & 0.0048 & 0.0044 & 0.0046 & 0.0132 & 0.0124 & 0.0143 & 0.0026 & 0.0025 & 0.0025 & 0.0045 & 0.0043 & 0.0049 \\
 & $\phantom{-}0.2$ & 0.0048 & 0.0044 & 0.0046 & 0.0096 & 0.0103 & 0.0100 & 0.0025 & 0.0025 & 0.0024 & 0.0071 & 0.0068 & 0.0067 \\
 & $\phantom{-}0.5$ & 0.0042 & 0.0039 & 0.0040 & 0.0193 & 0.0110 & 0.0130 & 0.0022 & 0.0024 & 0.0022 & 0.0084 & 0.0064 & 0.0064 \\
 & $\phantom{-}0.8$ & 0.0037 & 0.0037 & 0.0038 & 0.0264 & 0.0102 & 0.0115 & 0.0021 & 0.0020 & 0.0020 & 0.0159 & 0.0047 & 0.0121 \\
\addlinespace
0.5 & $-0.8$ & 0.0079 & 0.0060 & 0.0077 & 0.0341 & 0.0121 & 0.0339 & 0.0041 & 0.0032 & 0.0040 & 0.0141 & 0.0051 & 0.0118 \\
2 & $-0.8$ & 0.0031 & 0.0024 & 0.0028 & 0.0143 & 0.0072 & 0.0122 & 0.0017 & 0.0014 & 0.0015 & 0.0037 & 0.0043 & 0.0045 \\
\bottomrule
\end{tabular*}
\par\vspace{3pt}\begin{minipage}{\textwidth}\footnotesize\textit{Notes:} $|\beta_{0j}|\ge\mathrm{med}$ columns report the average relative bias of $\hat\beta$ over the 24 nonzero coefficients with $|\beta_{0j}|$ at or above the median  magnitude of coefficients and $|\beta_{0j}|<\mathrm{med}$ columns report the results over the 24 below the median.   The rows with SNR $=0.5$ and $2.0$ hold $\rho=-0.8$.\end{minipage}
\end{table}

\begin{table}[t!]
\setstretch{1}\scriptsize\centering
\setlength{\tabcolsep}{3pt}
\caption{Plug-in inference: coverage of nominal 95\% Wald intervals and standard-error calibration.}
\label{tab:cov}
\begin{tabular*}{\textwidth}{@{\extracolsep{\fill}} llc cccc cccc cccc @{}}
\toprule
 & & & \multicolumn{4}{c}{\makecell{Setup 1\\skew normal}} & \multicolumn{4}{c}{\makecell{Setup 2\\asymmetric mixture}} & \multicolumn{4}{c}{\makecell{Setup 3\\joint normal}} \\
\cmidrule(lr){4-7} \cmidrule(lr){8-11} \cmidrule(lr){12-15}
$n$ & SNR & $\rho$ & \multicolumn{1}{c}{Cov.} & \multicolumn{1}{c}{Min} & \multicolumn{1}{c}{Max} & \multicolumn{1}{c}{r.SE} & \multicolumn{1}{c}{Cov.} & \multicolumn{1}{c}{Min} & \multicolumn{1}{c}{Max} & \multicolumn{1}{c}{r.SE} & \multicolumn{1}{c}{Cov.} & \multicolumn{1}{c}{Min} & \multicolumn{1}{c}{Max} & \multicolumn{1}{c}{r.SE} \\
\midrule
\multicolumn{15}{@{}l}{\textit{Panel A: outcome equation, $\hat\beta$}} \\
25{,}000 & 1 & $-0.8$ & 0.9478 & 0.9340 & 0.9620 & 0.993 & 0.9484 & 0.9320 & 0.9630 & 1.000 & 0.9470 & 0.9320 & 0.9670 & 0.993 \\
 &  & $-0.5$ & 0.9485 & 0.9290 & 0.9640 & 0.996 & 0.9483 & 0.9370 & 0.9600 & 0.998 & 0.9483 & 0.9310 & 0.9610 & 0.996 \\
 &  & $-0.2$ & 0.9495 & 0.9340 & 0.9630 & 0.995 & 0.9479 & 0.9240 & 0.9620 & 0.997 & 0.9494 & 0.9340 & 0.9640 & 0.997 \\
 &  & $\phantom{-}0.0$ & 0.9496 & 0.9300 & 0.9610 & 0.999 & 0.9488 & 0.9320 & 0.9620 & 0.996 & 0.9500 & 0.9330 & 0.9630 & 1.001 \\
 &  & $\phantom{-}0.2$ & 0.9506 & 0.9320 & 0.9630 & 1.002 & 0.9493 & 0.9340 & 0.9660 & 1.001 & 0.9486 & 0.9310 & 0.9590 & 1.000 \\
 &  & $\phantom{-}0.5$ & 0.9492 & 0.9350 & 0.9650 & 0.999 & 0.9487 & 0.9340 & 0.9640 & 0.996 & 0.9496 & 0.9300 & 0.9620 & 0.996 \\
 &  & $\phantom{-}0.8$ & 0.9511 & 0.9420 & 0.9620 & 1.002 & 0.9471 & 0.9320 & 0.9600 & 0.995 & 0.9488 & 0.9320 & 0.9590 & 0.995 \\
\addlinespace
 & 0.5 & $-0.8$ & 0.9468 & 0.9330 & 0.9620 & 0.994 & 0.9478 & 0.9310 & 0.9570 & 1.001 & 0.9460 & 0.9250 & 0.9690 & 0.993 \\
 & 2 & $-0.8$ & 0.9470 & 0.9330 & 0.9620 & 0.991 & 0.9506 & 0.9340 & 0.9650 & 1.007 & 0.9485 & 0.9370 & 0.9570 & 0.997 \\
\addlinespace
50{,}000 & 1 & $-0.8$ & 0.9494 & 0.9370 & 0.9640 & 0.997 & 0.9480 & 0.9350 & 0.9630 & 0.996 & 0.9470 & 0.9250 & 0.9640 & 0.994 \\
 &  & $-0.5$ & 0.9499 & 0.9330 & 0.9640 & 1.001 & 0.9501 & 0.9380 & 0.9640 & 1.005 & 0.9481 & 0.9300 & 0.9620 & 0.998 \\
 &  & $-0.2$ & 0.9502 & 0.9330 & 0.9670 & 1.002 & 0.9507 & 0.9360 & 0.9640 & 1.003 & 0.9496 & 0.9340 & 0.9620 & 0.996 \\
 &  & $\phantom{-}0.0$ & 0.9499 & 0.9310 & 0.9630 & 1.001 & 0.9493 & 0.9350 & 0.9600 & 0.998 & 0.9490 & 0.9310 & 0.9640 & 0.996 \\
 &  & $\phantom{-}0.2$ & 0.9496 & 0.9260 & 0.9660 & 1.000 & 0.9490 & 0.9340 & 0.9660 & 0.996 & 0.9492 & 0.9370 & 0.9650 & 0.997 \\
 &  & $\phantom{-}0.5$ & 0.9495 & 0.9360 & 0.9640 & 0.999 & 0.9482 & 0.9220 & 0.9620 & 0.998 & 0.9488 & 0.9320 & 0.9630 & 1.000 \\
 &  & $\phantom{-}0.8$ & 0.9491 & 0.9330 & 0.9730 & 0.999 & 0.9481 & 0.9360 & 0.9590 & 0.994 & 0.9487 & 0.9340 & 0.9680 & 1.000 \\
\addlinespace
 & 0.5 & $-0.8$ & 0.9509 & 0.9310 & 0.9640 & 1.007 & 0.9487 & 0.9270 & 0.9650 & 1.001 & 0.9477 & 0.9330 & 0.9600 & 0.997 \\
 & 2 & $-0.8$ & 0.9493 & 0.9300 & 0.9620 & 0.996 & 0.9501 & 0.9340 & 0.9610 & 1.001 & 0.9479 & 0.9280 & 0.9690 & 0.993 \\
\midrule
\multicolumn{15}{@{}l}{\textit{Panel B: selection equation, $\hat\delta$}} \\
25{,}000 & 0.5 &  & 0.9479 & 0.9270 & 0.9650 & 0.996 & 0.9494 & 0.9370 & 0.9650 & 1.000 & 0.9493 & 0.9350 & 0.9650 & 1.001 \\
 & 1 &  & 0.9487 & 0.9300 & 0.9620 & 0.997 & 0.9496 & 0.9290 & 0.9670 & 1.000 & 0.9500 & 0.9340 & 0.9670 & 0.999 \\
 & 2 &  & 0.9492 & 0.9350 & 0.9590 & 0.996 & 0.9495 & 0.9230 & 0.9680 & 1.000 & 0.9503 & 0.9360 & 0.9670 & 1.002 \\
\addlinespace
50{,}000 & 0.5 &  & 0.9512 & 0.9370 & 0.9650 & 1.004 & 0.9504 & 0.9340 & 0.9630 & 1.003 & 0.9502 & 0.9350 & 0.9700 & 1.004 \\
 & 1 &  & 0.9519 & 0.9360 & 0.9690 & 1.005 & 0.9505 & 0.9330 & 0.9640 & 1.003 & 0.9506 & 0.9330 & 0.9660 & 1.002 \\
 & 2 &  & 0.9508 & 0.9350 & 0.9650 & 1.004 & 0.9507 & 0.9220 & 0.9610 & 1.003 & 0.9519 & 0.9370 & 0.9690 & 1.005 \\
\bottomrule
\end{tabular*}
\par\vspace{3pt}\begin{minipage}{\textwidth}\footnotesize\textit{Notes:} Coordinatewise Wald intervals $\hat\theta_j\pm1.96\,\widehat{\mathrm{se}}_j$ with the plug-in standard errors from  \autoref{sec:inference} computed in every replication. Cov., Min and Max are the average, minimum and maximum over the 50 coordinates of the per-coefficient coverage of the true value; r.SE is the mean over coordinates of the average plug-in standard error divided by the Monte Carlo standard deviation of the estimates, equal to one under exact calibration.  The first-stage results do not depend on $\rho$ (common random numbers); Panel B reports the $\rho=-0.8$ cells. The rows with SNR $=0.5$ and $2.0$ in Panel A hold $\rho=-0.8$.\end{minipage}
\end{table}

\begin{table}
\setstretch{1}\footnotesize\centering
\setlength{\tabcolsep}{9pt}
\caption{Average computation time per replication (seconds).}
\label{tab:time}
\begin{tabular}{l cc cc cc}
\toprule
 & \multicolumn{2}{c}{\makecell{Setup 1\\skew normal}} & \multicolumn{2}{c}{\makecell{Setup 2\\asymmetric mixture}} & \multicolumn{2}{c}{\makecell{Setup 3\\joint normal}} \\
\cmidrule(lr){2-3} \cmidrule(lr){4-5} \cmidrule(lr){6-7}
$n$ & \multicolumn{1}{c}{25{,}000} & \multicolumn{1}{c}{50{,}000} & \multicolumn{1}{c}{25{,}000} & \multicolumn{1}{c}{50{,}000} & \multicolumn{1}{c}{25{,}000} & \multicolumn{1}{c}{50{,}000} \\
\midrule
2NLS & 6.4 & 14.5 & 7.8 & 17.7 & 6.1 & 11.9 \\
MLE & 2.5 & 4.9 & 3.0 & 6.0 & 2.4 & 4.0 \\
SS-BGD & 10.4 & 30.9 & 11.0 & 33.6 & 11.1 & 30.3 \\
\quad plug-in variance & 0.5 & 1.2 & 0.5 & 1.2 & 0.5 & 1.1 \\
\bottomrule
\end{tabular}
\par\vspace{3pt}\begin{minipage}{\textwidth}\footnotesize\textit{Notes:} The computation time is in seconds and is averaged over the nine $(\mathrm{SNR},\rho)$ cells and $R=1{,}000$ replications, timed inside MATLAB \texttt{parfor} workers.  The plug-in variance row is the additional cost of computing the standard errors   on top of the SS-BGD fit (about 4\% of it on average, at most 6\%). 2NLS uses \texttt{lsqnonlin} with analytic Jacobians, MLE a BHHH iteration, and SS-BGD base MATLAB only.\end{minipage}
\end{table}

\subsection{Estimation}\label{sec:mc:est}

\autoref{tab:delta}--\ref{tab:mag} report the estimation results including the relative bias and root mean squared error.
Under misspecification (Setups 1 and 2), the parametric estimators are heavily
biased in the second stage: their average relative bias is as large as $0.30$ at
both sample sizes in one design (MLE, Setup 2, $\mathrm{SNR}=0.5$) and does not fall as
$n$ doubles, and this bias concentrates in the coefficients below the median
magnitude, where it reaches $0.56$  as shown in \autoref{tab:mag}. The bias is
largest under strong dependence: in Setup 1 at $n=25{,}000$, the
second-stage bias of 2NLS is $0.0108$ at $\rho=0$ and $0.0601$ at
$\rho=-0.8$, and that of MLE $0.0240$ and $0.1668$. The joint MLE is also
distorted in the first stage, where its bias reaches $0.042$ in the
weak-signal asymmetric-mixture design against $0.007$ for SS-BGD.

SS-BGD has smaller second-stage bias than both parametric estimators in
all $36$ misspecified designs, and its bias declines as $n$ doubles in $16$ of the $18$ pairs of designs: the
largest value falls from $0.0308$ to $0.0148$, and from $0.0494$ to
$0.0232$ in the below-median subgroup. Its second-stage RMSE falls by the
factor $0.70$ to $0.71$ in every design, in line with the $\sqrt{n}$ rate. At
$n=50{,}000$ it has the lowest second-stage RMSE in $17$ of the $18$
misspecified designs (the exception is Setup 2 at $\rho=0.8$, where MLE
has $0.0096$ against $0.0099$), and its first-stage RMSE is never above
that of the better parametric estimator. Under correct specification
(Setup 3), SS-BGD's RMSE exceeds that of MLE by $2$ to $6$ percent in the
second stage and by at most $4$ percent in the first, and its second-stage RMSE is below that
of 2NLS in eight of the nine designs at each $n$.

\subsection{Inference and computation}\label{sec:mc:inf}

 \autoref{tab:cov} evaluates the coverage of the plug-in intervals. Across the $54$
designs and both stages, the average coverage rates lie  in $[0.946,0.952]$,
per-coefficient coverage in $[0.922,0.973]$, and the mean ratio of the
plug-in standard error to the Monte Carlo standard deviation in
$[0.991,1.007]$ (individual coordinates in $[0.928,1.085]$). The interval
lengths contract by the factor $1.41$ as $n$ doubles, which is the $\sqrt{n}$ rate. 

According to  \autoref{tab:time}, SS-BGD takes $10$ to $11$ seconds
per replication at $n=25{,}000$ and $30$ to $34$ seconds at $n=50{,}000$,
including the probit warm starts, against $2$ to $6$ seconds for MLE and
$6$ to $18$ for 2NLS; the plug-in variance adds about $4$ percent to the time of the fit. In sum, SS-BGD removes the second-stage bias of the parametric
estimators under nonnormal disturbances at a small cost in RMSE under
normality, and its plug-in intervals have coverage close to the nominal level.

\section{Empirical Application}\label{sec:application}\label{section5}
In this section we apply our new algorithm to analyze the Stanford Open Policing Project data set \citep{pierson2020large}. This large-scale data set documents traffic stops and various features recorded by the officers  that are related to the stops. In this application, the selection decision is whether a police officer decides to conduct a search after the traffic stop, and the outcome is whether, conditional on a search being conducted, a contraband item is found. 

\subsection{Data and specification}\label{sec:app:data}

The data are traffic stops recorded by the Metropolitan Nashville Police
Department and distributed by the Stanford Open Policing Project.
We keep stops with a recorded stop time, driver age,
sex, race, stop reason, and precinct. We keep the observations whose driver's race is
white, black, or Hispanic, and drop observations of other races due to their small proportion. We also drop observations whose 
stopping reasons are either parking violations or child
restraint violations. This leaves us with a sample of $n=2{,}595{,}773$ stops. A search was conducted in
$S_n=109{,}715$ of all the stops ($4.2\%$), and contraband was found in $22{,}876$
searches ($20.9\%$ of the searched stops). In our following analysis, $D_i$ indicates a search
and $Y_i$ indicates contraband found; $Y_i$ is zero by construction when
$D_i=0$.

Let $h_i\in[0,24)$ be the time of the stop in decimal hours. Two
time  regressors are constructed
\begin{equation}
 \mathrm{night}_i=\1\{h_i\ge18\ \text{or}\ h_i<6\},
 \qquad
 \mathrm{mid}_i=\mathrm{night}_i\cdot\frac{6-d_i}{6},
 \qquad
 d_i=\begin{cases}24-h_i,&h_i\ge18,\\ h_i,&h_i<6,\end{cases}
 \label{eq:app_time_regressors}
\end{equation}
so that $d_i$ is the number of hours to midnight on the night segment and
$\mathrm{mid}_i\in[0,1]$ is the closeness to midnight: it equals one at
midnight and decreases linearly to zero at 18:00 and  06:00, and stays zero throughout the day. In
the sample, $46\%$ of the stops take place at night, and the closeness to
midnight has mean $0.25$ and standard deviation $0.34$.

The selection regressors $Z_i$ are the driver's age, indicators for
black and white drivers (Hispanic drivers form the base category), an
indicator for female drivers, five stop-reason indicators (investigative
stop, moving violation, registration violation, safety violation, and
seatbelt violation, with vehicle equipment violations as the base
category), the night indicator and the closeness to midnight in
\eqref{eq:app_time_regressors}, and seven precinct indicators (precinct
8 is the base category), so $p_Z=18$. The outcome regressors $X_i$ are
the same variables without the precinct indicators, so $p_X=11$ and
$X_i$ is a subvector of $Z_i$. The precinct indicators are used as the exclusion
restrictions: the intensity of search activity differs across
precincts, whereas the presence of contraband in a searched vehicle is
attributed to the driver, the vehicle, and the circumstances of the
stop. In estimation, the two continuous regressors, age and closeness to midnight, are standardized to have zero mean  and unit variance, and all the indicator variables are left unchanged. 

\subsection{Implementation}\label{sec:app:implementation}

Algorithms~\ref{alg:firststage} and \ref{alg:sieve} are run as stated
with the following inputs.
\begin{enumerate}[label=(\arabic*),leftmargin=2em]
\item \emph{Warm starts.}  We choose $\widehat\delta^0=\Retr(\widehat b_1)$, where
 $\widehat b_1$ is the slope vector of a probit of $D_i$ on
 $(1,Z_i^{\top})$ over all stops, and
 $\widehat\beta^0=\Retr(\widehat b_2)$, where $\widehat b_2$ is the slope
 vector of a probit of $Y_i$ on $(1,X_i^{\top})$ over the searched stops.
\item \emph{Scale of the indices.} Let
 $c_Z=\{\widehat{\mathrm{sd}}(Z_i^{\top}\widehat\delta^0)\}^{-1}$ be the
 reciprocal of the sample standard deviation of the selection
 index evaluated at the warm start over all stops, and
 $c_X=\{\widehat{\mathrm{sd}}(X_i^{\top}\widehat\beta^0\mid D_i=1)\}^{-1}$ be
 the same quantity for the warm-start outcome index over the searched
 stops. The algorithms are run with $t(c_ZA_i(\delta))$ and
 $t(c_XB_i(\beta))$ in place of $t(A_i(\delta))$ and $t(B_i(\beta))$,
 that is, on the regressors $c_ZZ_i$ and $c_XX_i$. This normalization ensures that the rescaled indices have unit variance at the warm start\footnote{Since $c_Z = 2.52$ and $c_X = 4.34$, the supports of the indices are essentially enlarged, which improves the numerical performance of the algorithm.}, which is the scale of the Monte
 Carlo design.  Note that since
 $\Retr(c\theta)=\Retr(\theta)$ for every $c>0$, the fixed points, the
 reported directions, and the plug-in standard errors are unchanged relative to those of the
 parameters defined in \autoref{sec:app:data}, and the theory
 applies with $t$ replaced by the fixed map $t(c\,\cdot)$. In the sample, $c_Z=2.52$ and
 $c_X=4.34$.
\item \emph{Sieve orders.} We consider $q_{1n}=30$ in the first stage. We choose $q_{2n}=10$ in
 the second stage, a tensor basis of $121$ functions on the $S_n$
 searched stops. We also check the sensitivity of the results to the choice of the second-stage sieve order by reporting the results  with $q_{2n}=9$ and $q_{2n}=11$.
\item \emph{Step sizes.} We choose step sizes $\gamma_j=1/\widehat\lambda_{j,\max}$, where
 \begin{equation}
  \widehat\lambda_{j,\max}
  =\lambda_{\max}\bigl(Q_{\widehat\theta_j^0}^{\top}
    \widehat\Phi_j^{\,0}Q_{\widehat\theta_j^0}\bigr),
  \qquad j=1,2,
  \label{eq:app_step_rule}
 \end{equation}
 $\widehat\theta_1^0=\widehat\delta^0$, $\widehat\theta_2^0=\widehat\beta^0$,
 $\widehat\Phi_1^{\,0}$ and $\widehat\Phi_2^{\,0}$ are the feasible
 Jacobians \eqref{eq:Psi_delta_hat} and \eqref{eq:Psi_beta_hat} evaluated
 at the warm start (the second with $\widehat A_i$ frozen at the
 first-stage estimate). Each $\gamma_j$ is held fixed
 within its stage and satisfies the local bound
 \eqref{eq:primitive_step_sizes} at the warm start with a factor of two
 to spare. The values are $\gamma_1=4.19$ and $\gamma_2=1.20$ at
 $q_{2n}=10$ ($\gamma_2=1.21$ and $1.20$ at $q_{2n}=9$ and $11$).
\item \emph{Stopping.} We choose $\tau_{1,n}=\tau_{2,n}=10^{-6}$ on the increment
 after a minimum of $50$ iterations.
\item \emph{Standard errors.} We use the plug-in estimator of
\autoref{sec:inference} that is computed once at the reported estimates;
 the intervals are the coordinatewise Wald intervals of
 \autoref{thm:wald_inference}(ii).
\end{enumerate}

\subsection{Results}\label{sec:app:results}

\begin{table}
\centering
\footnotesize
\setlength{\tabcolsep}{2.6pt}
\renewcommand{\arraystretch}{0.95}
\caption{Nashville traffic stops: sphere-normalized estimates of the selection and outcome directions.}
\label{tab:app_main}
\begin{tabular}{l ccc ccccc}
\toprule
 & \multicolumn{3}{c}{Selection equation (search), $\widehat\delta$} & \multicolumn{5}{c}{Outcome equation (contraband found), $\widehat\beta$} \\
\cmidrule(lr){2-4} \cmidrule(lr){5-9}
 & 2NLS & MLE & SS-BGD & 2NLS & MLE & \multicolumn{3}{c}{SS-BGD} \\
\cmidrule(lr){7-9}
 & & & & & & $q_{2n}=9$ & $q_{2n}=10$ & $q_{2n}=11$ \\
\midrule
Age (std.) & $-0.2139$ & $-0.2000$ & $-0.1917$ & $-0.1973$ & $-0.1822$ & $-0.2094$ & $-0.2056$ & $-0.1969$ \\
 & $(0.0025)$ & $(0.0020)$ & $(0.0022)$ & $(0.0157)$ & $(0.0133)$ & $(0.0168)$ & $(0.0172)$ & $(0.0190)$ \\
Black & $0.0604$ & $0.0423$ & $0.0443$ & $0.6363$ & $0.6419$ & $0.6566$ & $0.6585$ & $0.6637$ \\
 & $(0.0066)$ & $(0.0058)$ & $(0.0054)$ & $(0.0139)$ & $(0.0131)$ & $(0.0126)$ & $(0.0125)$ & $(0.0123)$ \\
White & $-0.2566$ & $-0.2283$ & $-0.2170$ & $0.6145$ & $0.6229$ & $0.6417$ & $0.6455$ & $0.6530$ \\
 & $(0.0066)$ & $(0.0057)$ & $(0.0055)$ & $(0.0305)$ & $(0.0251)$ & $(0.0226)$ & $(0.0219)$ & $(0.0210)$ \\
Female & $-0.4331$ & $-0.3708$ & $-0.3582$ & $-0.1173$ & $-0.1105$ & $-0.1110$ & $-0.1071$ & $-0.1006$ \\
 & $(0.0042)$ & $(0.0036)$ & $(0.0039)$ & $(0.0319)$ & $(0.0257)$ & $(0.0244)$ & $(0.0242)$ & $(0.0240)$ \\
Investigative stop & $0.6781$ & $0.6997$ & $0.7347$ & $0.3327$ & $0.3156$ & $0.2612$ & $0.2552$ & $0.2398$ \\
 & $(0.0051)$ & $(0.0043)$ & $(0.0052)$ & $(0.0467)$ & $(0.0436)$ & $(0.0483)$ & $(0.0483)$ & $(0.0481)$ \\
Moving violation & $0.0172$ & $0.0091$ & $0.0123$ & $0.0268$ & $0.0279$ & $0.0262$ & $0.0254$ & $0.0239$ \\
 & $(0.0038)$ & $(0.0031)$ & $(0.0031)$ & $(0.0161)$ & $(0.0153)$ & $(0.0129)$ & $(0.0126)$ & $(0.0120)$ \\
Registration violation & $0.0624$ & $0.0711$ & $0.0673$ & $0.1519$ & $0.1544$ & $0.1181$ & $0.1152$ & $0.1078$ \\
 & $(0.0071)$ & $(0.0058)$ & $(0.0056)$ & $(0.0292)$ & $(0.0275)$ & $(0.0225)$ & $(0.0225)$ & $(0.0218)$ \\
Safety violation & $-0.0731$ & $-0.0651$ & $-0.0627$ & $0.0424$ & $0.0436$ & $0.0333$ & $0.0323$ & $0.0319$ \\
 & $(0.0074)$ & $(0.0061)$ & $(0.0058)$ & $(0.0320)$ & $(0.0303)$ & $(0.0238)$ & $(0.0232)$ & $(0.0224)$ \\
Seatbelt violation & $0.2064$ & $0.2173$ & $0.2048$ & $0.1614$ & $0.1631$ & $0.1232$ & $0.1194$ & $0.1108$ \\
 & $(0.0084)$ & $(0.0070)$ & $(0.0068)$ & $(0.0368)$ & $(0.0349)$ & $(0.0276)$ & $(0.0275)$ & $(0.0266)$ \\
Night (18:00--06:00) & $0.2243$ & $0.2344$ & $0.2203$ & $0.0391$ & $0.0340$ & $0.0348$ & $0.0315$ & $0.0284$ \\
 & $(0.0053)$ & $(0.0046)$ & $(0.0045)$ & $(0.0272)$ & $(0.0258)$ & $(0.0206)$ & $(0.0200)$ & $(0.0197)$ \\
Closeness to midnight (std.) & $0.0353$ & $0.0561$ & $0.0496$ & $-0.0297$ & $-0.0255$ & $-0.0244$ & $-0.0233$ & $-0.0223$ \\
 & $(0.0025)$ & $(0.0022)$ & $(0.0020)$ & $(0.0110)$ & $(0.0107)$ & $(0.0090)$ & $(0.0087)$ & $(0.0085)$ \\
Precinct 1 & $0.0351$ & $0.0366$ & $0.0325$ &  &  &  &  &  \\
 & $(0.0073)$ & $(0.0058)$ & $(0.0055)$ &  &  &  &  &  \\
Precinct 2 & $0.1389$ & $0.1325$ & $0.1251$ &  &  &  &  &  \\
 & $(0.0060)$ & $(0.0050)$ & $(0.0048)$ &  &  &  &  &  \\
Precinct 3 & $-0.0513$ & $-0.0591$ & $-0.0543$ &  &  &  &  &  \\
 & $(0.0067)$ & $(0.0055)$ & $(0.0051)$ &  &  &  &  &  \\
Precinct 4 & $-0.1139$ & $-0.0933$ & $-0.0906$ &  &  &  &  &  \\
 & $(0.0082)$ & $(0.0065)$ & $(0.0061)$ &  &  &  &  &  \\
Precinct 5 & $0.1275$ & $0.1474$ & $0.1367$ &  &  &  &  &  \\
 & $(0.0060)$ & $(0.0048)$ & $(0.0047)$ &  &  &  &  &  \\
Precinct 6 & $0.0925$ & $0.1217$ & $0.1103$ &  &  &  &  &  \\
 & $(0.0068)$ & $(0.0055)$ & $(0.0054)$ &  &  &  &  &  \\
Precinct 7 & $0.2697$ & $0.3109$ & $0.2930$ &  &  &  &  &  \\
 & $(0.0066)$ & $(0.0052)$ & $(0.0055)$ &  &  &  &  &  \\
\midrule
$\widehat\rho$ &  &  &  & $0.0183$ & $0.0137$ &  &  &  \\
 &  &  &  & $(0.0481)$ & $(0.0426)$ &  &  &  \\
Iterations &  &  & 371 &  &  & 801 & 877 & 1180 \\
Running time (seconds) & 24 &  & 72 & 1 & 9 & 43 & 58 & 92 \\
\bottomrule
\end{tabular}
\par\vspace{3pt}\begin{minipage}{\linewidth}\scriptsize\textit{Notes:}
$n=2{,}595{,}773$ stops, $S_n=109{,}715$ searches. Coefficient vectors are normalized to the unit sphere.
Age and closeness to midnight are standardized to mean zero and unit variance over the full sample (std.);
all other regressors are $0/1$ indicators with base categories Hispanic, male, vehicle equipment violation,
daytime, and precinct 8. The precinct indicators enter the selection equation only.
SS-BGD: $q_{1n}=30$, probit warm starts, unit-variance indices at the warm start, step sizes
$\gamma_j=1/\widehat\lambda_{j,\max}$, stopping tolerance $10^{-6}$ (Section~\ref{sec:app:implementation});
plug-in standard errors of Section~\ref{sec:inference} in parentheses; the first-stage estimates do not
involve $q_{2n}$ and are reported once. MLE is the bivariate-probit selection model with
outer-product-of-gradients standard errors; 2NLS is the two-step estimator with two-step sandwich
standard errors; both are mapped to the sphere by the delta method and $\widehat\rho$ is their estimated
disturbance correlation. Running times are wall-clock seconds for the stage shown in the column (the SS-BGD
first stage is run once and reused; the 2NLS two-step covariance adds one second), and for the MLE the joint
estimation of both equations from probit starting values.
\end{minipage}
\end{table}

\autoref{tab:app_main} reports all estimates.  In the selection equation, searches are more likely for younger drivers
($-0.19$ per standard deviation of age), for male drivers ($-0.36$ for
the female indicator), and for black drivers ($0.04$ relative to
Hispanic drivers), and less likely for white drivers ($-0.22$). The
largest coefficient belongs to investigative stops ($0.73$), the stop
reason under which an officer has already formed a suspicion; seatbelt
and registration violations raise the search probability relative to
equipment violations ($0.20$ and $0.07$), moving violations leave it
nearly unchanged ($0.01$), and safety violations lower it ($-0.06$).
Searches are more frequent at night ($0.22$, the same magnitude as the
white--Hispanic difference) and their frequency keeps rising toward
midnight ($0.05$ per standard deviation of the closeness variable). The
precinct effects are precisely estimated and range from $-0.09$
(precinct 4) to $0.29$ (precinct 7) relative to precinct 8. All
eighteen plug-in standard errors are between $0.002$ and $0.007$, and
every coefficient is distinguishable from zero at the $1\%$ level.

In the outcome equation, the direction is dominated by  two race
indicators: conditional on a search, contraband is more likely to be
found on black and on white drivers than on Hispanic drivers ($0.66$ and $0.65$).
Searches of younger drivers ($-0.21$ per standard deviation of age) and
of male drivers ($-0.11$ for the female indicator) are more likely to
yield contraband, and searches following investigative stops have the
highest yield among the stop reasons ($0.26$), followed by seatbelt and
registration violations ($0.12$ each). The two time coefficients
separate cleanly: the night indicator is indistinguishable from zero
($0.03$, standard error $0.02$), whereas closeness to midnight lowers
the probability that a search finds contraband ($-0.023$, standard error
$0.009$). Taken together with the selection equation, searches become
more frequent toward midnight while their yield at the margin falls. 
The outcome standard
errors are two to nine times those of the selection equation, as
expected from the smaller sample, the bivariate link, and the generated
selection index, whose contribution enters through the correction term
in the feasible influence function in \autoref{sec:plugin_if}.

The three SS-BGD columns of the outcome equation show that  the
estimates are robust to the choice of the second-stage sieve order. Also, the parametric benchmarks are broadly in agreement with SS-BGD. In the outcome
equation, every 2NLS and MLE coefficient lies within two SS-BGD standard
errors of the SS-BGD estimate (the largest gaps are $1.8$
standard errors); the differences are
concentrated on the stop-reason indicators, on which both parametric
estimators place between a quarter and a third more weight
(investigative stops $0.33$ and $0.32$ against $0.26$, seatbelt
violations $0.16$ against $0.12$), and correspondingly slightly less on
the race indicators. The SS-BGD
standard errors in the outcome equation are of the same size as the
parametric ones and smaller for nine of the eleven coordinates, so the
semiparametric specification costs no precision here. In the selection
equation the three directions are also close, but with $2.6$ million stops the standard
errors are between $0.002$ and $0.008$ and the coordinatewise
differences are many standard errors: the MLE is within $4$ standard
errors of SS-BGD on all but the investigative-stop coordinate ($0.70$
against $0.73$), while 2NLS differs on the female, investigative-stop,
age, white, and closeness-to-midnight coordinates by $7$ to $19$
standard errors, with the female coefficient at $-0.43$ against $-0.37$
(MLE) and $-0.36$ (SS-BGD). The two parametric estimates of the disturbance correlation
agree with each other and are small, $0.018$ (standard error $0.048$)
for 2NLS and $0.014$ ($0.043$) for the MLE, so the parametric
specification gives no indication of strong dependence between the two disturbances; the differences from SS-BGD in the selection
equation reflect the probit link, which SS-BGD does not impose, rather
than the treatment of the disturbance correlation.

\section{Conclusion}\label{sec:conclusion}\label{section7}

This paper proposes a computationally effective estimator for selective-labels
models, in which both the selection decision and the latent outcome are
binary and the joint distribution of the disturbances is unspecified. The
estimator is built on a profiled moment: a function of a candidate
direction that is orthogonal to that direction and whose inner product
with the true direction is the negative of an expected conditional covariance. This
geometry turns estimation into a fixed-step iteration on the unit sphere,
in which each update is one sieve least-squares projection followed by
elementary matrix operations, the regressors are residualized by the
normal equations themselves and no optimization solver is used. We
characterize the population iteration (a fixed region around the truth is
mapped into itself, the iterates enter a neighborhood of the truth in
finitely many steps and contract there), derive statistical rates for the
sample iteration, establish $\sqrt{n}$-consistency and asymptotic
normality of both stages with the correction for the generated selection
index, and provide plug-in inference at the cost of one additional
projection per equation. In simulations the estimator removes the bias of
parametric two-step and maximum likelihood estimators under nonnormal
disturbances at a small cost in precision under normality, and its
intervals have coverage close to the nominal level; in the application both equations are
estimated on $2.6$ million observations in about two minutes.

Several extensions are worth pursuing. First, the profiled-moment
construction is not specific to binary outcomes: the same orthogonality
and sign properties hold whenever the outcome equation is a single-index
model with a monotone link, so continuous and censored outcomes, and
selection models with more than one selection stage, can be handled by
the same iteration with a different second-stage sieve. Second, the batch
update has a natural online counterpart in which each observation is
used once, which would extend the algorithm to streaming data and to
samples too large to hold in memory. 
Finally, the rate conditions on the sieve orders and the bounded-support
assumptions on the regressors are sufficient conditions that the
simulations suggest are conservative; sharpening them is left for future
work.

\bibliography{overall_revised}

\newpage
\appendix
\appendixnumbering
\begin{center}
    \textbf{\Large Appendix}
\end{center}

\section{Population Properties}
\label{app:population_geometry}

We first record that the profiled definitions of $M_1$ and $M_2$ admit
the equivalent representations
\begin{align*}
 &M_1(\delta)
 =\E\!\left[Z_i\{F(A_i(\delta);\delta)-D_i\}\right],\\
 &M_2(\beta;\delta)
 =\E\!\left[X_i\{G(A_i(\delta),B_i(\beta);\delta,\beta)-Y_i\}
       \mid D_i=1\right],
\end{align*}
with $M_2(\beta)=M_2(\beta;\delta_0)$.
Indeed, the response residuals have conditional mean zero given
$A_i(\delta)$ in the first stage and given
$(A_i(\delta),B_i(\beta))$ under selection in the second stage.
Their products with the corresponding conditional regressor means
therefore have expectation zero. These identities hold for every
candidate direction, so the moments and their tangent derivatives
can be calculated from these equivalent representations throughout
the proofs below.

\subsection{Covariance identities and derivatives of the profiles}

\begin{proof}[Proof of \autoref{prop:cov_geometry}]
Using the equivalent representation above,
\[
 \delta^{\top}M_1(\delta)
 =\E\!\left[A_i(\delta)
   \{\E[D_i\mid A_i(\delta)]-D_i\}\right]=0.
\]
Since $\E[D_i\mid Z_i]=F_0(A_{0i})$, iterated expectations also give
\begin{align*}
 \delta_0^{\top}M_1(\delta)
 &=\E\!\left[A_{0i}
   \{\E[F_0(A_{0i})\mid A_i(\delta)]-F_0(A_{0i})\}\right]\\
 &=-\E\!\left[\Cov(A_{0i},F_0(A_{0i})\mid A_i(\delta))\right].
\end{align*}
For a real random variable $S$ and a conditionally independent copy
$S'$ given a sigma-field $\mathcal G$,
\begin{equation}
 \Cov(S,f(S)\mid\mathcal G)
 =\frac12\E\!\left[(S-S')\{f(S)-f(S')\}\mid\mathcal G\right].
 \label{eq:conditional_copy_covariance}
\end{equation}
If $f$ is nondecreasing, the integrand is nonnegative and is positive
exactly when $f(S)\ne f(S')$. On the other hand,
$\Var(f(S)\mid\mathcal G)
=\E[\{f(S)-f(S')\}^2\mid\mathcal G]/2$.
So the conditional covariance $ \Cov(S,f(S)\mid\mathcal G)$ and variance $\Var(f(S)\mid\mathcal G)$ are simultaneously positive on the
same conditioning events, up to null sets. Taking their outer
expectations proves \eqref{eq:delta_cov_identity} and
\eqref{eq:delta_strict_cov}.

Under selection, conditioning on $(A_{0i},B_i(\beta))$ gives
\begin{align*}
 \beta^{\top}M_2(\beta)&=0,\\
 \beta_0^{\top}M_2(\beta)
 &=-\E\!\left[\Cov(B_{0i},G_0(A_{0i},B_{0i})
       \mid D_i=1,A_{0i},B_i(\beta))\mid D_i=1\right].
\end{align*}
Here $A_{0i}$ is fixed in the inner conditioning and
$b\mapsto G_0(A_{0i},b)$ is nondecreasing. The same conditional-copy
argument proves \eqref{eq:beta_cov_identity} and
\eqref{eq:beta_strict_cov}. 

Finally, at the true directions, $M_1(\delta_0) = \mathbb{E}[Z_i\{F_0(A_{0i}) - D_i\}] = \mathbb{E}[Z_i\mathbb{E}[F_0(A_{0i}) - D_i|Z_i]] = \mathbb{E}[Z_i\{F_0(A_{0i}) - F_0(A_{0i})\}] =0$. The same argument applies to $M_2(\beta_0)$. Also note that $\sigma(A_i(-\delta))=\sigma(A_i(\delta))$ and $\sigma(A_{0i},B_i(-\beta))=\sigma(A_{0i},B_i(\beta))$, so the conditional means entering $M_1$ and $M_2$ are unchanged when the sign of the direction is flipped. This proves \eqref{eq:selection_antipodal_moment} and \eqref{eq:outcome_antipodal_moment}. 
\end{proof}

\begin{lemma}[Derivative of a profiled conditional mean]
\label{lem:profile_derivative}
Let $(J_0,S,R,W)$ be measurable with respect to a sigma-field
$\mathcal X$. Let $R$ and $W$ be bounded, and suppose
$\E[T | \mathcal X]=m_0(J_0,S)$ with $T\in L_2$ (equivalently, $\E T^2<\infty$).
For any fixed vector $h$, consider
\begin{equation}
 J_u=J_0+uR^{\top}h+\rho_u,
 \qquad \norm{\rho_u}_{L^\infty}=O(u^2),
 \label{eq:profile_index_path}
\end{equation}
where $\rho_u$ is $\mathcal X$-measurable. Define
\begin{align}
    m_u(J_u,S)=\E[T | J_u,S], \qquad M_h(u)=\E[W\{m_u(J_u,S)-T\}].
\end{align}
Suppose that $\partial_1m_0$ is bounded and Lipschitz on a neighborhood
containing the segments between $J_0$ and $J_u$ for all $S$ and small $u$, and
that $\E[R | J_u,S]\to\E[R | J_0,S]$ as $u\rightarrow 0$ in $L_2$.
Then
\begin{align}
 &\frac{m_u(J_u,S)-m_0(J_0,S)}{u}
 \rightarrow
 \partial_1m_0(J_0,S)
   \{R-\E[R | J_0,S]\}^{\top}h
 \quad\text{in }L_2,
 \label{eq:profile_fitted_derivative}\\
  &M_h'(0)
=\E\!\left[\partial_1m_0(J_0,S)
   \{W-\E[W | J_0,S]\}
   \{R-\E[R | J_0,S]\}^{\top}\right]h.
 \label{eq:profile_moment_derivative}
\end{align}
\end{lemma}

\begin{proof}
Since $(J_u,S)$ is $\mathcal X$-measurable, we have that 
$m_u(J_u,S)=\E[m_0(J_0,S) | J_u,S]$.
Taylor expansion and boundedness give
\[
 m_0(J_0,S)
 =m_0(J_u,S)-u\partial_1m_0(J_u,S)R^{\top}h+O( |\rho_u| +  (uR^{\top}h)^2).
\]
Taking conditional expectations on $J_u$ and $S$ yields
\[
 m_u(J_u,S)
 =m_0(J_u,S)-u\partial_1m_0(J_u,S)
   \E[R | J_u,S]^{\top}h+O_{L_2}(u^2).
\]
Boundedness and Lipschitz continuity of $\partial_1 m_0$, boundedness of $R$, and  $\E[R | J_u,S]\to_{L_2}\E[R | J_0,S]$ as $u\rightarrow 0$ together lead to 
\[
 m_u(J_u,S)
 =m_0(J_u,S)-u\partial_1m_0(J_0,S)
   \E[R | J_0,S]^{\top}h+ o_{L_2}(u) + O_{L_2}(u^2).
\]
Expanding $m_0(J_u,S)$ around $J_0$ gives 
\[ m_0(J_u,S)
 =m_0(J_0,S) + u\partial_1 m_0(J_0, S)R^{\top}h + O_{L_2}(u^2). \]
Substituting the above expansion into the preceding display and dividing by $u$ gives (\ref{eq:profile_fitted_derivative}). 
Multiplying by the bounded $W$ and taking expectations preserves this limit. Since
$R-\E[R | J_0,S]$ has conditional mean zero given $(J_0,S)$, $W$ can be
replaced by $W-\E[W | J_0,S]$. This proves
\eqref{eq:profile_moment_derivative}.
\end{proof}

\begin{proof}[Proof of \autoref{prop:primitive_geometry}]
For $h\in\mathcal T_{\delta_0}$, normalization gives
\begin{equation}
 \Retr(\delta_0+uh)
 =\frac{\delta_0+uh}{\sqrt{1+u^2\norm h^2}}
 =\delta_0+uh+O(u^2).
 \label{eq:sphere_path_first_order}
\end{equation}
Moreover, 
\[
 \norm{
 A_i(\Retr(\delta_0+uh))-A_{0i}-uZ_i^{\top}h
 }_{L^\infty}
 \le C_Z\left(\sqrt{1+u^2\norm h^2}-1\right)
 \le \frac{C_Z}{2}u^2\norm h^2.
\]
The same calculation applies to the second-stage index, with
$X_i$ and $C_X$ in place of $Z_i$ and $C_Z$. Thus the index paths
satisfy the condition for path $J_u$ in  \autoref{lem:profile_derivative}.
We also verify the conditional-mean continuity required by \autoref{lem:profile_derivative}. By  \autoref{ass:index_regular}    we have that for $\delta\in\mathcal{H}_1(c_H)$, there holds 
\[
 \norm{
 \mu_1(A_i(\delta);\delta)-\mu_1(A_{0i};\delta_0)
 }_2
 \lesssim
 \norm{t(A_i(\delta))-t(A_{0i})}_2
 +\norm{\delta-\delta_0}
 \lesssim \norm{\delta-\delta_0},
\]
where the last inequality uses boundedness of $t'$ and $Z_i$.
The same argument leads to 
\[
\Vert \mu_2(A_i(\delta), B_i(\beta);\delta,\beta) - \mu_2(A_{0i}, B_{0i};\delta_0,\beta_0)\Vert_{2,D} \lesssim \Vert \delta - \delta_0\Vert + \Vert \beta - \beta_0\Vert 
\]
and 
\[
\Vert \nu_2(A_i(\delta), B_i(\beta);\delta,\beta) - \nu_2(A_{0i}, B_{0i};\delta_0,\beta_0)\Vert_{2,D} \lesssim \Vert \delta - \delta_0\Vert + \Vert \beta - \beta_0\Vert 
\]
for $(\delta, \beta)\in\mathcal{C}_1\times \mathcal{H}_2(c_H)$, where recall that $\Vert \cdot\Vert_{2,D}$ refers to $L_2$ norm under conditional law $D=1$.

For the first stage, apply  \autoref{lem:profile_derivative}
with $T=D_i$, $\mathcal X=\sigma(Z_i)$, $J_0=A_{0i}$,  $J_u = Z_i^{\top}\Retr(\delta_0 + uh)$,  
$R=W=Z_i$,  $m_0=F_0$, and no additional conditioning variable $S$.
Since $\E[D_i\mid Z_i]=F_0(A_{0i})$, we have that 
\[
 D_TM_1(\delta_0)[h]
 =\E\!\left[
 F_0'(A_{0i})\xi_{1i}\xi_{1i}^{\top}
 \right]h
 =\Phi_1h.
\]
For the second stage, work under the conditional law given $D_i=1$
and choose $T=Y_i$ and $\mathcal X=\sigma(Z_i,X_i)$.
For the tangent derivative with respect to $\beta$, use
$J_0=B_{0i}$, $J_u = X_i^{\top}\Retr(\beta_0 + uh)$,  $S=A_{0i}$, $R=W=X_i$, and
$m_0(b,a)=G_0(a,b)$.  \autoref{lem:profile_derivative} gives
\[
 D_{T,\beta}M_2(\beta_0;\delta_0)[h]
 =\E\!\left[
 \partial_2G_0(A_{0i},B_{0i})
 \xi_{2i}\xi_{2i}^{\top}
 \mid D_i=1
 \right]h
 =\Phi_2h.
\]
For the tangent derivative with respect to $\delta$, use
$J_0=A_{0i}$, $J_u = Z_i^{\top}\Retr(\delta_0 + uh)$,  $S=B_{0i}$, $R=Z_i$, $W=X_i$, and $m_0=G_0$.
This gives
\[
 D_{T,\delta}M_2(\beta_0;\delta_0)[h]
 =\E\!\left[
 \partial_1G_0(A_{0i},B_{0i})
 \xi_{2i}\zeta_{2i}^{\top}
 \mid D_i=1
 \right]h
 =\Sigma_{21}h.
\]
These prove
\eqref{eq:delta_profile_derivative}--\eqref{eq:cross_profile_derivative}.

To prove \eqref{eq:primitive_curvature_delta} and \eqref{eq:primitive_curvature_beta}, note that the lower curvature bounds follow directly from
 \autoref{ass:variation}(ii). For the upper bounds, since 
$\norm{\xi_{1i}}\le2C_Z$ and $\norm{\xi_{2i}}\le2C_X$,
for $h$ in the corresponding tangent space,
\begin{align*}
 h^{\top}\Phi_1h
 &=\E\!\left[
 F_0'(A_{0i})(\xi_{1i}^{\top}h)^2
 \right]
 \le4\overline f C_Z^2\norm h^2
 =\overline\lambda_1\norm h^2,\\
 h^{\top}\Phi_2h
 &=\E\!\left[
 \partial_2G_0(A_{0i},B_{0i})(\xi_{2i}^{\top}h)^2
 \mid D_i=1
 \right]
 \le4\overline g C_X^2\norm h^2
 =\overline\lambda_2\norm h^2.
\end{align*}
This proves
\eqref{eq:primitive_curvature_delta} and \eqref{eq:primitive_curvature_beta}.

We next prove \eqref{eq:local_map_delta} and \eqref{eq:local_map_beta}. For the selection equation, note that 
\begin{align*}
& D_T\mathcal{U}_1(\delta_0)[h]\\
& = \left.\frac{d}{du}\Retr(\Retr(\delta_0 + uh) - \gamma_1 M_1(\Retr(\delta_0 + uh)))\right|_{u=0}\\
& = \left. \frac{d}{du}\frac{\Retr(\delta_0 + uh) - \gamma_1 M_1(\Retr(\delta_0 + uh))}{\sqrt{1+ \gamma_1^2 M_1(\Retr(\delta_0 + uh))^{\top} M_1(\Retr(\delta_0 + uh))}}\right|_{u=0}\\
& = \frac{\frac{d}{du}\Retr(\delta_0 + uh) -\frac{d}{du}\gamma_1 M_1(\Retr(\delta_0 + uh))|_{u=0}}{\sqrt{1+ \gamma_1^2 M_1(\Retr(\delta_0 + uh))^{\top} M_1(\Retr(\delta_0 + uh))|_{u=0}}} \\
& - \left(\Retr(\delta_0 + uh) - \gamma_1 M_1(\Retr(\delta_0 + uh))\right)|_{u=0}\frac{\gamma_1^2M_1^{\top}(\Retr(\delta_0 + uh))|_{u=0}\cdot \frac{d}{du}M_1(\Retr(\delta_0 + uh))|_{u=0}}{ (1+ \gamma_1^2 M_1(\Retr(\delta_0 + uh))^{\top} M_1(\Retr(\delta_0 + uh))|_{u=0})^{3/2}}.
\end{align*}
Since $\Retr(\delta_0) = \delta_0$, $M_1(\delta_0) =0$, $\frac{d}{du}\Retr(\delta_0 + uh)|_{u=0} = h$, and $\frac{d}{du}M_1(\Retr(\delta_0 + uh))|_{u=0} = D_TM_1(\delta_0)[h] = \Phi_1 h$ as we proved before, we have that $D_T\mathcal{U}_{1}(\delta_0)[h] = (I - \gamma_1\Phi_1)h$. Similar calculation can be used to show that $D_{T,\beta}\mathcal U_2(\beta_0;\delta_0)[h]
 =(I-\gamma_2\Phi_2)h.$  It remains to express $h$ and the corresponding derivatives in the tangent spaces $\mathcal{T}_{\delta_0}$ and $\mathcal{T}_{\beta_0}$. Again take the selection equation as an example, let $Q_{\delta_0}$ be an orthonormal basis of $\mathcal{T}_{\delta_0}$, then $h = Q_{\delta_0} a$ for some $a \in \mathbb{R}^{p_Z -1}$. The tangent derivative is then given by $Q_{\delta_0}a  - \gamma_1\Phi_1Q_{\delta_0}a $. Since at $\delta_0$, $D_T \mathcal{U}_1(\delta_0)[h]\in\mathcal{T}_{\mathcal{U}_1(\delta_0)} = \mathcal{T}_{\delta_0}$, we can use $Q^{\top}_{\delta_0}$ to extract the tangent coordinates of the derivative, in particular, $Q_{\delta_0}^{\top} Q_{\delta_0}a  - \gamma_1Q_{\delta_0}^{\top}\Phi_1Q_{\delta_0}a $ gives the tangent coordinates of the tangent derivative. It remains to note that $Q_{\delta_0}^{\top} Q_{\delta_0} = I_{p_Z -1}$ and this proves \eqref{eq:local_map_delta}. \eqref{eq:local_map_beta} can be proved similarly.

We finally prove the last four results.
By the curvature bounds and \autoref{ass:numerical}(i),
the operator norms of the matrices in
\eqref{eq:local_map_delta} and \eqref{eq:local_map_beta}
are at most
$\max\{|1-\gamma_jv_j|,
       |1-\gamma_j\overline\lambda_j|\}<1$
for $j=1,2$.
We first show how these bounds imply contraction in
Euclidean distance. For the selection equation, take $r_1<\sqrt2$.
For every $\delta\in\mathcal C_1 $,
$\delta_0^{\top}\delta
=1-\norm{\delta-\delta_0}^2/2>0$.
The orthogonal decomposition of $\delta$ therefore gives
\[
 \delta
 =(\delta_0^{\top}\delta)\delta_0+Q_{\delta_0}a
 =\sqrt{1-\norm a^2}\,\delta_0+Q_{\delta_0}a,
 \qquad a=Q_{\delta_0}^{\top}\delta.
\]
Indeed, the component of $\delta$ along $\delta_0$ is positive
near $\delta_0$ because of positive alignment and its magnitude is determined by the sphere restriction.
The derivative of this expression with respect to $a$ at
$a=0$ is $Q_{\delta_0}$. Thus the tangent derivative obtained
above gives
\begin{align*}
 \left.
 \frac{\partial}{\partial a^{\top}}
 \mathcal U_1\!\left(
 \sqrt{1-\norm a^2}\,\delta_0+Q_{\delta_0}a
 \right)\right|_{a=0}=(I-\gamma_1\Phi_1)Q_{\delta_0}=Q_{\delta_0}
 \left(
 I_{p_Z-1}
 -\gamma_1Q_{\delta_0}^{\top}\Phi_1Q_{\delta_0}
 \right).
\end{align*}
Since $Q_{\delta_0}^{\top}Q_{\delta_0}=I_{p_Z-1}$,
multiplication by $Q_{\delta_0}$ preserves Euclidean norms.
Consequently, the operator norm of this derivative equals
that of the matrix in \eqref{eq:local_map_delta}, and is
strictly below one.
For the outcome equation, we can similarly write
$\beta=\sqrt{1-\norm b^2}\,\beta_0+Q_{\beta_0}b$,
where $b=Q_{\beta_0}^{\top}\beta$.
The same calculation gives
\begin{align*}
 \left.
 \frac{\partial}{\partial b^{\top}}
 \mathcal U_2\!\left(
 \sqrt{1-\norm b^2}\,\beta_0+Q_{\beta_0}b;\delta
 \right)\right|_{(b,\delta)=(0,\delta_0)}=Q_{\beta_0}
 \left(
 I_{p_X-1}
 -\gamma_2Q_{\beta_0}^{\top}\Phi_2Q_{\beta_0}
 \right),
\end{align*}
whose operator norm is also strictly below one.
The second index derivatives, the index derivatives of the first
parameter derivatives, and the second parameter derivatives are bounded
by \autoref{ass:index_regular}. Together with bounded regressors and
bounded first and second derivatives of the displayed sphere
parametrizations, these bounds give bounded second coordinate derivatives
of the profiled moments and justify differentiation under expectation.
Their first derivatives are therefore locally Lipschitz in these
coordinates. Consequently, the displayed update maps have continuous
first derivatives, jointly in $b$ and $\delta$ for the second stage.
We can therefore choose sufficiently small $r_1,r_2>0$
and $\rho_1,\rho_2\in(0,1)$ so that the derivatives with
respect to $a$ and $b$ have operator norms at most
$\rho_1$ and $\rho_2$ throughout the corresponding
neighborhoods, with the second bound uniform over
$\delta\in\mathcal C_1$.
Choose also $r_j<\sqrt2$ and $1-r_j^2/2>c_H$ for $j=1,2$,
so that these neighborhoods lie within the assumed
parameter domains.

Note that
\[
 \norm{\delta-\delta_0}^2
 =2-2\delta_0^{\top}\delta
 =2-2\sqrt{1-\norm a^2}.
\]
Hence for $r_1<\sqrt2$,
$\delta\in\mathcal C_1$ is equivalent to
$\norm a\le r_1\sqrt{1-r_1^2/4}$.
The same calculation shows that
$\beta\in\mathcal C_2$ is equivalent to
$\norm b\le r_2\sqrt{1-r_2^2/4}$.
These are convex balls in $a$ and $b$.
In particular, the line segment joining
$Q_{\delta_0}^{\top}\delta_1$ and
$Q_{\delta_0}^{\top}\delta_2$ remains in the first ball.
Integrating the derivative along this segment gives
\[
 \norm{\mathcal U_1(\delta_1)-\mathcal U_1(\delta_2)}
 \le
 \rho_1\norm{Q_{\delta_0}^{\top}(\delta_1-\delta_2)}
 \leq \rho_1\norm{\delta_1-\delta_2},
\]
where the second inequality comes from the fact that $Q_\theta Q_\theta^{\top}=\Proj{\theta}$. 
The same argument for the second stage gives, uniformly over
$\delta\in\mathcal C_1$,
\[
 \norm{\mathcal U_2(\beta_1;\delta)
       -\mathcal U_2(\beta_2;\delta)}
 \le
 \rho_2\norm{Q_{\beta_0}^{\top}(\beta_1-\beta_2)}
 \leq \rho_2\norm{\beta_1-\beta_2}.
\]
These prove \eqref{eq:population_contraction_delta} and
\eqref{eq:population_contraction_beta_uniform}.
Setting $\delta=\delta_0$ in the second inequality proves
\eqref{eq:population_contraction_beta}.
Also, taking $\delta_2=\delta_0$ in the first inequality
and using $\mathcal U_1(\delta_0)=\delta_0$ shows that
$\mathcal U_1$ maps $\mathcal C_1$ into itself.
It remains to prove \eqref{eq:population_selfmap_beta_uniform}.
Fix $r_2$ and $\rho_2$.
Since $\mathcal U_2(\beta_0;\delta_0)=\beta_0$ and
$\mathcal U_2(\beta_0;\delta)$ is continuous in $\delta$,
we can reduce $r_1$ so that
\[
 \sup_{\delta\in\mathcal C_1}
 \norm{\mathcal U_2(\beta_0;\delta)-\beta_0}
 <\frac{1-\rho_2}{2}r_2.
\]
The contraction bounds already obtained remain valid after
reducing $r_1$.
For any $\delta\in\mathcal C_1$ and
$\beta\in\mathcal C_2$, apply the uniform second-stage
contraction with $\beta_2=\beta_0$ to obtain
\begin{align*}
 \norm{\mathcal U_2(\beta;\delta)-\beta_0}
 &\le
 \norm{\mathcal U_2(\beta;\delta)
       -\mathcal U_2(\beta_0;\delta)}
 +\norm{\mathcal U_2(\beta_0;\delta)-\beta_0}\\
 &\le
 \rho_2\norm{\beta-\beta_0}
 +\norm{\mathcal U_2(\beta_0;\delta)-\beta_0}<
 \rho_2r_2+\frac{1-\rho_2}{2}r_2
 <r_2.
\end{align*}
This proves \eqref{eq:population_selfmap_beta_uniform}.
\end{proof}

\subsection{Global alignment and entry}

\begin{lemma}[A conditional variance--covariance bound]
\label{lem:profile_support_gaps}
 
Let random variable $J\in L_2$, and let function $h$ be nondecreasing and
$L_h$-Lipschitz on $\operatorname{supp}(J)$, where
$0\le L_h<\infty$.
For any conditioning variable $S$,
\begin{equation}
 \Var(h(J) | S)
 \le L_h\Cov(J,h(J) | S)
 \quad\text{almost surely}.
 \label{eq:conditional_variance_covariance_bound}
\end{equation}
The same conclusion holds with $h(J)$ replaced by $h(S,J)$
if $h(S,J)\in L_2$ and, for almost every $S$,
$h(S,\cdot)$ is nondecreasing and $L_h$-Lipschitz on the
conditional support of $J$.
\end{lemma}

\begin{proof}

Let $J_1,J_2$ be conditionally independent copies of $J$
given $S$. Monotonicity and the Lipschitz bound give
\begin{align*}
 (h(J_1)-h(J_2))^2
 \le L_h\abs{J_1-J_2}\abs{h(J_1)-h(J_2)}=L_h(J_1-J_2)(h(J_1)-h(J_2)).
\end{align*}
Taking conditional expectations, we obtain
\begin{align*}
 \Var(h(J)\mid S)
 &=\frac12\E[(h(J_1)-h(J_2))^2 |S]\\
 &\le\frac{L_h}{2}\E[
       (J_1-J_2)\{h(J_1)-h(J_2)\} | S]=L_h\Cov(J,h(J)\mid S).
\end{align*}
If $h$ also depends on $S$, the same calculation applies
with $S$ held fixed throughout.
\end{proof}

Define
\begin{equation}
 \underline{\lambda}_j
 =\inf_{\theta_j\in\mathcal H_j(c_H)\setminus\{\theta_{j0}\}}
   \frac{-\theta_{j0}^{\top}M_j(\theta_j)}
        {1-(\theta_j^{\top}\theta_{j0})^2},
 \qquad j=1,2,
 \label{eq:global_lower_constants}
\end{equation}
where $M_2(\beta)=M_2(\beta;\delta_0)$ is the outcome profiled moment at $\delta = \delta_0$.
Under \autoref{ass:fixed_sampling}, \ref{ass:index_regular}, and
\ref{ass:variation}, $\underline\lambda_j$  is  strictly positive  as will be shown in the following
proof of \autoref{thm:global_sphere_stability}.
These constants, together with $\mathcal M_j$ and $C_H$
defined below, quantify the explicit alignment gain and provide bounds on the number of iterations for the entry from the global convergence region into the local neighborhood. 
Also define
\begin{align}
\mathcal M_j
 =\sup_{\theta_j\in\mathcal H_j(c_H)}
   \norm{D_T  M_j(\theta_j)}_{\op}, \qquad 
 C_H
=\sup_{c\in[c_H,1)}
   \frac{\arccos(c)}{\sqrt{1-c^2}}.
 \label{eq:global_lipschitz_constants}
\end{align}
The constant $C_H$ is finite for every fixed $c_H>-1$: its ratio has limit one at $c=1$, and the lower endpoint stays strictly above $-1$.  \autoref{ass:index_regular}, bounded
regressors, and compactness of $\mathcal H_j(c_H)$ together imply $\mathcal M_j<\infty$.
The product $\mathcal M_jC_H$ converts a bound on the tangent derivative of the
population moment into a bound on the moment itself
along the explicit spherical path joining $\theta_j$ to $\theta_{j0}$ in the proof.

\begin{proof}[Proof of \autoref{thm:global_sphere_stability}]
Fix $j\in\{1,2\}$, with the first-stage direction held at
$\delta_0$ when $j=2$, and write
$c=\theta_{j0}^{\top}\theta_j$ and
$d=-\theta_{j0}^{\top}M_j(\theta_j)$.
Here $c$ measures the alignment of the current direction with
the truth, while $d$ is the inner product of the update direction
$-M_j(\theta_j)$ with the truth.
By \autoref{prop:cov_geometry} and
\autoref{ass:variation}(iii), $d>0$ for every
$\theta_j\in\mathcal H_j(c_H)\setminus\{\theta_{j0}\}$.

We first verify that $\underline\lambda_j$ in
\eqref{eq:global_lower_constants} is positive.
Recall that near $\theta_{j0}$, we can reparametrize 
$\theta_j=c\theta_{j0}+Q_{\theta_{j0}}a$, where
$a=Q_{\theta_{j0}}^{\top}\theta_j$ and
$c=\sqrt{1-\Vert a\Vert^2}$.
Using the tangent derivative identities already proved in
\autoref{prop:primitive_geometry}, we obtain $
 M_j(\theta_j)=\Phi_jQ_{\theta_{j0}}a+o(\norm a).$ 
Since $\theta_j^{\top}M_j(\theta_j)=0$,
$\theta_{j0}^{\top}\Phi_j=0$, and
$c-1=-\norm a^2/(1+c)$, it follows that
\begin{align*}
 d
 &=(\theta_j-\theta_{j0})^{\top}M_j(\theta_j)=\{(c-1)\theta_{j0}+Q_{\theta_{j0}}a\}^{\top}
   \{\Phi_jQ_{\theta_{j0}}a+o(\norm a)\}\\
 &=a^{\top}Q_{\theta_{j0}}^{\top}
   \Phi_jQ_{\theta_{j0}}a+o(\norm a^2)\ge v_j\norm a^2+o(\norm a^2).
\end{align*}
Since the remainder is $o(\norm a^2)$ and $v_j>0$,
for $\theta_j$ sufficiently close to $\theta_{j0}$, $
 d\geq v_j\norm a^2/2.$ 
For $\theta_j\ne\theta_{j0}$ in this neighborhood,
$\norm a^2=1-c^2>0$. Therefore,
\[
 \frac{-\theta_{j0}^{\top}M_j(\theta_j)}
      {1-(\theta_{j0}^{\top}\theta_j)^2}
 =\frac{d}{\norm a^2}
 \ge\frac{v_j}{2}.
\]
By the covariance identities, \autoref{lem:profile_support_gaps},
and \autoref{ass:variation}(iii),
$-\theta_{j0}^{\top}M_j(\theta_j)>0$ at every
$\theta_j\in\mathcal H_j(c_H)\setminus\{\theta_{j0}\}$.
Remove the sufficiently small open neighborhood of
$\theta_{j0}$ considered above.
The remaining set is compact and contains neither
$\theta_{j0}$ nor $-\theta_{j0}$.
On this set, the ratio in \eqref{eq:global_lower_constants}
is continuous and strictly positive, so it attains a
strictly positive minimum.
Combining this minimum with the lower bound $v_j/2$
near the truth proves $\underline\lambda_j>0$. By its definition in \eqref{eq:global_lower_constants},
we therefore have
\begin{equation}
 d\ge\underline\lambda_j(1-c^2),
 \qquad \underline\lambda_j>0.
 \label{eq:global_alignment_lower_proof}
\end{equation}

We next bound $\norm{M_j(\theta_j)}^2$ in terms of $d$.
For the selection equation, $F_0$ is nondecreasing and $\overline f$-Lipschitz on its true-index support
by \autoref{ass:variation}(i).
Apply \autoref{lem:profile_support_gaps} with $J=A_{0i}$,
$S=A_i(\delta)$, $h=F_0$, and $L_h=\overline f$.
By iterated expectations,
\[
 F(A_i(\delta);\delta)
 =\E[F_0(A_{0i})\mid A_i(\delta)],
 \qquad
 M_1(\delta)
 =\E[Z_i\{F(A_i(\delta);\delta)-F_0(A_{0i})\}].
\]
Thus Cauchy-Schwarz inequality and the lemma together  give
\begin{align*}
 \norm{M_1(\delta)}^2
 &\le C_Z^2\E[
       \{F(A_i(\delta);\delta)-F_0(A_{0i})\}^2]=C_Z^2\E[\Var(F_0(A_{0i})\mid A_i(\delta))]\\
 &\le\overline f C_Z^2
       \E[\Cov(A_{0i},F_0(A_{0i})\mid A_i(\delta))]=\overline f C_Z^2\{-\delta_0^{\top}M_1(\delta)\},
\end{align*}
where the last equality uses \eqref{eq:delta_cov_identity}.
For the outcome equation, work under the law given $D_i=1$.
Apply the lemma with $J=B_{0i}$, conditional on
$(A_{0i},B_i(\beta))$, and with the response function
$G_0(A_{0i},\cdot)$.
For each fixed $A_{0i}$, this function is nondecreasing  and $\overline g$-Lipschitz on the corresponding
true-support by \autoref{ass:variation}(i).
Thus the lemma applies with $L_h=\overline g$.
The identity
$G(A_{0i},B_i(\beta);\beta)
=\E[G_0(A_{0i},B_{0i})
\mid D_i=1,A_{0i},B_i(\beta)]$
then gives 
\begin{align*}
 \norm{M_2(\beta)}^2
 &\le C_X^2
 \E[\Var(G_0(A_{0i},B_{0i})
 \mid D_i=1,A_{0i},B_i(\beta))\mid D_i=1]\le\overline g C_X^2
       \{-\beta_0^{\top}M_2(\beta)\}
\end{align*}
using \eqref{eq:beta_cov_identity}.
Since $\overline\lambda_1=4\overline f C_Z^2$ and
$\overline\lambda_2=4\overline g C_X^2$, both bounds can be
written as
\begin{equation}
 \norm{M_j(\theta_j)}^2\le(\overline\lambda_j/4)d.
 \label{eq:moment_covariance_comparison}
\end{equation}
We also bound $\norm{M_j(\theta_j)}$ using the constants in
\eqref{eq:global_lipschitz_constants}.
For $c<1$, consider
\[
 \vartheta(u)=\cos(u)\theta_{j0}
 +\sin(u)\frac{\theta_j-c\theta_{j0}}{\sqrt{1-c^2}},
 \qquad 0\le u\le\arccos(c).
\]
This path starts at $\theta_{j0}$ and ends at $\theta_j$.
Moreover, $\norm{\vartheta(u)}=1$,
$\theta_{j0}^{\top}\vartheta(u)=\cos(u)\ge c\ge c_H$,
and its derivative is tangent to $\vartheta(u)$ with norm one.
Since $M_j(\theta_{j0})=0$, integration along this path gives
\begin{equation}
 \begin{aligned}
 \norm{M_j(\theta_j)}
 &=\left\|
   \int_0^{\arccos(c)}
   D_TM_j(\vartheta(u))[\vartheta'(u)]\,du
   \right\|\le\mathcal M_j\arccos(c)
 \le\mathcal M_jC_H\sqrt{1-c^2}.
 \end{aligned}
 \label{eq:global_moment_upper_proof}
\end{equation}
The same bound holds at $\theta_j=\theta_{j0}$ because both
sides are zero.

We now prove that each update increases alignment with the truth.
Using $\theta_j^{\top}M_j(\theta_j)=0$ in the denominator
of the normalized update gives
\begin{align*}
 \theta_{j0}^{\top}\mathcal U_j(\theta_j)-c
 =\frac{c+\gamma_jd}{
       \sqrt{1+\gamma_j^2\norm{M_j(\theta_j)}^2}}-c=\frac{
       \gamma_jd
       -c\{\sqrt{1+\gamma_j^2\norm{M_j(\theta_j)}^2}-1\}
       }{\sqrt{1+\gamma_j^2\norm{M_j(\theta_j)}^2}}.
\end{align*}
If $c\le0$, the numerator is at least $\gamma_jd$.
If $c>0$, \eqref{eq:moment_covariance_comparison} gives
\[
 \sqrt{1+\gamma_j^2\norm{M_j(\theta_j)}^2}-1
 =
 \frac{\gamma_j^2\norm{M_j(\theta_j)}^2}{
       \sqrt{1+\gamma_j^2\norm{M_j(\theta_j)}^2}+1}
 \le\frac{\gamma_j^2\overline\lambda_jd}{8}.
\]
Since $c\le1$, the numerator is therefore at least
$\gamma_jd(1-\gamma_j\overline\lambda_j/8)$.
Under \eqref{eq:primitive_step_sizes},
$1-\gamma_j\overline\lambda_j/8>3/4$, so this factor is
strictly positive.
The same lower bound holds when $c\le0$  because this factor
is less than one.
Combining these inequalities with
\eqref{eq:global_alignment_lower_proof} and
\eqref{eq:global_moment_upper_proof} yields
\begin{equation}
 \theta_{j0}^{\top}\mathcal U_j(\theta_j)-c
 \ge
 \frac{\gamma_j\underline\lambda_j
       (1-\gamma_j\overline\lambda_j/8)(1-c^2)}
      {\sqrt{1+\gamma_j^2(\mathcal M_jC_H)^2(1-c^2)}},
 \label{eq:population_gain_explicit}
\end{equation}
which is strictly positive whenever $\theta_j\ne\theta_{j0}$.
Consequently, every such point in the global convergence region is mapped to a point of alignment with the truth
strictly above $c_H$.
The update is continuous on the global convergence region since $M_j$ is continuous
and its normalization denominator is at least one.
Compactness of the global convergence region then gives the strictly positive
uniform margin in \eqref{eq:population_global_selfmap}.

Finally, take any $r>0$ satisfying $1-r^2/2>c_H$.
For $\theta_j\in\mathcal H_j(c_H)
\setminus\operatorname{int}(\mathcal C_j(r))$, we have
$c_H\le c\le1-r^2/2$.
The minimum of $1-c^2$ on this interval is attained at an
endpoint, and the denominator in
\eqref{eq:population_gain_explicit} is at most
$\sqrt{1+\gamma_j^2(\mathcal M_jC_H)^2}$.
Hence a positive lower bound for the alignment gain is
\begin{equation}
 \kappa_j(r)=
 \frac{\gamma_j\underline\lambda_j
       (1-\gamma_j\overline\lambda_j/8)
       \min\{1-c_H^2,\,1-(1-r^2/2)^2\}}
      {\sqrt{1+\gamma_j^2(\mathcal M_jC_H)^2}}.
 \label{eq:explicit_transition_gain}
\end{equation}
If each of the first $K_j(r)$ updates began outside
$\mathcal C_j(r)$, summing this gain would give
\[
 \theta_{j0}^{\top}\theta_j^{K_j(r)}
 \ge\theta_{j0}^{\top}\theta_j^0+K_j(r)\kappa_j(r)
 \ge c_H+K_j(r)\kappa_j(r)>1,
\]
where the last inequality follows from the definition of
$K_j(r)$ in \eqref{eq:population_entry_bound}.
This contradicts the unit norms of the directions and proves
the entry bound.
Finally, $\norm{\theta_j-\theta_{j0}}^2=2(1-c)$ shows that
increasing alignment cannot increase distance from the truth.
Once a trajectory enters $\mathcal C_j(r)$, it 
remains there.
\end{proof}

\begin{proof}[Proof of \autoref{cor:population_convergence_chain}]

For the second stage, $\mathcal U_2$ is the oracle update with $\delta$ held fixed at
$\delta_0$. By \autoref{thm:global_sphere_stability},
$\mathcal U_j$ maps $\mathcal H_j(c_H)$ into itself.
Since $\theta_j^0\in\mathcal H_j(c_H)$, induction gives
$\theta_j^k\in\mathcal H_j(c_H)$ for every $k\ge0$.
Applying \eqref{eq:population_entry_bound} with $r=r_j$ also gives
$K_{j,0}\le K_j(r_j)<\infty$.

It remains to prove \eqref{eq:population_chain_geometric}.
By \autoref{prop:primitive_geometry}, $\mathcal U_j$ is a contraction
on $\mathcal C_j$ with constant $\rho_j<1$, and
$\mathcal U_j(\theta_{j0})=\theta_{j0}$.
Thus for $\theta_j\in\mathcal C_j$,
\[
 \norm{\mathcal U_j(\theta_j)-\theta_{j0}}
 \le\rho_j\norm{\theta_j-\theta_{j0}}
 \le\rho_jr_j<r_j.
\]
Consequently, every iterate after the first entry remains in
$\mathcal C_j$. Applying the contraction inequality repeatedly gives,
for $k\ge1$,
\begin{align*}
 \norm{\theta_j^{K_{j,0}+k}-\theta_{j0}}
 &\le\rho_j\norm{\theta_j^{K_{j,0}+k-1}-\theta_{j0}}\le\cdots\le
 \rho_j^k\norm{\theta_j^{K_{j,0}}-\theta_{j0}},
\end{align*}
which completes the proof.
\end{proof}

\subsection{Fixed points and stopping rules}

\begin{proof}[Proof of \autoref{lem:fixed_point_tangent}]

We first prove \eqref{eq:fixed_tangent_equiv}.
Since $\theta^{\top}(\theta-\gamma m)=1-\gamma\theta^{\top}m>0$,
the vector $\theta-\gamma m$ is nonzero. Also, $
 \Proj{\theta}\Retr(\theta-\gamma m)
 =- \gamma\Proj{\theta}m/\norm{\theta-\gamma m}.$ 
If $\Retr(\theta-\gamma m)=\theta$, the left side is zero,
so $\Proj{\theta}m=0$.
Conversely, if $\Proj{\theta}m=0$, then
$m=(\theta^{\top}m)\theta$ and
\[
 \Retr(\theta-\gamma m)
 =\frac{(1-\gamma\theta^{\top}m)\theta}
        {1-\gamma\theta^{\top}m}
 =\theta,
\]
where the denominator is positive by assumption.

We next prove \eqref{eq:increment_tangent_equiv}.
The decomposition
$\theta-\gamma m=(1-\gamma\theta^{\top}m)\theta
-\gamma\Proj{\theta}m$ and
$\theta^{\top}\Proj{\theta}m=0$ give
\[
 \norm{\theta-\gamma m}^2
 =(1-\gamma\theta^{\top}m)^2
  +\gamma^2\norm{\Proj{\theta}m}^2.
\]
Since both $\theta$ and $\Retr(\theta-\gamma m)$ have unit norm,
it follows that
\begin{align*}
 \norm{\Retr(\theta-\gamma m)-\theta}^2
 &=2\left(
 1-\frac{1-\gamma\theta^{\top}m}{\norm{\theta-\gamma m}}
 \right)=\frac{2\gamma^2\norm{\Proj{\theta}m}^2}
 {\norm{\theta-\gamma m}
  \{\norm{\theta-\gamma m}+1-\gamma\theta^{\top}m\}}.
\end{align*}
Under the assumptions,
\[
 a_0\le1-\gamma\theta^{\top}m
 \le\norm{\theta-\gamma m}
 \le1+\gamma\norm m\le1+C_0.
\]
The denominator in the preceding fraction is therefore between
$2a_0^2$ and $2(1+C_0)^2$. Taking square roots gives
\[
 \frac{\gamma\norm{\Proj{\theta}m}}{1+C_0}
 \le\norm{\Retr(\theta-\gamma m)-\theta}
 \le\frac{\gamma\norm{\Proj{\theta}m}}{a_0},
\]
which proves \eqref{eq:increment_tangent_equiv}.
\end{proof}

\section{Sieve Approximation and Uniform Profile Bounds}
\label{app:legendre}

\subsection{Basis invariance and exact residualization}

\begin{lemma}[Basis invariance]
\label{lem:basis_invariance}
Consider the normalized basis functions
$\overline p_{1n}(a;\delta)$ and
$\overline p_{2n}(a,b;\delta,\beta)$ defined in
\eqref{eq:stable_basis_first} and \eqref{eq:stable_basis_second}
using the matrices $\mathcal R_{1n}(\delta)$ and
$\mathcal R_{2n}(\delta,\beta)$ in
\eqref{eq:population_normalization}.
Whenever the corresponding empirical Gram matrices are nonsingular,
replacing the original basis by its normalized version leaves
the fitted conditional means unchanged at every raw-index argument.
 Moreover, these identities hold as functions of both the raw-index arguments
and the candidate directions. Consequently, their raw-index
derivatives and the tangent derivatives of the parameters
agree wherever they exist. Finally, the fitted residuals, profile moments,
and direction updates are  unchanged if we use the normalized versions of basis.
\end{lemma}

\begin{proof}
We first consider the first-stage regression of $D_i$.
Fix $\delta$ for which the empirical Gram matrix is nonsingular.
By the definition of the normalized basis, $
 \widehat{\overline\Gamma}_{1,n}(\delta)
 =\mathcal R_{1n}(\delta)\widehat\Gamma_{1,n}(\delta)
      \mathcal R_{1n}(\delta)^{\top}.$ 
Hence $
 \widehat{\overline\Gamma}_{1,n}(\delta)^{-1}
 =\mathcal R_{1n}(\delta)^{-\top}
      \widehat\Gamma_{1,n}(\delta)^{-1}
      \mathcal R_{1n}(\delta)^{-1}.$ 
The least-squares coefficient vector in the normalized basis is
therefore
\begin{align*}
 \widehat{\overline\Gamma}_{1,n}(\delta)^{-1}
       \frac1n\sum_{i=1}^n\overline p_{1n,i}(\delta)D_i=
 \mathcal R_{1n}(\delta)^{-\top}
       \widehat\Gamma_{1,n}(\delta)^{-1}
       \frac1n\sum_{i=1}^n p_{1n,i}(\delta)D_i=
 \mathcal R_{1n}(\delta)^{-\top}\widehat\pi_{1,n}(\delta).
\end{align*}
Multiplying by the normalized basis at any raw-index value $a$ gives
\begin{equation}
 \begin{aligned}
 \overline p_{1n}(a;\delta)^{\top}
       \mathcal R_{1n}(\delta)^{-\top}\widehat\pi_{1,n}(\delta)
 &=
 p_{1,q_{1n}}(t(a))^{\top}
       \mathcal R_{1n}(\delta)^{\top}
       \mathcal R_{1n}(\delta)^{-\top}
       \widehat\pi_{1,n}(\delta)\\
 &=
 p_{1,q_{1n}}(t(a))^{\top}\widehat\pi_{1,n}(\delta)
 =\widehat F_n(a;\delta).
 \end{aligned}
 \label{eq:basis_invariance_projection}
\end{equation}
Replacing $D_i$ by each component of $Z_i$ proves the same
identity for $\widehat\mu_{1,n}(a;\delta)$. The proof for the second-stage results is similar. 
Note that these equalities hold for every candidate direction, so 
differentiating them with respect to the raw-index arguments
or along a tangent parameter direction proves the derivative
claims.  Finally, 
equality of the fitted values also gives equality of the
residuals, profile moments, and direction updates.
\end{proof}

\begin{corollary}[Basis invariance of approximation]
\label{cor:affine_approximation_invariance}
Let $d\in\{1,2\}$ and  $K\subseteq[-1,1]^d$ be the actual compactified support
at a fixed candidate, and let $\mathcal P_q^{(d)}$ be the collection of all the polynomials of
degree at most $q$ in each coordinate. For any nonsingular matrix
$\mathcal R$ of the same dimension as the basis $p_{d,q}$,
\begin{equation}
 \inf_b\sup_{u\in K}
 \big|g(u)-b^{\top}\mathcal R p_{d,q}(u)\big|
 =\inf_{v\in\mathcal P_q^{(d)}}\sup_{u\in K}|g(u)-v(u)|.
 \label{eq:affine_approximation_invariance}
\end{equation}
Consequently, representing a polynomial approximation by the
population-normalized basis leaves its approximation error unchanged.
\end{corollary}

\begin{proof}
Since $\mathcal R$ is nonsingular, $\mathcal R^{\top}b$ ranges over
all coefficient vectors as $b$ varies. Hence $
 \{b^{\top}\mathcal R p_{d,q}:b\in\R^{(q+1)^d}\}
 =\mathcal P_q^{(d)}.$ 
Both sides of \eqref{eq:affine_approximation_invariance} therefore
minimize the same error over the same collection of functions on $K$, and hence the result. 

\end{proof}

\begin{proof}[Proof of  \autoref{lem:equivalence_first_stage}]
Fix $\delta$ for which $\widehat\Gamma_{1,n}(\delta)$ is nonsingular.
By the definition of $\widehat\pi_{1,n}(\delta)$,
\begin{align*}
 &\frac1n\sum_{i=1}^n p_{1n,i}(\delta)
       \{\widehat F_n(A_i(\delta);\delta)-D_i\}=\widehat\Gamma_{1,n}(\delta)
              \widehat\pi_{1,n}(\delta)
       -\frac1n\sum_{i=1}^n p_{1n,i}(\delta)D_i=0.
\end{align*}
Also,
$\widehat\mu_{1,n}(A_i(\delta);\delta)
=\widehat B_{1,n}(\delta)^{\top}p_{1n,i}(\delta)$.
It follows that
\begin{align*}
 \frac1n\sum_{i=1}^n
  \widehat\mu_{1,n}(A_i(\delta);\delta)
       \{\widehat F_n(A_i(\delta);\delta)-D_i\}=\widehat B_{1,n}(\delta)^{\top}
   \frac1n\sum_{i=1}^n p_{1n,i}(\delta)
       \{\widehat F_n(A_i(\delta);\delta)-D_i\}=0.
\end{align*}
Subtracting this zero vector from the definition of
$\widehat M_{1,n}(\delta)$ proves
\eqref{eq:first_exact_residualization}.
\end{proof}

\begin{proof}[Proof of  \autoref{lem:equivalence_second_stage}]
The proof is similar to that of \autoref{lem:equivalence_first_stage} and is omitted. 
\end{proof}

\subsection{Polynomial approximation on the actual supports}

\begin{lemma}[Univariate Legendre envelopes]
\label{lem:univariate_legendre}
For every $j\ge0$,
\[
\norm{\ell_j}_\infty \lesssim  (j+1)^{1/2},\qquad
\norm{\ell_j'}_\infty \lesssim (j+1)^{5/2},\qquad
\norm{\ell_j''}_\infty \lesssim (j+1)^{9/2}.
\]
Consequently, for $p_{1,q}=(\ell_0,\ldots,\ell_q)^{\top}$,
\[
\sup_u\norm{p_{1,q}(u)}\lesssim q,
\qquad
\sup_u\norm{p_{1,q}'(u)}\lesssim q^3,
\qquad
\sup_u\norm{p_{1,q}''(u)}\lesssim q^5.
\]
The same orders hold for derivatives with respect to a raw index after composition with the compactification $t$.
\end{lemma}

\begin{proof}
{
Recall that $\ell_j=\sqrt{(2j+1)/2}\,L_j$ and
$\norm{L_j}_{\infty,[-1,1]}\le1$.
Markov's polynomial inequality gives
$\norm{L_j'}_\infty\le j^2\norm{L_j}_\infty$.
Applying it once more to $L_j'$ gives
$\norm{L_j''}_\infty\le(j-1)^2\norm{L_j'}_\infty$ when $j\ge2$;
the second derivative is zero for $j<2$.
Thus, for $k=0,1,2$,
\[
 \norm{\ell_j^{(k)}}_\infty
 \lesssim(j+1)^{1/2+2k},\qquad
 \sup_{u\in[-1,1]}\norm{p_{1,q}^{(k)}(u)}^2
 \lesssim\sum_{j=0}^{q}(j+1)^{1+4k}
 \lesssim(q+1)^{2+4k}.
\]
Taking square roots proves the asserted vector bounds.
For derivatives with respect to the raw index,
\begin{align*}
 \partial_a p_{1,q}(t(a))
 &=p_{1,q}'(t(a))t'(a),\\
 \partial_a^2 p_{1,q}(t(a))
 &=p_{1,q}''(t(a))\{t'(a)\}^2
   +p_{1,q}'(t(a))t''(a).
\end{align*}
Since $t'$ and $t''$ are bounded, these derivatives have the same
orders in $q$.
}
\end{proof}

\begin{lemma}[Tensor Legendre envelopes]
\label{lem:tensor_envelopes}
For $p_{2,q}(u,v)=p_{1,q}(u)\otimes p_{1,q}(v)$,
\[
\sup_{u,v}\norm{p_{2,q}(u,v)}\lesssim q^2,
\qquad
\sup_{u,v}\norm{\nabla p_{2,q}(u,v)}\lesssim q^4,
\qquad
\sup_{u,v}\norm{\nabla^2p_{2,q}(u,v)}\lesssim q^6.
\]
\end{lemma}

\begin{proof}
The identity $\norm{x\otimes y}=\norm x\norm y$ gives the level bound.
For the derivatives, for example,
\begin{align*}
 &\partial_u p_{2,q}(u,v)=p_{1,q}'(u)\otimes p_{1,q}(v),\\
 &\partial_u^2 p_{2,q}(u,v)=p_{1,q}''(u)\otimes p_{1,q}(v),\\
 &\partial_u\partial_v p_{2,q}(u,v)
 =p_{1,q}'(u)\otimes p_{1,q}'(v).
\end{align*}
\autoref{lem:univariate_legendre} bounds their norms by
$Cq^4$, $Cq^6$, and $Cq^6$, respectively.
The derivatives with respect to $v$ satisfy the same bounds.
There are only two index arguments, so collecting the first and second
derivatives preserves these orders.
\end{proof}

\begin{lemma}[Uniform polynomial approximation]
\label{lem:jackson_approximation}
Let $g$ be a continuous scalar-valued
function in $W^{s,\infty}([-1,1]^d)$, where $d\in\{1,2\}$ and $s\ge1$
is an integer.   For every integer $q\ge1$, there  is a polynomial $\Pi_q g$, of degree at most $q$ in each coordinate, such that
\begin{align}
\norm{g-\Pi_qg}_\infty\le Cq^{-s}\norm g_{W^{s,\infty}}
\label{eq:jackson_level}
\end{align}
and  when $s\ge2$,
\begin{align}
\max_{1\le k\le d}\norm{\partial_k g-\partial_k\Pi_q g}_\infty
\le Cq^{-(s-1)}\norm g_{W^{s,\infty}}.
\label{eq:jackson_derivative}
\end{align}
The same conclusion holds componentwise for vector-valued functions.  Since the normalized Legendre polynomials of order up to $q$ span all coordinatewise polynomials of degree at most $q$, $\Pi_q g$ can be represented in the bases used in  \autoref{sec:model_algorithm}.
\end{lemma}

\begin{proof}
The simultaneous polynomial-approximation theorem of \citet{bagby2002multivariate} gives both bounds with the same
polynomial for smooth functions of compact support.
To apply it to the stated class, use a bounded extension from the
cube, multiply by a smooth cutoff and smooth the extension.
The resulting smooth functions $g_\epsilon$ have support in a fixed
larger cube and satisfy $
 \max_{|\alpha|\le s}\norm{\partial^\alpha g_\epsilon}_\infty
 \le C\norm g_{W^{s,\infty}}
 $ and $
 \norm{g_\epsilon-g}_\infty\to0$  
 on $[-1,1]^d$.   
When $s\ge2$, their first derivatives also converge uniformly to
those of $g$ on the cube.
Apply that  theorem to each $g_\epsilon$ using a polynomial
of total degree at most $q$. The constants in both approximation
bounds are independent of $\epsilon$. For fixed $q$, these
polynomials are uniformly bounded on the cube and belong to a
fixed finite-dimensional space, so their coefficient vectors have
a convergent subsequence. Passing to its limit gives one polynomial
satisfying \eqref{eq:jackson_level} and, when $s\ge2$,
\eqref{eq:jackson_derivative}. Its total degree is at most $q$,
so its degree in each coordinate is at most $q$.
Apply the argument to each component for a vector-valued function.
\end{proof}

\subsection{Uniform sample-profile bounds}
\label{app:uniform_profiles}

This section proves \autoref{thm:uniform_profiles_lowlevel}. According to our previous results, we can use  normalized basis functions in this proof and the fitted functions and algorithm will remain unchanged.

\subsubsection{Local coordinates and relative Gram bounds}

For a unit direction $\theta$ with $\theta_0^\top\theta>-1$,
consider the coordinate vector
\[
 \iota=\frac{Q_{\theta_0}^\top\theta}
              {1+\theta_0^\top\theta},
 \qquad
 \theta(\iota)
 =\frac{(1-\norm{\iota}^2)\theta_0
              +2Q_{\theta_0}\iota}
        {1+\norm{\iota}^2}.
\]
Since $\theta_0^{\top}\theta(\iota) = (1 - \Vert \iota\Vert^2)/(1 + \Vert \iota\Vert^2)$, $\theta_0^{\top}\theta(\iota)\geq c $ can be equivalently expressed as $\Vert \iota\Vert \leq \sqrt{(1-c )/(1+c )}$, which is a ball centered at origin with radius $\sqrt{(1-c )/(1+c )}$. In the first stage, use this parametrization for
$\delta\in\mathcal H_1(c_H)$, and write
$
 p_i(\iota)=p_{1n,i}(\delta(\iota))$ and $\Gamma(\iota)=\E[p_i(\iota)p_i(\iota)^\top].$ 
In the second stage, apply the parametrization separately to
$\delta\in\mathcal C_1$ and $\beta\in\mathcal H_2(c_H)$.
Stack their coordinates as
$\iota=(\iota_\delta^\top,\iota_\beta^\top)^\top$, and write $
p_i(\iota)=p_{2n,i}\bigl(\delta(\iota_\delta),\beta(\iota_\beta)\bigr)$ and $
 \Gamma(\iota)
 =\E[p_i(\iota)p_i(\iota)^\top |D_i=1].
$ 
Let $d=1$ and $q=q_{1n}$ in the first stage, and
$d=2$ and $q=q_{2n}$ in the second stage.
Below, $\partial^k$ denotes any pure or mixed derivative of total
order $k$ with respect to the components of $\iota$.

\begin{lemma}[Locally frozen population normalization]
\label{lem:frozen_normalization}
Suppose that \autoref{ass:fixed_sampling},
\ref{ass:sieve_stability}, and \ref{ass:sieve_growth} hold.
For any two points $\iota,\iota_*$ in the corresponding reparametrized coordinate
domain,
\[
 e^{-Cq^{d+2}\norm{\iota-\iota_*}}\Gamma(\iota_*)
 \preceq \Gamma(\iota)
 \preceq
 e^{Cq^{d+2}\norm{\iota-\iota_*}}\Gamma(\iota_*).
\]
At a fixed coordinate point $\iota_*$, put
$R_*=\Gamma(\iota_*)^{-1/2}$.
Uniformly over $\iota_*$ and all admissible $\iota$ satisfying
$\norm{\iota-\iota_*}\le n^{-3}$, for all sufficiently large $n$, there hold
\[
 \frac12 I
 \preceq R_*\Gamma(\iota)R_*^\top
 \preceq 2I,
 \qquad
 \norm{\partial^k\{R_*p_i(\iota)\}}
 \lesssim q^{d+2k},
 \quad k=0,1,2.
\]
The derivative bounds are uniform over the relevant regressor
support. The same orders hold for raw-index derivatives on each
candidate's own index support, holding its directions fixed.
\end{lemma}

\begin{proof}
Note that the spherical region  $\theta_0^\top\theta\ge c>-1$ corresponds exactly to
the convex ball $
 \norm{\iota}\le\sqrt{(1-c)/(1+c)}.$
Use $c=c_H$ for each global region and
$c=1-r_1^2/2$ for $\mathcal C_1$.
The first-stage coordinate domain is therefore a convex ball,
and the second-stage domain is a product of two convex balls.
The parametrization and its inverse have bounded first and
second derivatives on these fixed domains because their denominators
are bounded away from zero when
$1+\theta_0^\top\theta\ge1+c>0$.
So  differentiation with respect to $\iota$ introduces
only fixed constants in the bounds below.

We next bound the derivatives.
Here $\partial_\ell$ denotes differentiation with respect to
$\iota_\ell$.
For the first stage, differentiating $p_i(\iota)$ and then
multiplying by $\Gamma(\iota)^{-1/2}$ gives
\[
 \Gamma(\iota)^{-1/2}\partial_\ell p_i(\iota)
 =
 \partial_a\overline p_{1n}
       \bigl(A_i(\delta(\iota));\delta(\iota)\bigr)
 Z_i^\top\partial_\ell\delta(\iota),
\]
where the derivative $\partial_a$ acts on the raw-index argument.
For the second-order derivative, differentiate the original basis
twice before multiplying by $\Gamma(\iota)^{-1/2}$. This gives
\begin{align*}
 \Gamma(\iota)^{-1/2}\partial_{\ell m}p_i(\iota)
& =
 \partial_a^2\overline p_{1n}
       \bigl(A_i(\delta(\iota));\delta(\iota)\bigr)\times
 \bigl(Z_i^\top\partial_\ell\delta(\iota)\bigr)
 \bigl(Z_i^\top\partial_m\delta(\iota)\bigr)\\
 &+
 \partial_a\overline p_{1n}
       \bigl(A_i(\delta(\iota));\delta(\iota)\bigr)
 Z_i^\top\partial_{\ell m}\delta(\iota).
\end{align*}
The same chain rule applies in the second stage, with the
pure and mixed raw-index derivatives corresponding to the
two indices.
Bounded regressors, bounded derivatives of the parametrizations,
and \autoref{ass:sieve_stability}(ii) therefore give
\[
 \norm{\Gamma(\iota)^{-1/2}\partial^k p_i(\iota)}
 \lesssim q^{d+2k},
 \qquad k=0,1,2,
\]
uniformly over the coordinate domain and the relevant regressor
support. 

We now compare $\Gamma(\iota)$ at different coordinate points.
Fix any nonzero vector $v$.
By \autoref{ass:sieve_stability}(i),
$v^\top\Gamma(\iota)v>0$.
 Then
\begin{align*}
 |v^\top\partial_\ell\Gamma(\iota)v|
 &=
 2|\mathbb E[
   (v^\top p_i(\iota))
   (v^\top\partial_\ell p_i(\iota))
 ]|\\
 &\le
 2(v^\top\Gamma(\iota)v)^{1/2}
 \left(\E[
   (v^\top\partial_\ell p_i(\iota))^2
 ]\right)^{1/2}\le Cq^{d+2}v^\top\Gamma(\iota)v.
\end{align*}
The last inequality follows from
\[
 |v^\top\partial_\ell p_i(\iota)|
 \le
 \norm{\Gamma(\iota)^{1/2}v}\,
 \norm{\Gamma(\iota)^{-1/2}\partial_\ell p_i(\iota)}
 \lesssim
 q^{d+2}(v^\top\Gamma(\iota)v)^{1/2}.
\]
In the second stage, these expectations are conditional on
$D_i=1$.
Dividing by $v^\top\Gamma(\iota)v$ gives that for every coordinate
$\ell$,
\[
 \left|
 \partial_\ell\log(v^\top\Gamma(\iota)v)
 \right|
 \le Cq^{d+2}.
\]
The coordinate domain is convex, so the segment from $\iota_*$
to $\iota$ remains within that domain. Integrating along this
segment gives
\[
 \left|
 \log\frac{v^\top\Gamma(\iota)v}
              {v^\top\Gamma(\iota_*)v}
 \right|
 \le
 Cq^{d+2}\sum_\ell|\iota_\ell-\iota_{*,\ell}|
 \le
 Cq^{d+2}\norm{\iota-\iota_*},
\]
where the last inequality uses the fixed dimension of $\iota$.
Exponentiating and allowing every nonzero $v$ proves the stated
comparison of the Gram matrices.

Finally, fix $\iota_*$ and hold
$R_*=\Gamma(\iota_*)^{-1/2}$ constant.
\autoref{ass:sieve_growth} implies
$q^{d+2}n^{-3}\to0$ in both stages.
So whenever $\norm{\iota-\iota_*}\le n^{-3}$,
the preceding comparison gives that for all sufficiently large $n$,
\[
 \frac12 I
 \preceq R_*\Gamma(\iota)R_*^\top
 \preceq2I,
 \qquad
 \norm{R_*\Gamma(\iota)^{1/2}}_{\op}\le\sqrt2.
\]
Since $R_*$ is fixed,
\begin{align*}
 \norm{\partial^k\{R_*p_i(\iota)\}}
 &=\norm{R_*\partial^k p_i(\iota)}\le
 \norm{R_*\Gamma(\iota)^{1/2}}_{\op}
 \norm{\Gamma(\iota)^{-1/2}\partial^k p_i(\iota)}\lesssim q^{d+2k},
 \quad k=0,1,2.
\end{align*}
For raw-index derivatives in the first stage, holding the direction
fixed gives, for $a\in\mathcal S_1(\{\delta(\iota)\})$,
\begin{align*}
 \norm{R_*\partial_a^k p_{1,q}(t(a))}
 &\le \norm{R_*\Gamma(\iota)^{1/2}}_{\op}
       \norm{\partial_a^k\overline p_{1n}(a;\delta(\iota))}\lesssim q^{1+2k},
 \quad k=0,1,2.
\end{align*}
The same calculation for the pure and mixed raw-index derivatives
of $p_{2,q}(t(a),t(b))$ gives $q^{2+2k}$ in the second stage.
Here the second factors are bounded by
\autoref{ass:sieve_stability}(ii). This proves the remaining claims.
\end{proof}

\begin{lemma}[Finite-net Bernstein inequality]
\label{lem:net_bernstein}
Let $\mathcal I\subseteq\R^m$ be a fixed compact set with $m$ fixed.
For each $\iota\in\mathcal I$, suppose that
$h_\iota(W_i)\in\R^{d_n}$ is measurable, independent across $i$,
and satisfies $\E[h_\iota(W_i)]=0$.
Suppose that uniformly over $\iota\in\mathcal I$ and $i$
\[
 \norm{h_\iota(W_i)}\le B_n
 \quad\text{almost surely},
 \qquad
 \norm{\E[h_\iota(W_i)h_\iota(W_i)^\top]}_{\op}
 \le V_n^2.
\]
Suppose also that almost surely
\[
 \norm{h_\iota(W_i)-h_{\iota'}(W_i)}
 \le L_n\norm{\iota-\iota'}
 \qquad\text{for all }\iota,\iota'\in\mathcal I,
\]
where $L_n$ is deterministic. Then
\begin{equation}
 \sup_{\iota\in\mathcal I}
 \norm{\frac1n\sum_{i=1}^n h_\iota(W_i)}
 =
 O_p\!\left(
 V_n\sqrt{\frac{d_n\log n}{n}}
 +B_n\frac{d_n\log n}{n}
 +L_n n^{-3}
 \right).
 \label{eq:net_bernstein}
\end{equation}
For $d_{1,n}\times d_{2,n}$ matrix-valued summands, suppose that the
same centering, envelope, and Lipschitz conditions hold, with
the envelope and Lipschitz bounds measured in operator norm.
If both
$\E[h_\iota(W_i)h_\iota(W_i)^\top]$ and
$\E[h_\iota(W_i)^\top h_\iota(W_i)]$
have operator norm at most $V_n^2$, then the analogous
operator-norm bound holds with $d_n$ replaced by
$d_{1,n}+d_{2,n}$.
\end{lemma}

\begin{proof}
Choose an $n^{-3}$-net of $\mathcal I$ containing at most
$Cn^{3m}$ points, and a $1/2$-net of the unit sphere in
$\R^{d_n}$ containing at most $5^{d_n}$ points.
For each parameter-net point $\iota$ and each unit-sphere-net
point $u$, the scalar variables $u^\top h_\iota(W_i)$ are
independent across $i$, centered, and bounded in absolute value
by $B_n$. Their variances  $
 \E[(u^\top h_\iota(W_i))^2]
 =
 u^\top\E[h_\iota(W_i)h_\iota(W_i)^\top]u
 \le V_n^2.$ 
Scalar Bernstein, with tail exponent $Cd_n\log n$ for a
sufficiently large constant $C$, and a union bound over the
at most $Cn^{3m}5^{d_n}$ pairs therefore give
\[
 \left|
 \frac1n\sum_{i=1}^n u^\top h_\iota(W_i)
 \right|
 =
 O_p\!\left(
 V_n\sqrt{\frac{d_n\log n}{n}}
 +B_n\frac{d_n\log n}{n}
 \right)
\]
uniformly over both nets. Here the fixed dimension $m$ and
$d_n\ge1$ ensure that the chosen tail exponent dominates
the logarithm of the number of pairs.

The norm of any vector in $\R^{d_n}$ is at most twice the
largest absolute inner product with the chosen unit-sphere
net. Hence the same bound holds for
$\norm{n^{-1}\sum_i h_\iota(W_i)}$ uniformly over the
parameter-net points.
For any $\iota\in\mathcal I$, choose a net point $\iota_*$
with $\norm{\iota-\iota_*}\le n^{-3}$.
The Lipschitz condition gives
\[
 \norm{
 \frac1n\sum_{i=1}^n h_\iota(W_i)
 -
 \frac1n\sum_{i=1}^n h_{\iota_*}(W_i)
 }
 \le
 \frac1n\sum_{i=1}^n
 \norm{h_\iota(W_i)-h_{\iota_*}(W_i)}
 \le L_n n^{-3}.
\]
Combining these bounds proves \eqref{eq:net_bernstein}.

For matrix-valued summands, choose $1/2$-nets of the unit
spheres in $\R^{d_{1,n}}$ and $\R^{d_{2,n}}$.
Their product contains at most $5^{d_{1,n}+d_{2,n}}$ pairs.
For each pair $u,v$, the scalar variables
$u^\top h_\iota(W_i)v$ are centered and bounded in absolute
value by $B_n$, and $
 \E[(u^\top h_\iota(W_i)v)^2]
 \le
 \E[\norm{h_\iota(W_i)^\top u}^2]
 =
 u^\top\E[h_\iota(W_i)h_\iota(W_i)^\top]u
 \le V_n^2.$ 
Applying the vector-net inequality successively to the left
and right unit spheres gives
\[
 \norm{\frac1n\sum_{i=1}^n h_\iota(W_i)}_{\op}
 \le
 4\max_{u,v}
 \left|
 \frac1n\sum_{i=1}^n u^\top h_\iota(W_i)v
 \right|,
\]
where the maximum is over the two chosen unit-sphere nets.
Scalar Bernstein and the union bound now give the stated
rate with $d_n$ replaced by $d_{1,n}+d_{2,n}$ at the
parameter-net points.
The same Lipschitz argument adds at most $L_n n^{-3}$
when passing to all $\iota\in\mathcal I$.
This proves the matrix bound.
\end{proof}

\begin{lemma}[Uniform empirical Gram stability]
\label{lem:population_gram}Under
 \autoref{ass:fixed_sampling}, \ref{ass:index_regular},
\ref{ass:sieve_stability}, and \ref{ass:sieve_growth}, there hold 
\begin{align}
 \sup_{\delta\in\mathcal H_1(c_H)}
 \norm{\widehat{\overline\Gamma}_{1,n}(\delta)-I}_{\op}
 &=O_p\!\left(q_{1n}^{3/2}\sqrt{\frac{\log n}{n}}
             +q_{1n}^{3}\frac{\log n}{n}\right),
 \label{eq:sample_gram_rate_first}\\
 \sup_{ (\delta,\beta)\in\mathcal C_1\times \mathcal H_2(c_H)}
 \norm{\widehat{\overline\Gamma}_{2,n}(\delta,\beta)-I}_{\op}
 &=O_p\!\left(q_{2n}^{3}\sqrt{\frac{\log n}{n}}
             +q_{2n}^{6}\frac{\log n}{n}\right).
 \label{eq:sample_gram_rate_second}
\end{align}
The same rates hold for
$\widehat{\overline\Gamma}_{j,n}^{-1}-I$. With probability approaching one,
all eigenvalues of $\widehat{\overline\Gamma}_{j,n}$ lie between $1/2$ and $3/2$ uniformly over the
stated regions. On the same data event, $\widehat\Gamma_{1,n}(\delta)$ and $\widehat\Gamma_{2,n}(\delta,\beta)$ are both nonsingular. 
\end{lemma}

\begin{proof}
We first prove \eqref{eq:sample_gram_rate_first}. Use an $n^{-3}$-net
in the parameter coordinates of
 \autoref{lem:frozen_normalization}. At each net point, freeze the
population normalization matrix throughout its neighborhood.
The normalized first-stage basis and its first parameter derivative
then have envelopes $Cq_{1n}$ and $Cq_{1n}^3$, respectively.
At a net point, the centered Gram summand
$\overline p_{1n,i}\overline p_{1n,i}^{\top}-I$ has envelope
$Cq_{1n}^2$. Moreover,
$(pp^{\top})^2=\norm p^2pp^{\top}$ and
$\E[\overline p_{1n,i}\overline p_{1n,i}^{\top}]=I$ give
\[
 \norm{\E[(\overline p_{1n,i}\overline p_{1n,i}^{\top}-I)^2]}_{\op}
 \le
 \norm{\E[\norm{\overline p_{1n,i}}^2
                  \overline p_{1n,i}\overline p_{1n,i}^{\top}]}_{\op}+1
 \lesssim q_{1n}^2.
\]
\autoref{lem:net_bernstein}, with matrix dimensions $q_{1n}+1$,
therefore gives the rate
\[
\max_{\delta\text{ in the net}}
 \left\|
 \frac1n\sum_{i=1}^n
\overline p_{1n,i}(\delta)
    \overline p_{1n,i}(\delta)^\top
 -I_{q_{1n}+1}
 \right\|_{\op} =  O_p\!\left(q_{1n}^{3/2}\sqrt{\frac{\log n}{n}}
            +q_{1n}^{3}\frac{\log n}{n}\right)
\]
simultaneously at all net points. Within a neighborhood, the derivative
of the normalized basis outer product has envelope $Cq_{1n}^4$.
The centered empirical matrix consequently changes by at most
$Cq_{1n}^4n^{-3}$, which is negligible under
 \autoref{ass:sieve_growth}.
Suppress the stage and candidate arguments of
$\Gamma$ and $\widehat\Gamma$. The Gram comparison in
\autoref{lem:frozen_normalization} gives
$\norm{\Gamma^{-1/2}R_*^{-1}}_{\op}^2\le2$ and hence
\begin{align*}
 \norm{\Gamma^{-1/2}(\widehat\Gamma-\Gamma)
                    \Gamma^{-1/2}}_{\op}
 &\le\norm{\Gamma^{-1/2}R_*^{-1}}_{\op}^2
       \norm{R_*(\widehat\Gamma-\Gamma)R_*^{\top}}_{\op}\le2\norm{R_*(\widehat\Gamma-\Gamma)R_*^{\top}}_{\op}.
\end{align*}
This proves
\eqref{eq:sample_gram_rate_first}.

For the second stage, apply the same argument to
$n^{-1}\sum_iD_i\overline p_{2n,i}\overline p_{2n,i}^{\top}$. At a net point its expectation is $P_DI$.
The centered summand has envelope $Cq_{2n}^4$ and matrix
second-moment bound $Cq_{2n}^4$. Its dimension is $(q_{2n}+1)^2$,
so  \autoref{lem:net_bernstein} gives
\[
 \max_{(\delta,\beta)\text{ in the net}}
 \left\|
 \frac1n\sum_{i=1}^n
 D_i\overline p_{2n,i}(\delta,\beta)
    \overline p_{2n,i}(\delta,\beta)^\top
 -P_D I_{(q_{2n}+1)^2}
 \right\|_{\op}
 =
 O_p\!\left(
 q_{2n}^{3}\sqrt{\frac{\log n}{n}}
 +q_{2n}^{6}\frac{\log n}{n}
 \right).
\]
The interpolation error is at most $Cq_{2n}^6n^{-3}$ and is
negligible. Dividing by $S_n/n=P_D+O_p(n^{-1/2})$, which is
bounded away from zero with probability approaching one, adds only
$O_p(n^{-1/2})$. The local population Gram norms are uniformly
bounded, so this additional error is uniform and is dominated by
the given rate. The same norm comparison proves
\eqref{eq:sample_gram_rate_second}.
\end{proof}

\subsubsection{Coefficients and composite profile derivatives}
Let $\pi_{1,n}(\delta)$ and $\pi_{2,n}(\delta,\beta)$ be the
population coefficient vectors in the original Legendre polynomial bases:
\[
 \pi_{1,n}(\delta)
 =\Gamma_{1,n}(\delta)^{-1}\E[p_{1n,i}(\delta)D_i],
 \qquad
 \pi_{2,n}(\delta,\beta)
 =\Gamma_{2,n}(\delta,\beta)^{-1}
   \E[p_{2n,i}(\delta,\beta)Y_i^*\mid D_i=1].
\]
Their fitted functions are the population projections of $F$ and
$G$, respectively, by iterated expectations. Suppressing the candidate directions, write
\[
 \overline\pi_{j,n}=\Gamma_{j,n}^{1/2}\pi_{j,n},
 \qquad
 \widehat{\overline\pi}_{j,n}=\Gamma_{j,n}^{1/2}\widehat\pi_{j,n},
 \qquad j=1,2.
\]

\begin{lemma}[Coefficient and derivative concentration]
\label{lem:coefficient_concentration}
Suppose that \autoref{ass:fixed_sampling},
\ref{ass:index_regular}, \ref{ass:sieve_stability}, and
\ref{ass:sieve_growth} hold.
There hold
\begin{align}
 \sup_{\delta\in\mathcal H_1(c_H)} \norm{
 \widehat{\overline\pi}_{1,n}(\delta)
 -\overline\pi_{1,n}(\delta)
 }
 &=
 O_p\!\left(
 q_{1n}^{3/2}\sqrt{\frac{\log n}{n}}
 +q_{1n}^{3}\frac{\log n}{n}
 \right),
 \label{eq:coef_rate_first}\\
\sup_{(\delta,\beta)\in\mathcal C_1\times\mathcal H_2(c_H)} \norm{
 \widehat{\overline\pi}_{2,n}(\delta,\beta)
 -\overline\pi_{2,n}(\delta,\beta)
 }
 &=
 O_p\!\left(
 q_{2n}^{3}\sqrt{\frac{\log n}{n}}
 +q_{2n}^{6}\frac{\log n}{n}
 \right).
 \label{eq:coef_rate_second}
\end{align}
Moreover, 
\begin{equation}
 \sup_{\delta\in\mathcal H_1(c_H)}\norm{
 \Gamma_{1,n}(\delta)^{1/2}
 D_{T,\delta}(\widehat\pi_{1,n}-\pi_{1,n})(\delta)
 }_{\op}
 =
 O_p\!\left(
 q_{1n}^{9/2}\sqrt{\frac{\log n}{n}}
 +q_{1n}^{6}\frac{\log n}{n}
 \right),
 \label{eq:coef_derivative_first}
\end{equation}
and 
\begin{align}
 \sup_{(\delta,\beta)\in\mathcal C_1\times\mathcal H_2(c_H)} \norm{
 \Gamma_{2,n}(\delta,\beta)^{1/2}
 D_{T,\delta}(\widehat\pi_{2,n}-\pi_{2,n})(\delta,\beta)
 }_{\op}
 =
 O_p\!\left(
 q_{2n}^{7}\sqrt{\frac{\log n}{n}}
 +q_{2n}^{10}\frac{\log n}{n}
 \right),\\
 \sup_{(\delta,\beta)\in\mathcal C_1\times\mathcal H_2(c_H)} \norm{
 \Gamma_{2,n}(\delta,\beta)^{1/2}
 D_{T,\beta}(\widehat\pi_{2,n}-\pi_{2,n})(\delta,\beta)
 }_{\op} =
 O_p\!\left(
 q_{2n}^{7}\sqrt{\frac{\log n}{n}}
 +q_{2n}^{10}\frac{\log n}{n}
 \right),
 \label{eq:coef_derivative_second}
\end{align}
where the operator norms are with respect to all unit tangent directions. 
\end{lemma}

\begin{proof}
We use the same calculation for both stages, with
$d=1$, $q=q_{1n}$ in the first and
$d=2$, $q=q_{2n}$ in the second.
We first differentiate with respect to the coordinates
$\iota$ from \autoref{lem:frozen_normalization}.
In the first stage, these are coordinates for $\delta$;
in the second stage, they contain coordinates for both
$\delta$ and $\beta$.
Recall that
$\partial_\ell=\partial/\partial\iota_\ell$,
$\partial_{\ell k}$ denotes the corresponding second partial
derivative, and $\partial^k$ denotes any pure or mixed
coordinate derivative of total order $k$.
Within an $n^{-3}$-neighborhood of a deterministic net point
$\iota_*$, hold $R_*=\Gamma(\iota_*)^{-1/2}$ fixed and write $
 p_i^*=R_*p_i,$ $
 \Gamma^*=R_*\Gamma R_*^\top,$ $
 \widehat\Gamma^*=R_*\widehat\Gamma R_*^\top,
 $ $
 \pi^*=R_*^{-\top}\pi,$ and $
 \widehat\pi^*=R_*^{-\top}\widehat\pi.$ 
These are the original basis, Gram matrices, and coefficient
vectors expressed using the fixed normalization $R_*$.
All bounds below are uniform over the chosen net points
and over candidate coordinates in their corresponding
neighborhoods.
In the following we also write $P$ and $P_n$ for the population and empirical averages
in the relevant stage, and let $W_i$ be the response being
projected. In the second stage,
$Pf=\E[f_i| D_i=1]$ and
$P_nf=S_n^{-1}\sum_iD_if_i$, so
\[
 (P_n-P)f
 =
 \frac{n^{-1}\sum_iD_i(f_i-Pf)}{S_n/n}.
\]
Also define $e_i=W_i-p_i^{*\top}\pi^*$.
By \autoref{lem:frozen_normalization},
\[
 \frac12 I\preceq\Gamma^*\preceq2I,
 \qquad
 \sup_i\norm{\partial^k p_i^*}\lesssim q^{d+2k},
 \qquad k=0,1,2.
\]
By \autoref{lem:population_gram}, with probability approaching
one, the sample Gram matrices are nonsingular and
$\Vert\widehat\Gamma^*\Vert_{\op}$ and
$\Vert \widehat\Gamma^{*-1}\Vert _{\op}$ are uniformly bounded.
The following works on this event when using or differentiating the
sample normal equations.

We first bound the population coefficient derivatives.
Projection optimality gives
\[
 \pi^{*\top}\Gamma^*\pi^*
 =P[(p_i^{*\top}\pi^*)^2]
 \le PW_i^2,
 \qquad
 Pe_i^2\le PW_i^2.
\]
Consequently, $\norm{\pi^*}\lesssim1$ and $Pe_i^2\lesssim1$.
Differentiating
$\Gamma^*\pi^*=P[p_i^*W_i]$ with respect to $\iota_\ell$
gives
\[
 \Gamma^*\partial_\ell\pi^*
 =
 P[(\partial_\ell p_i^*)W_i]
 -(\partial_\ell\Gamma^*)\pi^*.
\]
Since
\[
 \partial_\ell\Gamma^*
 =
 P[(\partial_\ell p_i^*)p_i^{*\top}
   +p_i^*(\partial_\ell p_i^*)^\top],
\]
Cauchy-Schwarz gives
\[
 \norm{\partial_\ell\Gamma^*}_{\op}
 \le
 2\norm{\Gamma^*}_{\op}^{1/2}
   \bigl(P\norm{\partial_\ell p_i^*}^2\bigr)^{1/2}
 \lesssim q^{d+2}.
\]
Also,
$\norm{P[(\partial_\ell p_i^*)W_i]}
\lesssim q^{d+2}$.
The first differentiated normal equation therefore gives
$\norm{\partial_\ell\pi^*}\lesssim q^{d+2}$.
Differentiating the normal equation twice gives
\begin{align*}
 \Gamma^*\partial_{\ell k}\pi^*
 &=
 P[(\partial_{\ell k}p_i^*)W_i]
 -(\partial_{\ell k}\Gamma^*)\pi^*
 -(\partial_\ell\Gamma^*)\partial_k\pi^*
 -(\partial_k\Gamma^*)\partial_\ell\pi^*.
\end{align*}
The basis derivative bounds imply
\[
 \norm{\partial_{\ell k}\Gamma^*}_{\op}
 \lesssim q^{2d+4},
 \qquad
 \norm{P[(\partial_{\ell k}p_i^*)W_i]}
 \lesssim q^{d+4}.
\]
Substituting these bounds into the preceding identity gives
\begin{equation}
 \max_\ell\norm{\partial_\ell\pi^*}
 \lesssim q^{d+2},
 \qquad
 \max_{\ell,k}\norm{\partial_{\ell k}\pi^*}
 \lesssim q^{2d+4}.
 \label{eq:population_coefficient_derivative_first}
\end{equation}

We now prove the rates for the sieve coefficient deviation.
Subtracting the population and sample normal equations gives
\begin{equation}
 \widehat\pi^*-\pi^*
 =
 \widehat\Gamma^{*-1}P_n[p_i^*e_i],
 \label{eq:coefficient_identity_first}
\end{equation}
where $P[p_i^*e_i]=0$.
Since $\abs{e_i}\lesssim q^d$, the centered summand
$p_i^*e_i$ has envelope $Cq^{2d}$.
Its covariance satisfies
\[
 \norm{P[p_i^*e_i^2p_i^{*\top}]}_{\op}
 \le
 \sup_i\norm{p_i^*}^2Pe_i^2
 \lesssim q^{2d}.
\]
Differentiating $p_i^*e_i$ once and using
\eqref{eq:population_coefficient_derivative_first}
gives a Lipschitz envelope $Cq^{3d+2}$.
The vector dimension is $(q+1)^d\asymp q^d$.
Apply the Bernstein argument in \autoref{lem:net_bernstein}
at all deterministic net points, using each point's own
fixed normalization, and take the union bound over the net.
Then interpolate within each corresponding neighborhood
while holding its $R_*$ fixed.
This gives, uniformly over these neighborhoods,
\begin{equation}
 \norm{P_n[p_i^*e_i]}
 =
 O_p\!\left(
 q^{3d/2}\sqrt{\frac{\log n}{n}}
 +q^{3d}\frac{\log n}{n}
 +q^{3d+2}n^{-3}
 \right).
 \label{eq:centered_coef_moment_first}
\end{equation}
The last term is negligible under
\autoref{ass:sieve_growth}.
The uniform bound on $\widehat\Gamma^{*-1}$ and
\eqref{eq:coefficient_identity_first} therefore imply
\[
 \norm{\widehat\pi^*-\pi^*}
 =
 O_p\!\left(
 q^{3d/2}\sqrt{\frac{\log n}{n}}
 +q^{3d}\frac{\log n}{n}
 \right).
\]

We next bound the coordinate derivatives of the sieve coefficient
error.
Differentiate
$\widehat\Gamma^*(\widehat\pi^*-\pi^*)=P_n[p_i^*e_i]$
with respect to $\iota_\ell$.
Since $P[p_i^*e_i]=0$ at every candidate,
$P[\partial_\ell(p_i^*e_i)]=0$ holds as well.
Hence
\begin{align}
 \partial_\ell(\widehat\pi^*-\pi^*)
 =
 \widehat\Gamma^{*-1}\Bigl(
 (P_n-P)\partial_\ell(p_i^*e_i)-(\partial_\ell\widehat\Gamma^*)
                   (\widehat\pi^*-\pi^*)
 \Bigr).
 \label{eq:derivative_coefficient_decomposition}
\end{align}
Here both the basis and the population coefficient depend
on $\iota$. In particular,
\[
 \partial_\ell(p_i^*e_i)
 =
 (\partial_\ell p_i^*)e_i
 -p_i^*(\partial_\ell p_i^*)^\top\pi^*
 -p_i^*p_i^{*\top}\partial_\ell\pi^*.
\]
The three terms have respective envelopes
$Cq^{2d+2}$, $Cq^{2d+2}$, and $Cq^{3d+2}$.
For the first term, the second-moment bound is
\[
 \norm{
 P[(\partial_\ell p_i^*)e_i^2
   (\partial_\ell p_i^*)^\top]
 }_{\op}
 \le
 \sup_i\norm{\partial_\ell p_i^*}^2Pe_i^2
 \lesssim q^{2d+4}.
\]
For the second term,
\begin{align*}
 \norm{
 P[p_i^*p_i^{*\top}
   ((\partial_\ell p_i^*)^\top\pi^*)^2]
 }_{\op}\le
 \sup_i\abs{(\partial_\ell p_i^*)^\top\pi^*}^2
 \norm{\Gamma^*}_{\op}
 \lesssim q^{2d+4}.
\end{align*}
For the third term,
\begin{align*}
 \norm{
 P[p_i^*p_i^{*\top}
   (p_i^{*\top}\partial_\ell\pi^*)^2]
 }_{\op}\le
 \sup_i\norm{p_i^*}^2
 P[(p_i^{*\top}\partial_\ell\pi^*)^2]
 \lesssim
 q^{2d}\norm{\partial_\ell\pi^*}^2
 \lesssim q^{4d+4}.
\end{align*}
Combining these bounds shows that the covariance operator
norm of $\partial_\ell(p_i^*e_i)$ is at most $Cq^{4d+4}$.
Differentiating its displayed expression once more gives
a Lipschitz envelope $Cq^{4d+4}$, using the first two
basis and coefficient derivative bounds.

The same finite-net argument therefore gives
\[
 \norm{(P_n-P)\partial_\ell(p_i^*e_i)}
 =
 O_p\!\left(
 q^{5d/2+2}\sqrt{\frac{\log n}{n}}
 +q^{4d+2}\frac{\log n}{n}
 +q^{4d+4}n^{-3}
 \right),
\]
uniformly over the net neighborhoods and the finitely many
coordinate indices $\ell$.

On the uniform Gram event, empirical Cauchy-Schwarz gives
\[
 \Vert\partial_\ell\widehat\Gamma^*\Vert_{\op}
 \le
 2\Vert\widehat\Gamma^*\Vert_{\op}^{1/2}
 \bigl(P_n\norm{\partial_\ell p_i^*}^2\bigr)^{1/2}
 \lesssim q^{d+2}.
\]
Multiplying this bound by the coefficient level rate gives
the same two leading terms as in the preceding display.
The growth assumption implies
$q_{1n}^{9}\log n/n\to0$ and
$q_{2n}^{14}\log n/n\to0$, so the interpolation terms
are negligible.
Substitution into
\eqref{eq:derivative_coefficient_decomposition} gives
\[
 \max_\ell
 \norm{\partial_\ell(\widehat\pi^*-\pi^*)}
 =
 O_p\!\left(
 q^{5d/2+2}\sqrt{\frac{\log n}{n}}
 +q^{4d+2}\frac{\log n}{n}
 \right),
\]
uniformly over the same neighborhoods.

We next return to the original coefficients.
Since $R_*^{-\top}=\Gamma(\iota_*)^{1/2}$ is fixed,
\[
 \widehat\pi^*-\pi^*
 =
 \Gamma(\iota_*)^{1/2}(\widehat\pi-\pi),
 \qquad
 \partial_\ell(\widehat\pi^*-\pi^*)
 =
 \Gamma(\iota_*)^{1/2}
 \partial_\ell(\widehat\pi-\pi).
\]
The Gram comparison in
\autoref{lem:frozen_normalization} gives, for every
coefficient vector $v$,
\[
 \norm{\Gamma(\iota)^{1/2}v}^2
 =
 v^\top\Gamma(\iota)v
 \le
 2v^\top\Gamma(\iota_*)v
 =
 2\norm{\Gamma(\iota_*)^{1/2}v}^2.
\]
Thus the preceding bounds also hold with
$\Gamma(\iota)^{1/2}$ in place of
$\Gamma(\iota_*)^{1/2}$.
Since
\[
 \widehat{\overline\pi}-\overline\pi
 =
 \Gamma(\iota)^{1/2}(\widehat\pi-\pi),
\]
taking $d=1$ and $d=2$ proves
\eqref{eq:coef_rate_first} and
\eqref{eq:coef_rate_second}.
Finally, we convert the coordinate derivatives into the
tangent derivatives stated in the lemma.
For the first stage and any $h\in\mathcal T_\delta$,
the chain rule gives
\[
 D_{T,\delta}(\widehat\pi_{1,n}-\pi_{1,n})(\delta)[h]
 =
 \sum_{\ell=1}^{p_Z-1}
 \partial_\ell(\widehat\pi_{1,n}-\pi_{1,n})(\iota)
 D_{T,\delta}\iota_\ell(\delta)[h].
\]
The inverse parametrization has bounded derivatives by
\autoref{lem:frozen_normalization}, and the coordinate
dimension is fixed. Therefore
\[
 \sum_{\ell=1}^{p_Z-1}
 \abs{D_{T,\delta}\iota_\ell(\delta)[h]}
 \lesssim \norm h.
\]
Multiplying the chain-rule identity by
$\Gamma_{1,n}(\delta)^{1/2}$ and taking the supremum over
$h\in\mathcal T_\delta$ with $\norm h=1$ gives
\eqref{eq:coef_derivative_first}.

In the second stage, apply the same argument to the
coordinates of $\delta$ while holding $\beta$ fixed,
and then to the coordinates of $\beta$ while holding
$\delta$ fixed.
These give the operator bounds for $D_{T,\delta}$ on
$\mathcal T_\delta$ and for $D_{T,\beta}$ on
$\mathcal T_\beta$, respectively.
Taking $d=2$ gives
\eqref{eq:coef_derivative_second}.
For simultaneous perturbations
$v\in\mathcal T_\delta$ and $w\in\mathcal T_\beta$,
linearity and the triangle inequality give the same rate,
because $\norm v+\norm w\le\sqrt2$ when
$\norm v^2+\norm w^2=1$.
\end{proof}

\begin{proof}[Proof of \autoref{thm:uniform_profiles_lowlevel}]
\autoref{lem:population_gram} proves the uniform Gram bounds.
We now prove the moment and tangent derivative bounds.
Within each deterministic net neighborhood, use the fixed
normalization and coefficient notation from the proof of
\autoref{lem:coefficient_concentration}.
Write $\partial_\ell$ for differentiation with respect to
the coordinate $\iota_\ell$.
In the first stage, these are coordinates for $\delta$;
in the second stage, they contain coordinates for both
$\delta$ and $\beta$.
All bounds below are uniform over the corresponding parameter
regions and coordinate indices.

For the first stage, write the population fitted function as
$F_{1,n}(a;\delta)
=p_{1,q_{1n}}(t(a))^\top\pi_{1,n}(\delta)$.
Using the equivalent raw-regressor representations of the
profiled moments, adding and subtracting the population
projection gives
\begin{equation}
\begin{aligned}
 \widehat M_{1,n}(\delta)-M_1(\delta)
 ={}&
 \left(\frac1n\sum_{i=1}^n Z_ip_i^{*\top}\right)
 (\widehat\pi^*-\pi^*)\\
 &+
 \left(\frac1n\sum_{i=1}^n-\E\right)
 Z_i\{F_{1,n}(A_i(\delta);\delta)-D_i\}+\E[Z_i e_{1n,i}^{F}(\delta)].
\end{aligned}
\label{eq:score_decomp_coef_first}
\end{equation}
Cauchy-Schwarz inequality gives
\[
 \norm{\frac1n\sum_{i=1}^n Z_ip_i^{*\top}}_{\op}
 \le
 C_Z\norm{\widehat\Gamma^*}_{\op}^{1/2}
 =O_p(1).
\]
The fixed-normalization coefficient bounds from
\autoref{lem:coefficient_concentration} therefore control
the first term.
Projection optimality and boundedness of $Z_i$ give a
uniformly bounded variance for the centered second term.
Its envelope is $Cq_{1n}$, and its Lipschitz envelope in
the coordinates is $Cq_{1n}^{4}$.
The finite-net argument in \autoref{lem:net_bernstein},
including interpolation within the net neighborhoods, gives
\begin{align*}
 \norm{
 \left(\frac1n\sum_{i=1}^n-\E\right)
 Z_i\{F_{1,n}(A_i(\delta);\delta)-D_i\}
 } =
 O_p\!\left(
 \sqrt{\frac{\log n}{n}}
 +q_{1n}\frac{\log n}{n}
 +q_{1n}^{4}n^{-3}
 \right).
\end{align*}
This is dominated by the stochastic terms in $\eta_{1n}$.
For the last term, Cauchy-Schwarz and
\autoref{ass:sieve_stability}(iii) give
\[
 \sup_{\delta\in\mathcal H_1(c_H)}
 \norm{\E[Z_i e_{1n,i}^{F}(\delta)]}
 \le
 C_Z\sup_{\delta\in\mathcal H_1(c_H)}
 \norm{e_{1n,i}^{F}(\delta)}_2
 \lesssim q_{1n}^{-s_1}.
\]
Combining the three bounds proves
\eqref{eq:uniform_score_delta_low}.

We next differentiate
\eqref{eq:score_decomp_coef_first}
with respect to $\iota_\ell$.
The derivative of its first term is
\[
 \left(\frac1n\sum_{i=1}^n Z_ip_i^{*\top}\right)
 \partial_\ell(\widehat\pi^*-\pi^*)
 +
 \left(\frac1n\sum_{i=1}^n
 Z_i(\partial_\ell p_i^*)^\top\right)
 (\widehat\pi^*-\pi^*).
\]
The first matrix factor has operator norm $O_p(1)$, while
\[
 \norm{
 \frac1n\sum_{i=1}^n
 Z_i(\partial_\ell p_i^*)^\top
 }_{\op}
 \le C_Z\sup_i\norm{\partial_\ell p_i^*}
 \lesssim q_{1n}^{3}.
\]
Consequently, the coefficient level and coordinate derivative
bounds established in the proof of
\autoref{lem:coefficient_concentration} give
\begin{align*}
 &\norm{
 \partial_\ell\left[
 \left(\frac1n\sum_{i=1}^n Z_ip_i^{*\top}\right)
 (\widehat\pi^*-\pi^*)
 \right]
 } =
 O_p\!\left(
 q_{1n}^{9/2}\sqrt{\frac{\log n}{n}}
 +q_{1n}^{6}\frac{\log n}{n}
 \right).
\end{align*}

For the centered second term, differentiation of the 
population fit gives
\[
 \partial_\ell\{F_{1,n}(A_i(\delta);\delta)\}
 =
 (\partial_\ell p_i^*)^\top\pi^*
 +p_i^{*\top}\partial_\ell\pi^*.
\]
Thus the derivative includes the movement of both the evaluated
index and the population coefficient.
The basis derivative bounds and
\eqref{eq:population_coefficient_derivative_first}
give an $L_2$ norm at most $Cq_{1n}^{3}$, an envelope
$Cq_{1n}^{4}$, and a Lipschitz envelope $Cq_{1n}^{7}$.
The finite-net argument therefore gives
\begin{align*}
 \norm{
 \left(\frac1n\sum_{i=1}^n-\E\right)
 Z_i\partial_\ell
 \{F_{1,n}(A_i(\delta);\delta)\}
 } =
 O_p\!\left(
 q_{1n}^{3}\sqrt{\frac{\log n}{n}}
 +q_{1n}^{4}\frac{\log n}{n}
 +q_{1n}^{7}n^{-3}
 \right).
\end{align*}
Under \autoref{ass:sieve_growth}, this is dominated by
the preceding bound for the derivative of the first term.
The derivative of the final expectation in
\eqref{eq:score_decomp_coef_first} is
$\E[Z_i\partial_\ell e_{1n,i}^{F}(\delta)]$.
For each $n$, the bounded basis and population coefficient
derivatives, together with the derivative bounds for the
conditional-mean extensions, justify differentiation under
expectation.
To apply the approximation error rate assumption, note that
$\partial_\ell\delta(\iota)\in\mathcal T_\delta$ and
$\norm{\partial_\ell\delta(\iota)}\lesssim1$.
The chain rule gives $
 \partial_\ell e_{1n,i}^{F}(\delta(\iota))
 =
 D_Te_{1n,i}^{F}(\delta)
 [\partial_\ell\delta(\iota)].$ 
Hence \autoref{ass:sieve_stability}(iii) implies
\[
 \norm{\E[Z_i\partial_\ell e_{1n,i}^{F}(\delta)]}
 \le
 C_Z\norm{\partial_\ell e_{1n,i}^{F}(\delta)}_2
 \lesssim q_{1n}^{-(s_1-1)}.
\]
It remains to express the derivative bound in terms of
directions tangent to $\delta$.
For any $h\in\mathcal T_\delta$, the chain rule gives
\[
 D_T(\widehat M_{1,n}-M_1)(\delta)[h]
 =
 \sum_{\ell=1}^{p_Z-1}
 \partial_\ell(\widehat M_{1,n}-M_1)(\delta)
 D_T\iota_\ell(\delta)[h].
\]
The inverse parametrization has uniformly bounded derivatives
by \autoref{lem:frozen_normalization}.
Since the coordinate dimension is fixed,
$\sum_\ell\abs{D_T\iota_\ell(\delta)[h]}
\lesssim\norm h$.
Taking the supremum over $h\in\mathcal T_\delta$ with
$\norm h=1$ therefore gives
\begin{align*}
 \sup_{\delta\in\mathcal H_1(c_H)}
 \norm{
 D_T\widehat M_{1,n}(\delta)-D_TM_1(\delta)
 }_{\op} =
 O_p\!\left(
 q_{1n}^{-(s_1-1)}
 +q_{1n}^{9/2}\sqrt{\frac{\log n}{n}}
 +q_{1n}^{6}\frac{\log n}{n}
 \right).
\end{align*}
This proves \eqref{eq:uniform_derivative_delta_low}.

For the second stage, use the selected averages
$P_nf=S_n^{-1}\sum_iD_if_i$ and
$Pf=\E[f_i\mid D_i=1]$, as in the coefficient proof.
For any of the functions below,
\[
 (P_n-P)f
 =
 \frac{n^{-1}\sum_iD_i(f_i-Pf)}{S_n/n}.
\]
The numerator is an average of independent centered variables,
and $S_n/n\to_p P_D>0$.
Neither $D_i$ nor $S_n$ depends on the candidate parameters,
so the same identity applies after coordinate differentiation.
Within a second-stage net neighborhood,
\[
 p_i^{*\top}\pi^*
 =
 G_{2,n}(A_i(\delta),B_i(\beta);\delta,\beta).
\]
The corresponding moment decomposition is
\begin{align*}
 \widehat M_{2,n}(\beta;\delta)-M_2(\beta;\delta)
 =
 P_n[X_ip_i^{*\top}](\widehat\pi^*-\pi^*)+(P_n-P)[X_i\{p_i^{*\top}\pi^*-Y_i^*\}]+P[X_i e_{2n,i}^{G}(\delta,\beta)].
\end{align*}
The sample matrix that multiplies the coefficient error satisfies
\[
 \norm{P_n[X_ip_i^{*\top}]}_{\op}
 \le C_X\norm{\widehat\Gamma^*}_{\op}^{1/2}
 =O_p(1),
 \qquad
 \norm{P_n[X_i(\partial_\ell p_i^*)^\top]}_{\op}
 \lesssim q_{2n}^{4}.
\]
The coefficient bounds therefore control this term and its
coordinate derivatives.
The centered level term has bounded variance, envelope
$Cq_{2n}^{2}$, and Lipschitz envelope $Cq_{2n}^{6}$.
The first coordinate derivative of $p_i^{*\top}\pi^*$
has conditional $L_2$ norm at most $Cq_{2n}^{4}$,
envelope $Cq_{2n}^{6}$, and Lipschitz envelope
$Cq_{2n}^{10}$.
These follow from the second-stage basis and population
coefficient derivative bounds.
Applying the finite-net argument to the centered selected
averages gives
\begin{align*}
 &\norm{
 (P_n-P)[X_i\{p_i^{*\top}\pi^*-Y_i^*\}]
 } =
 O_p\!\left(
 \sqrt{\frac{\log n}{n}}
 +q_{2n}^{2}\frac{\log n}{n}
 +q_{2n}^{6}n^{-3}
 \right),\\[4pt]
 &\norm{
 (P_n-P)[X_i\partial_\ell(p_i^{*\top}\pi^*)]
 } =
 O_p\!\left(
 q_{2n}^{4}\sqrt{\frac{\log n}{n}}
 +q_{2n}^{6}\frac{\log n}{n}
 +q_{2n}^{10}n^{-3}
 \right).
\end{align*}
The interpolation terms are negligible under
\autoref{ass:sieve_growth}.
For the deterministic level term,
\autoref{ass:sieve_stability}(iii) gives
\[
 \norm{P[X_i e_{2n,i}^{G}(\delta,\beta)]}
 \le
 C_X\norm{e_{2n,i}^{G}(\delta,\beta)}_{2,D}
 \lesssim q_{2n}^{-s_2}.
\]
Combining this with the coefficient and centered level
bounds proves \eqref{eq:uniform_score_beta_low}.
For the deterministic derivative term, the chain rule gives
\[
 \partial_\ell e_{2n,i}^{G}(\delta,\beta)
 =
 D_Te_{2n,i}^{G}(\delta,\beta)
 [\partial_\ell\delta(\iota),
  \partial_\ell\beta(\iota)].
\]
The two directions on the right belong to
$\mathcal T_\delta$ and $\mathcal T_\beta$, respectively,
and have uniformly bounded norms.
For a coordinate of $\delta$, the second direction
is zero; for a coordinate of $\beta$, the first
direction is zero.
Thus \autoref{ass:sieve_stability}(iii) implies
\[
 \norm{P[X_i\partial_\ell e_{2n,i}^{G}(\delta,\beta)]}
 \le
 C_X\norm{\partial_\ell e_{2n,i}^{G}(\delta,\beta)}_{2,D}
 \lesssim q_{2n}^{-(s_2-1)}.
\]
Differentiation under the selected expectation is justified
by the same boundedness argument as in the first stage.
Combining these bounds with the coefficient derivative
bounds gives, for every coordinate $\iota_\ell$,
\[
 \norm{
 \partial_\ell
 \{\widehat M_{2,n}(\beta;\delta)-M_2(\beta;\delta)\}
 }
 =
 O_p\!\left(
 q_{2n}^{-(s_2-1)}
 +q_{2n}^{7}\sqrt{\frac{\log n}{n}}
 +q_{2n}^{10}\frac{\log n}{n}
 \right).
\]
Use the bounded derivative of the inverse parametrization
separately for the $\beta$ coordinates, holding $\delta$
fixed, and for the $\delta$ coordinates, holding $\beta$
fixed.
Taking the corresponding suprema over unit directions in
$\mathcal T_\beta$ and $\mathcal T_\delta$ gives
\begin{align*}
 &\sup_{\delta\in\mathcal C_1,
                  \beta\in\mathcal H_2(c_H)}
 \norm{
 D_{T,\beta}\widehat M_{2,n}(\beta;\delta)
 -D_{T,\beta}M_2(\beta;\delta)
 }_{\op} =
 O_p\!\left(
 q_{2n}^{-(s_2-1)}
 +q_{2n}^{7}\sqrt{\frac{\log n}{n}}
 +q_{2n}^{10}\frac{\log n}{n}
 \right),\\[4pt]
 &\sup_{\delta\in\mathcal C_1,
                  \beta\in\mathcal H_2(c_H)}
 \norm{
 D_{T,\delta}\widehat M_{2,n}(\beta;\delta)
 -D_{T,\delta}M_2(\beta;\delta)
 }_{\op}=
 O_p\!\left(
 q_{2n}^{-(s_2-1)}
 +q_{2n}^{7}\sqrt{\frac{\log n}{n}}
 +q_{2n}^{10}\frac{\log n}{n}
 \right).
\end{align*}
These prove
\eqref{eq:uniform_derivative_betabeta_low} and
\eqref{eq:uniform_derivative_betadelta_low}.
\end{proof}
\section{Finite-Sample Maps and Statistical Rates}
\label{app:sample_convergence}

We first transfer the uniform moment bounds to the normalized updates.
We then establish local fixed points and their statistical rates, and apply
these conclusions in the order of the two algorithms.

\begin{lemma}[Normalization and its derivative]
\label{lem:normalization_lipschitz}
\label{lem:normalization_derivative}
For nonzero $v,w\in\R^p$,
\begin{align}
 \norm{\Retr(v)-\Retr(w)}
 &\le\frac{2\norm{v-w}}{\min(\norm v,\norm w)},
 \label{eq:normalization_lipschitz}\\
 D\Retr(v)[h]
 &=\frac{1}{\norm v}
    \{I-\Retr(v)\Retr(v)^{\top}\}h,
 \label{eq:normalization_derivative}
\end{align}
where $D$ denotes the directional derivative. 
For every $a>0$, a finite constant $C_a$ satisfies
\begin{equation}
 \norm{D\Retr(v)-D\Retr(w)}_{\op}
 \le C_a\norm{v-w}
 \quad\text{whenever }\min(\norm v,\norm w)\ge a.
 \label{eq:normalization_derivative_lipschitz}
\end{equation}
\end{lemma}

\begin{proof}
For \eqref{eq:normalization_lipschitz}, by the triangle
inequality,
\begin{align*}
 \norm{\frac{v}{\norm v}-\frac{w}{\norm w}}
 &\le \norm{\frac{v}{\norm v}-\frac{v}{\norm w}}
       +\frac{\norm{v-w}}{\norm w}=\frac{\abs{\norm w-\norm v}+\norm{v-w}}{\norm w}
 \le\frac{2\norm{v-w}}{\min(\norm v,\norm w)}.
\end{align*}
For \eqref{eq:normalization_derivative}, differentiate directly:
\[
 D\Retr(v)[h]
 =\left.\frac{d}{du}\frac{v+uh}{\norm{v+uh}}\right|_{u=0}
 =\frac{h}{\norm v}-\frac{v(v^{\top}h)}{\norm v^3}
 =\frac{(I-\Retr(v)\Retr(v)^{\top})h}{\norm v}.
\]
Finally, if $\min(\norm v,\norm w)\ge a$, then
\[
 \abs{\frac1{\norm v}-\frac1{\norm w}}
 \le\frac{\norm{v-w}}{a^2},
 \qquad
 \norm{\Retr(v)\Retr(v)^{\top}
             -\Retr(w)\Retr(w)^{\top}}_{\op}
 \le2\norm{\Retr(v)-\Retr(w)}.
\]
Substituting these bounds into the derivative formula gives
\eqref{eq:normalization_derivative_lipschitz} with $C_a=5/a^2$.
\end{proof}

\begin{proof}[Proof of  \autoref{thm:sample_global_entry}]
We first prove part (i). Population tangency gives
\begin{equation}
 \begin{aligned}
  &\norm{\delta-\gamma_1M_1(\delta)}^2
  =1+\gamma_1^2\norm{M_1(\delta)}^2\ge1,\\
  &\norm{\beta-\gamma_2M_2(\beta;\delta)}^2
  =1+\gamma_2^2\norm{M_2(\beta;\delta)}^2\ge1.
 \end{aligned}
 \label{eq:population_prenorm_lower}
\end{equation}
By  \autoref{thm:uniform_profiles_lowlevel},
\[
 \norm{\delta-\gamma_1\widehat M_{1,n}(\delta)}
 \ge1-\gamma_1\norm{\widehat M_{1,n}(\delta)-M_1(\delta)}
 \ge\tfrac12
\]
uniformly over $\mathcal H_1(c_H)$ with probability approaching one.
 \autoref{lem:normalization_lipschitz} therefore gives
\begin{equation}
 \begin{aligned}
 \sup_{\delta\in\mathcal H_1(c_H)}
 \norm{\widehat{\mathcal U}_{1,n}(\delta)-\mathcal U_1(\delta)}\le4\gamma_1
 \sup_{\delta\in\mathcal H_1(c_H)}
 \norm{\widehat M_{1,n}(\delta)-M_1(\delta)}
 =O_p(\eta_{1n})=o_p(1).
 \end{aligned}
 \label{eq:global_sample_map_delta}
\end{equation}
Since $\norm{\delta_0}=1$, on the event where this supremum is at
most $\omega_1(c_H)/2$,
\[
 \delta_0^{\top}\widehat{\mathcal U}_{1,n}(\delta)-c_H
 \ge\delta_0^{\top}\mathcal U_1(\delta)-c_H
       -\norm{\widehat{\mathcal U}_{1,n}(\delta)-\mathcal U_1(\delta)}
 \ge\omega_1(c_H)/2.
\]
This proves \eqref{eq:sample_global_selfmap_delta}.

The population alignment gain is at least $\kappa_1(r_1)>0$ on
$\mathcal H_1(c_H)\setminus\operatorname{int}(\mathcal C_1)$.
Taking the supremum in \eqref{eq:global_sample_map_delta} to be
at most $\kappa_1(r_1)/2$ also gives
\begin{equation}
 \inf_{\delta\in\mathcal H_1(c_H)\setminus
                    \operatorname{int}(\mathcal C_1)}
 \{\delta_0^{\top}\widehat{\mathcal U}_{1,n}(\delta)
                   -\delta_0^{\top}\delta\}
 \ge\kappa_1(r_1)/2.
 \label{eq:sample_transition_gain_delta}
\end{equation}
On this set, $M_1(\delta)\ne0$; otherwise
$\mathcal U_1(\delta)=\delta$, which contradicts the positive gain.
Continuity and compactness consequently give a strictly positive
minimum of $\norm{M_1(\delta)}$ there. Since
$\Proj{\delta}M_1(\delta)=M_1(\delta)$,
\[
 \norm{\Proj{\delta}\widehat M_{1,n}(\delta)}
 \ge\norm{M_1(\delta)}
       -\norm{\widehat M_{1,n}(\delta)-M_1(\delta)}.
\]
Thus the sample tangent score is uniformly bounded away from zero
on this data event. The increment is bounded away from zero as well,
because \eqref{eq:sample_transition_gain_delta} implies
\[
 \norm{\widehat{\mathcal U}_{1,n}(\delta)-\delta}
 \ge\delta_0^{\top}
       \{\widehat{\mathcal U}_{1,n}(\delta)-\delta\}
 \ge\kappa_1(r_1)/2.
\]
As $\tau_{1,n}\to0$, neither stopping criterion holds before entry.
If a trajectory remained outside $\mathcal C_1$ for
$\overline K_1$ updates, its alignment would be at least
$c_H+\overline K_1\kappa_1(r_1)/2>1$, which leads to a contradiction.
This proves \eqref{eq:sample_entry_bound_delta} uniformly over
all starting points in the global region.

For part (ii), consistency gives
$\mathbb P(\delta_n\in\mathcal C_1)\to1$.
For $\delta\in\mathcal C_1$, write
$\delta=\sqrt{1-\norm a^2}\,\delta_0+Q_{\delta_0}a$, where
$a=Q_{\delta_0}^{\top}\delta$.
The derivative of this expression with respect to $a$ is bounded
on $\mathcal C_1$ since $r_1<\sqrt2$.
The chain rule, \autoref{ass:index_regular}, and bounded
regressors therefore bound the derivative of
$M_2(\beta;\delta)$ with respect to $a$ uniformly over
$\beta\in\mathcal H_2(c_H)$. The mean-value inequality and
$\norm a\le\norm{\delta-\delta_0}$ give
\begin{equation}
 \sup_{\beta\in\mathcal H_2(c_H)}
 \norm{M_2(\beta;\delta_n)-M_2(\beta;\delta_0)}
 \lesssim\norm{\delta_n-\delta_0}=o_p(1).
 \label{eq:outcome_oracle_perturbation_global}
\end{equation}
Combining this with the uniform sample moment bound and
\eqref{eq:population_prenorm_lower} gives
\begin{equation}
 \sup_{\beta\in\mathcal H_2(c_H)}
 \norm{\widehat{\mathcal U}_{2,n}(\beta;\delta_n)
                     -\mathcal U_2(\beta;\delta_0)}=o_p(1).
 \label{eq:global_sample_map_beta}
\end{equation}
The preceding first-stage argument now applies to the oracle map
$\mathcal U_2(\cdot;\delta_0)$. Specifically,
\eqref{eq:global_sample_map_beta} preserves half the inward margin
$\omega_2(c_H)$ and half the alignment gain $\kappa_2(r_2)$ on
$\mathcal H_2(c_H)\setminus\operatorname{int}(\mathcal C_2)$.
On this compact set, $\norm{M_2(\beta;\delta_0)}$ has a strictly
positive minimum. The sample tangent score and increment are
therefore bounded away from zero, so neither stopping criterion
holds before entry. Summing the gains proves
\eqref{eq:sample_entry_bound_beta}.
\end{proof}

\begin{proof}[Proof of  \autoref{thm:sample_contraction}]

Equation~\eqref{eq:population_prenorm_lower} and uniform
moment approximation bound the population and sample pre-update
norms below by $1$ and $1/2$  with probability
approaching one. Note that, for example, the chain rule gives
\[
 D_T\widehat{\mathcal U}_{1,n}(\delta)[h]
 =\frac{
 \{I-\widehat{\mathcal U}_{1,n}(\delta)
             \widehat{\mathcal U}_{1,n}(\delta)^{\top}\}
 \{h-\gamma_1D_T\widehat M_{1,n}(\delta)[h]\}}
 {\norm{\delta-\gamma_1\widehat M_{1,n}(\delta)}}.
\]
The population derivative has the same expression with hats
removed. Subtracting the two expressions and applying
 \autoref{lem:normalization_derivative}, the bounded population
moment derivatives, and \autoref{thm:uniform_profiles_lowlevel}
then gives
\begin{align}
 &\sup_{\delta\in\mathcal C_1}
 \norm{\widehat{\mathcal U}_{1,n}(\delta)-\mathcal U_1(\delta)}
 =O_p(\eta_{1n}),
 \label{eq:sample_map_level_delta}\\
 &\sup_{\delta\in\mathcal C_1}
 \norm{D_T\widehat{\mathcal U}_{1,n}(\delta)
                   -D_T\mathcal U_1(\delta)}_{\op}
 =o_p(1),
 \label{eq:sample_map_derivative_delta}\\
 &\sup_{\substack{\delta\in\mathcal C_1\\\beta\in\mathcal C_2}}
 \norm{\widehat{\mathcal U}_{2,n}(\beta;\delta)
                   -\mathcal U_2(\beta;\delta)}
 =O_p(\eta_{2n}),
 \label{eq:sample_map_level_beta}\\
 &\sup_{\substack{\delta\in\mathcal C_1\\\beta\in\mathcal C_2}}
 \norm{D_{T,\beta}\widehat{\mathcal U}_{2,n}(\beta;\delta)
                   -D_{T,\beta}\mathcal U_2(\beta;\delta)}_{\op}
 =o_p(1).
 \label{eq:sample_map_derivative_beta}
\end{align}
The same calculation gives the last derivative bound with respect
to $\delta$ in place of $\beta$.

We next prove the self-map assertions. Since
$\mathcal U_1(\delta_0)=\delta_0$, population contraction gives
\[
 \sup_{\delta\in\mathcal C_1}
 \norm{\widehat{\mathcal U}_{1,n}(\delta)-\delta_0}
 \le\rho_1r_1+
       \sup_{\delta\in\mathcal C_1}
       \norm{\widehat{\mathcal U}_{1,n}(\delta)-\mathcal U_1(\delta)}
 <r_1
\]
with probability approaching one. For the second stage,
\eqref{eq:population_selfmap_beta_uniform}, continuity, and
compactness give
\[
 r_2-\sup_{\delta\in\mathcal C_1,\beta\in\mathcal C_2}
       \norm{\mathcal U_2(\beta;\delta)-\beta_0}>0.
\]
Equation~\eqref{eq:sample_map_level_beta} preserves this strict
margin. Hence the second-stage sample map is a self-map of
$\mathcal C_2$ uniformly over $\delta\in\mathcal C_1$.

To prove contraction in Euclidean distance, use the same sphere
representation as in the previous population proof. For the first stage,
\[
 \delta=\sqrt{1-\norm a^2}\,\delta_0+Q_{\delta_0}a,
 \qquad
 \frac{\partial\delta}{\partial a^{\top}}
 =Q_{\delta_0}-\frac{\delta_0a^{\top}}{\sqrt{1-\norm a^2}}.
\]
The coordinate domain is the convex ball
$\norm a\le r_1\sqrt{1-r_1^2/4}$, and the displayed derivative
has operator norm at most $(1-r_1^2/2)^{-1}$.
Equation~\eqref{eq:sample_map_derivative_delta} and the chain rule
therefore bound the derivative, with respect to $a$, of
$\widehat{\mathcal U}_{1,n}(\delta)-\mathcal U_1(\delta)$ by
$o_p(1)$ uniformly on that ball. The mean-value inequality gives
\begin{align*}
 &\norm{
   \{\widehat{\mathcal U}_{1,n}(\delta_1)-\mathcal U_1(\delta_1)\}
  -\{\widehat{\mathcal U}_{1,n}(\delta_2)-\mathcal U_1(\delta_2)\}}\\
 &\qquad\le o_p(1)
       \norm{Q_{\delta_0}^{\top}(\delta_1-\delta_2)}
 \le o_p(1)\norm{\delta_1-\delta_2},
 \qquad \delta_1,\delta_2\in\mathcal C_1.
\end{align*}
Adding the population contraction bound yields a sample modulus
at most $\rho_1+o_p(1)$. The same argument for
$\beta=\sqrt{1-\norm b^2}\,\beta_0+Q_{\beta_0}b$ gives modulus
at most $\rho_2+o_p(1)$, uniformly over $\delta\in\mathcal C_1$.
Choose fixed $\overline\rho_j\in(\rho_j,1)$ for $j=1,2$.
Both contraction assertions then hold on a common event of
probability approaching one.

For the fixed-point equations, population tangency gives
\begin{align}
 \inf_{\delta\in\mathcal C_1}
 \{1-\gamma_1\delta^{\top}\widehat M_{1,n}(\delta)\}
 &\ge\tfrac12,
 \label{eq:local_retraction_regular_delta}\\
 \inf_{\substack{\delta\in\mathcal C_1\\\beta\in\mathcal C_2}}
 \{1-\gamma_2\beta^{\top}\widehat M_{2,n}(\beta;\delta)\}
 &\ge\tfrac12
 \label{eq:local_retraction_regular_beta}
\end{align}
on the same event for large $n$, since the difference between each
left-hand side and $1$ is bounded by the corresponding uniform
moment error times $\gamma_j$. The sample moments are also
uniformly bounded. Each closed cap is complete in Euclidean
distance. Banach's fixed-point theorem consequently gives unique
fixed points, and  \autoref{lem:fixed_point_tangent} identifies
them with \eqref{eq:sample_fixed_score_delta} and
\eqref{eq:sample_fixed_score_beta}.

Finally, repeated contraction gives
\eqref{eq:delta_iteration_to_fixed} and
\eqref{eq:beta_iteration_to_fixed}. For example,
\begin{align*}
 \norm{\widehat\delta^{K_1+k+1}-\widehat\delta^{K_1+k}}
 &\le\norm{\widehat\delta^{K_1+k+1}-\widehat\delta_n^\dagger}
       +\norm{\widehat\delta^{K_1+k}-\widehat\delta_n^\dagger}\le(1+\overline\rho_1)\overline\rho_1^k
       \norm{\widehat\delta^{K_1}-\widehat\delta_n^\dagger}
 \rightarrow0.
\end{align*}
Thus every positive increment tolerance is met after finitely many
post-entry iterations. The second stage follows in the same way.
The two-sided bound in  \autoref{lem:fixed_point_tangent} and
bounded sample moments also imply that the tangent score tends
to zero along these iterates.
\end{proof}

\begin{proof}[Proof of  \autoref{thm:sphere_consistency}]
We first prove the rates for the local fixed points. The projection
argument in \autoref{lem:first_oracle_sphere}, proved below
without using this theorem, gives
\[
 \norm{\widehat M_{1,n}(\delta_0)}
 =O_p(n^{-1/2}+q_{1n}^{-2s_1}),\qquad
 \norm{\widehat M_{2,n}(\beta_0;\delta_0)}
 =O_p(n^{-1/2}+q_{2n}^{-2s_2}).
\]
Work on the event of local self-mapping and contraction from
\autoref{thm:sample_contraction}. Since
$\widehat\delta_n^\dagger
 =\widehat{\mathcal U}_{1,n}(\widehat\delta_n^\dagger)$,
\begin{align*}
 \norm{\widehat\delta_n^\dagger-\delta_0}
 \le\norm{\widehat{\mathcal U}_{1,n}(\widehat\delta_n^\dagger)
                  -\widehat{\mathcal U}_{1,n}(\delta_0)}
       +\norm{\widehat{\mathcal U}_{1,n}(\delta_0)-\delta_0}\le\overline\rho_1\norm{\widehat\delta_n^\dagger-\delta_0}
       +\norm{\widehat{\mathcal U}_{1,n}(\delta_0)-\delta_0}.
\end{align*}
The last term is $O_p(n^{-1/2}+q_{1n}^{-2s_1})$ by the
normalization bound and $M_1(\delta_0)=0$. Dividing by
$1-\overline\rho_1>0$ proves \eqref{eq:fixed_delta_rate}.

Bounded population derivatives with respect to $\delta$ and their
uniform sample approximation imply bounded derivatives of the
second-stage sample update with respect to $\delta$.
Applying the sphere representation and the mean-value inequality used
in the preceding proof, there is a fixed $C<\infty$ such that,
with probability approaching one,
\begin{equation}
 \sup_{\beta\in\mathcal C_2}
 \norm{\widehat{\mathcal U}_{2,n}(\beta;\delta)
            -\widehat{\mathcal U}_{2,n}(\beta;\delta')}
 \le C\norm{\delta-\delta'}, \qquad \delta,\delta'\in\mathcal C_1.
 \label{eq:sample_map_delta_lipschitz}
\end{equation}
For every $\delta\in\mathcal C_1$, insert
$\widehat{\mathcal U}_{2,n}(\beta_0;\delta)$ and
$\widehat{\mathcal U}_{2,n}(\beta_0;\delta_0)$ between the
fixed-point identity and $\beta_0$. Contraction in $\beta$ and
\eqref{eq:sample_map_delta_lipschitz} give
\begin{equation}
 (1-\overline\rho_2)\norm{\widehat\beta_n^\dagger(\delta)-\beta_0}
 \le\norm{\widehat{\mathcal U}_{2,n}(\beta_0;\delta_0)-\beta_0}
       +C\norm{\delta-\delta_0}.
 \label{eq:outcome_fixed_oracle_bound}
\end{equation}
The first term on the right-hand side is $O_p(n^{-1/2}+q_{2n}^{-2s_2})$.
Substituting $\delta=\widehat\delta_n^\dagger$ and using
\eqref{eq:fixed_delta_rate} proves \eqref{eq:fixed_beta_rate}.
The same fixed-point identities also give, for
$\delta,\delta'\in\mathcal C_1$,
\[
 (1-\overline\rho_2)
 \norm{\widehat\beta_n^\dagger(\delta)
                 -\widehat\beta_n^\dagger(\delta')}
 \le C\norm{\delta-\delta'}.
\]
We next prove the rates for the stopped estimates in the order of
the two algorithms. For any contraction $g$ with modulus
$\rho<1$ and fixed point $x^\dagger$,
\[
 \norm{x-x^\dagger}
 \le\norm{x-g(x)}+\norm{g(x)-g(x^\dagger)}
 \le\norm{x-g(x)}+\rho\norm{x-x^\dagger}.
\]
Consequently,
\begin{equation}
 \norm{x-x^\dagger}
 \le\frac{\norm{x-g(x)}}{1-\rho}.
 \label{eq:contraction_residual_bound}
\end{equation}
At a stopping iteration, the reported output is $g(x)$ and
$\norm{g(x)-x^\dagger}\le\rho\norm{x-x^\dagger}$.
Under increment stopping, $\norm{x-g(x)}\le\tau_n$;
under tangent-score stopping,
 \autoref{lem:fixed_point_tangent},
\eqref{eq:local_retraction_regular_delta} and 
\eqref{eq:local_retraction_regular_beta} bound it by
$2\gamma_j\tau_n$ in stage $j$, since the radial factor is at least
$1/2$. This is a fixed multiple of $\tau_n$ because $\gamma_j$ is fixed.
Thus both the input and the reported output are within $C\tau_n$
of the relevant local fixed point.

\autoref{ass:initialization} and
 \autoref{thm:sample_global_entry}(i) give first-stage entry
within $\overline K_1$ updates and rule out an earlier stop, with
probability approaching one.  \autoref{thm:sample_contraction}
then ensures finite stopping. The preceding bound yields
\begin{equation}
 \norm{\widehat\delta-\widehat\delta_n^\dagger}=O_p(\tau_{1,n}).
 \label{eq:stopped_delta_fixed}
\end{equation}
Combining this with \eqref{eq:fixed_delta_rate} proves
\eqref{eq:delta_rate_final}, and in particular
$\widehat\delta\to_p\delta_0$.
The Lipschitz bound for the outcome fixed points now gives
\begin{equation}
 \norm{\widehat\beta_n^\dagger(\widehat\delta)
          -\widehat\beta_n^\dagger(\widehat\delta_n^\dagger)}
 =O_p(\tau_{1,n}),
 \label{eq:beta_fixed_generated_difference}
\end{equation}
which, together with \eqref{eq:fixed_beta_rate}, proves
\eqref{eq:actual_beta_fixed_rate}.

We can now apply \autoref{thm:sample_global_entry}(ii)
with $\delta_n=\widehat\delta$. It gives second-stage entry within
$\overline K_2$ updates and rules out premature stopping.
Local contraction ensures finite stopping, and the same residual
bound gives
\begin{align}
 \norm{\widehat\beta-\widehat\beta_n^\dagger(\widehat\delta)}
 &=O_p(\tau_{2,n}),
 \label{eq:stopped_beta_actual_fixed}\\
 \norm{\widehat\beta
             -\widehat\beta_n^\dagger(\widehat\delta_n^\dagger)}
 &=O_p(\tau_{1,n}+\tau_{2,n}).
 \label{eq:stopped_beta_fixed}
\end{align}
The second line follows from the first and
\eqref{eq:beta_fixed_generated_difference}. Combining it with
\eqref{eq:fixed_beta_rate} proves \eqref{eq:beta_rate_final}.
\end{proof}

\section{Oracle Scores and Asymptotic Linear Representations}
\label{app:rootn}

The score at the truth has a sharper bound than the uniform approximation
error. Exact least-squares residualization makes its approximation bias a
product of two projection errors. This fact supplies both the statistical
rates in  \autoref{thm:sphere_consistency} and the expansions below.

\begin{lemma}[Oracle profile scores]
\label{lem:first_oracle_sphere}
\label{lem:oracle_score_sphere}
Under  \autoref{ass:fixed_sampling}, \ref{ass:index_regular},
\ref{ass:sieve_stability}, and \ref{ass:sieve_growth},
\begin{align}
 \norm{\widehat M_{1,n}(\delta_0)}
 &=O_p(n^{-1/2}+q_{1n}^{-2s_1}),
 \label{eq:oracle_level_first}\\
 \norm{\widehat M_{2,n}(\beta_0;\delta_0)}
 &=O_p(n^{-1/2}+q_{2n}^{-2s_2}).
 \label{eq:oracle_level_second}
\end{align}
If $\sqrt n\,q_{jn}^{-2s_j}\to0$ for the corresponding stage, then
\begin{align}
 \sqrt n\,\Proj{\delta_0}\widehat M_{1,n}(\delta_0)
 &=-\frac1{\sqrt n}\sum_{i=1}^n\xi_{1i}\eps_{1i}+o_p(1),
 \label{eq:first_oracle_expansion}\\
 \sqrt n\,\Proj{\beta_0}\widehat M_{2,n}(\beta_0;\delta_0)
 &=-\frac1{\sqrt n}\sum_{i=1}^n
       P_D^{-1}D_i\xi_{2i}\eps_{2i}+o_p(1).
 \label{eq:oracle_score_expansion_sphere}
\end{align}
\end{lemma}

\begin{proof}
{
We first prove the first-stage statements. Let $P$ have $i$-th row
$p_{1n,i}(\delta_0)^{\top}$ and define 
$H=P(P^{\top}P)^{-1}P^{\top}$ and $N=I-H$.
Stack $Z_i^{\top}$ in $Z$ and $D_i$ in $D$.
By  \autoref{lem:population_gram}, these matrices are well defined
with probability approaching one. On this data event,
$H^{\top}=H=H^2$, $N^{\top}=N=N^2$, $NP=0$, and
$\operatorname{tr}(H)=q_{1n}+1$.
In the matrix calculations below, $\xi_1$ and $\eps_1$ stack
$\xi_{1i}^{\top}$ and $\eps_{1i}$, respectively; similarly,
$e_{1n}^{F}$ and $e_{1n}^{\mu_1}$ stack the projection errors
in  \autoref{ass:sieve_stability}(iii), evaluated at $\delta_0$.
That assumption and Markov's inequality give
\begin{equation}
 \frac1n\norm{e_{1n}^{F}}^2=O_p(q_{1n}^{-2s_1}),
 \qquad
 \frac1n\norm{e_{1n}^{\mu_1}}_F^2=O_p(q_{1n}^{-2s_1}).
 \label{eq:oracle_projection_errors}
\end{equation}
The fitted response vector is $HD$, so
$\widehat M_{1,n}(\delta_0)=-n^{-1}Z^{\top}ND$.
The population sieve projections are in the column span of $P$;
hence $ND=N(\eps_1-e_{1n}^{F})$ and
$NZ=N(\xi_1-e_{1n}^{\mu_1})$. Expanding their product gives
\begin{align}
 \widehat M_{1,n}(\delta_0)
 =&-\frac1n\xi_1^{\top}\eps_1
       +\frac1n\xi_1^{\top}H\eps_1
       +\frac1n(e_{1n}^{\mu_1})^{\top}N\eps_1 +\frac1n\xi_1^{\top}Ne_{1n}^{F}
       -\frac1n(e_{1n}^{\mu_1})^{\top}Ne_{1n}^{F}.
 \label{eq:oracle_projection_decomposition}
\end{align}
We bound the four terms after the leading score separately.
Conditional on $(Z_1,\ldots,Z_n)$, the errors $\eps_{1i}$ are
independent, have mean zero, and have bounded variances. Therefore
\[
 \E[\norm{\xi_1^{\top}H\eps_1}^2\mid Z_1,\ldots,Z_n]
 \le C\norm{H\xi_1}_F^2.
\]
Conditional instead on $(A_{01},\ldots,A_{0n})$, the rows of
$\xi_1$ are independent, centered, and bounded, while $H$ is fixed.
Since $H^2=H$, this gives
\[
 \E[\norm{H\xi_1}_F^2\mid A_{01},\ldots,A_{0n}]
 =\sum_{i=1}^nH_{ii}\E[\norm{\xi_{1i}}^2\mid A_{0i}]
 \le C(q_{1n}+1).
\]
The same conditional-centering argument bounds the second moments
of $(e_{1n}^{\mu_1})^{\top}N\eps_1$ and
$\xi_1^{\top}Ne_{1n}^{F}$ by
$C\norm{e_{1n}^{\mu_1}}_F^2$ and
$C\norm{e_{1n}^{F}}^2$, respectively. Thus
\begin{align*}
 n^{-1/2}\norm{\xi_1^{\top}H\eps_1}
 &=O_p\!\left(\sqrt{\frac{q_{1n}+1}{n}}\right),\\
 n^{-1/2}\bigl\{
    \norm{(e_{1n}^{\mu_1})^{\top}N\eps_1}
   +\norm{\xi_1^{\top}Ne_{1n}^{F}}\bigr\}
 &=O_p(q_{1n}^{-s_1}),\\
 n^{-1/2}\norm{(e_{1n}^{\mu_1})^{\top}Ne_{1n}^{F}}
 &\le n^{-1/2}\norm{e_{1n}^{\mu_1}}_F\norm{e_{1n}^{F}}
  =O_p(\sqrt n\,q_{1n}^{-2s_1}).
\end{align*}
The leading sum $n^{-1/2}\sum_i\xi_{1i}\eps_{1i}$ is $O_p(1)$,
because its summands are i.i.d., centered, and bounded.
 \autoref{ass:sieve_growth} implies $(q_{1n}+1)/n\to0$.
Substitution in \eqref{eq:oracle_projection_decomposition} proves
\eqref{eq:oracle_level_first}. If
$\sqrt n\,q_{1n}^{-2s_1}\to0$, all three displayed remainder bounds
vanish. Since $\delta_0^{\top}\xi_{1i}=0$, applying
$\Proj{\delta_0}$ proves \eqref{eq:first_oracle_expansion}.

For the second stage, condition on $(D_1,\ldots,D_n)$ and apply
the same calculation to the selected observations. Replace $Z_i$
by $X_i$ and $D_i$ by $Y_i$, and the first-stage index
by $(A_{0i},B_{0i})$. The projection matrix now has rank
$(q_{2n}+1)^2$. Under the selected law,
$\E[\eps_{2i}\mid Z_i,X_i,D_i=1]=0$ and
$\E[\xi_{2i}\mid A_{0i},B_{0i},D_i=1]=0$, so both conditional
second-moment calculations remain valid.
Moreover, $S_n/n\to_pP_D>0$, and the selected empirical squared
projection errors are $O_p(q_{2n}^{-2s_2})$. Consequently,
\begin{align*}
 \sqrt n\,\widehat M_{2,n}(\beta_0;\delta_0)
 =-\frac n{S_n}\frac1{\sqrt n}
       \sum_{i=1}^nD_i\xi_{2i}\eps_{2i}+O_p\!\left(
       \sqrt{\frac{(q_{2n}+1)^2}{n}}
       +q_{2n}^{-s_2}+\sqrt n\,q_{2n}^{-2s_2}\right).
\end{align*}
Sieve growth makes $(q_{2n}+1)^2/n\to0$, proving
\eqref{eq:oracle_level_second}.
Under $\sqrt n\,q_{2n}^{-2s_2}\to0$, the remainder is $o_p(1)$.
Also, $n/S_n-P_D^{-1}=O_p(n^{-1/2})$ and
$n^{-1/2}\sum_iD_i\xi_{2i}\eps_{2i}=O_p(1)$.
We can therefore replace $n/S_n$ by $P_D^{-1}$.
Finally, $\beta_0^{\top}\xi_{2i}=0$ for selected observations,
which proves \eqref{eq:oracle_score_expansion_sphere}.
}
\end{proof}

\begin{lemma}[Local profile expansions]
\label{lem:first_local_sphere}
\label{lem:generated_index_sphere}
\label{lem:beta_expansion_sphere}
Under  \autoref{ass:fixed_sampling}, \ref{ass:index_regular},
\ref{ass:sieve_stability}, \ref{ass:variation}(i)--(ii), and
\ref{ass:sieve_growth}, uniformly on the fixed local neighborhoods,
\begin{align}
 \Proj{\delta_0}\widehat M_{1,n}(\delta)
 ={}&\Proj{\delta_0}\widehat M_{1,n}(\delta_0)
       +\Phi_1(\delta-\delta_0)+\mathcal E_{1n}(\delta),
 \label{eq:first_local_expansion}\\
 \Proj{\beta_0}\widehat M_{2,n}(\beta;\delta)
 ={}&\Proj{\beta_0}\widehat M_{2,n}(\beta_0;\delta_0)
       +\Sigma_{21}(\delta-\delta_0)+\Phi_2(\beta-\beta_0)
       +\mathcal E_{2n}(\beta;\delta).
 \label{eq:beta_expansion_sphere}
\end{align}
The remainders satisfy
\begin{align}
 \norm{\mathcal E_{1n}(\delta)}
 &\le\{o_p(1)+C\norm{\delta-\delta_0}\}
                       \norm{\delta-\delta_0},
 \label{eq:first_local_remainder}\\
 \norm{\mathcal E_{2n}(\beta;\delta)}
 &\le\{o_p(1)+C(\norm{\delta-\delta_0}
                            +\norm{\beta-\beta_0})\}
                    (\norm{\delta-\delta_0}+\norm{\beta-\beta_0}).
 \label{eq:outcome_local_remainder}
\end{align}
Each $o_p(1)$ term denotes one nonnegative random bound valid throughout the parameter domain, and $C$ is fixed.
\end{lemma}

\begin{proof}

For $\delta\in\mathcal C_1$ and $\beta\in\mathcal C_2$, again we write
\[
 \delta=\sqrt{1-\norm a^2}\,\delta_0+Q_{\delta_0}a,
 \qquad
 \beta=\sqrt{1-\norm b^2}\,\beta_0+Q_{\beta_0}b,
\]
where $a=Q_{\delta_0}^{\top}(\delta-\delta_0)$ and
$b=Q_{\beta_0}^{\top}(\beta-\beta_0)$.
The choices $r_1,r_2<\sqrt2$ make these representations valid
throughout the local neighborhoods. The corresponding sets of $a$
and $b$ are balls with 
radii strictly below one, so the first two
derivatives of the displayed sphere parametrizations are bounded.

We first establish the quadratic population remainder that will be  used below.
Twice differentiating the first-stage composite conditional mean
with respect to $a$ involves the second index derivatives of $F$,
the cross derivatives of the index and the parameter, and the second parameter derivatives, all bounded by \autoref{ass:index_regular}. The bounded first two derivatives of $t$
transfer the spatial bounds to the raw-index arguments. Boundedness
of $Z_i$ and the derivatives of the sphere parametrization therefore
gives bounded second derivatives of $
 a\mapsto
 M_1\!(\sqrt{1-\Vert a\Vert^2}\,\delta_0+Q_{\delta_0}a),$ 
where the same bounds justify differentiation under expectation.
Since its derivative at zero is $\Phi_1Q_{\delta_0}$ by
 \autoref{prop:primitive_geometry}, integration of the
first derivative along $ua$ with $0\le u\le1$  gives
\[
 \norm{\Proj{\delta_0}\{M_1(\delta)-M_1(\delta_0)\}
                  -\Phi_1Q_{\delta_0}a}
 \le C\norm a^2.
\]
For the second stage, bounded $Z_i,X_i$ and the pure and mixed
derivative bounds in  \autoref{ass:index_regular} give the
same conclusion for the function of $(a,b)$ obtained by substituting
the displayed representations into $M_2(\beta;\delta)$.
Its derivatives at zero are $\Sigma_{21}Q_{\delta_0}$ and
$\Phi_2Q_{\beta_0}$. Integration along $(ua,ub)$ yields
\begin{align*}
 \bigl\|\Proj{\beta_0}\{M_2(\beta;\delta)-M_2(\beta_0;\delta_0)\}
       -\Sigma_{21}Q_{\delta_0}a-\Phi_2Q_{\beta_0}b\bigr\|
 \le C(\norm a+\norm b)^2.
\end{align*}
It remains to bound the change in the sample approximation errors
between the candidate and the truth.
 \autoref{thm:uniform_profiles_lowlevel} gives uniform
$o_p(1)$ errors for the tangent derivatives in both stages, under \autoref{ass:sieve_growth}.
The length of the first-stage path
$\sqrt{1-u^2\Vert a\Vert ^2}\,\delta_0+uQ_{\delta_0}a$ is at most
$C\norm a$; the joint path has length at most
$C(\norm a+\norm b)$. Integrating the derivative errors along
these paths therefore gives
\begin{align*}
 \norm{\Proj{\delta_0}
  \bigl[(\widehat M_{1,n}-M_1)(\delta)
              -(\widehat M_{1,n}-M_1)(\delta_0)\bigr]}
 &\le o_p(1)\norm a,\\
 \norm{\Proj{\beta_0}
  \bigl[(\widehat M_{2,n}-M_2)(\beta;\delta)
              -(\widehat M_{2,n}-M_2)(\beta_0;\delta_0)\bigr]}
 &\le o_p(1)(\norm a+\norm b).
\end{align*}
Each random bound is uniform on the stated neighborhoods.
Adding these bounds to the population remainders proves the two
expansions. In doing so, use
$\Phi_1\delta_0=0$, $\Phi_2\beta_0=0$, and
$\Sigma_{21}\delta_0=0$, we can obtain
\[
 \Phi_1Q_{\delta_0}a=\Phi_1(\delta-\delta_0),\qquad
 \Phi_2Q_{\beta_0}b=\Phi_2(\beta-\beta_0),\qquad
 \Sigma_{21}Q_{\delta_0}a=\Sigma_{21}(\delta-\delta_0).
\]
Finally, $\norm a\le\norm{\delta-\delta_0}$ and
$\norm b\le\norm{\beta-\beta_0}$ give
\eqref{eq:first_local_remainder} and
\eqref{eq:outcome_local_remainder}.
\end{proof}

\begin{proof}[Proof of \autoref{thm:sphere_ALR}]
By \autoref{thm:sphere_consistency} and
 \autoref{ass:rootn_lowlevel},
$\Vert \widehat\delta-\delta_0\Vert =O_p(n^{-1/2})$ and
$\Vert \widehat\beta-\beta_0\Vert =O_p(n^{-1/2})$.
To prove the theorem, we  first show that the tangent scores at the reported estimates
are $o_p(n^{-1/2})$.
For the first stage, let $k$ be the stopping iteration, so that
$\widehat\delta=\widehat\delta^{k+1}$.
The local bounds on the sample update and
 \autoref{lem:fixed_point_tangent} give, under either stopping rule,
\[
\Vert \widehat\delta-\widehat\delta^k\Vert =O_p(\tau_{1,n}),
 \qquad
 \Vert \Proj{\widehat\delta^k}
            \widehat M_{1,n}(\widehat\delta^k)\Vert =O_p(\tau_{1,n}).
\]
The sample moments and their tangent derivatives are uniformly
bounded in probability on the local neighborhoods by
 \autoref{thm:uniform_profiles_lowlevel}.
Together with
$\norm{\Proj{\delta}-\Proj{\delta'}}_{\op}
 \le2\norm{\delta-\delta'}$, these bounds imply
\begin{align*}
 \norm{\Proj{\widehat\delta}\widehat M_{1,n}(\widehat\delta)}
 &\le\norm{\Proj{\widehat\delta^k}
                  \widehat M_{1,n}(\widehat\delta^k)}
        +O_p(1)\norm{\widehat\delta-\widehat\delta^k}=O_p(\tau_{1,n})=o_p(n^{-1/2}).
\end{align*}
The same calculation applies to the second-stage stopping
iteration with $\widehat\delta$ held fixed. Thus
\begin{align}
 \norm{\Proj{\widehat\delta}\widehat M_{1,n}(\widehat\delta)}
 &=o_p(n^{-1/2}),\qquad
 \norm{\Proj{\widehat\beta}
             \widehat M_{2,n}(\widehat\beta;\widehat\delta)}
 =o_p(n^{-1/2}).
 \label{eq:stopped_tangent_scores}
\end{align}
\autoref{lem:oracle_score_sphere}, the bounded sample derivatives,
and the root-$n$ rates imply
$\norm{\widehat M_{1,n}(\widehat\delta)}=O_p(n^{-1/2})$ and
$\norm{\widehat M_{2,n}(\widehat\beta;\widehat\delta)}
 =O_p(n^{-1/2})$.
Consequently,
\[
 \norm{\{\Proj{\widehat\delta}-\Proj{\delta_0}\}
                  \widehat M_{1,n}(\widehat\delta)}
 \le2\norm{\widehat\delta-\delta_0}
       \norm{\widehat M_{1,n}(\widehat\delta)}
 =O_p(n^{-1}),
\]
and the analogous bound holds in the second stage.
We may therefore replace both projectors in
\eqref{eq:stopped_tangent_scores} by their values at the truths.

The local expansion remainders are also $o_p(n^{-1/2})$.
For example,  \autoref{lem:beta_expansion_sphere} gives
\[
 \sqrt n\norm{\mathcal E_{1n}(\widehat\delta)}
 \le\sqrt n\norm{\widehat\delta-\delta_0}
       \{o_p(1)+C\norm{\widehat\delta-\delta_0}\}
 =o_p(1).
\]
The second-stage remainder has the same bound with the sum of the
two parameter errors and the second-stage uniform $o_p(1)$ derivative error.
Combining the local expansions with
\eqref{eq:first_oracle_expansion} and
\eqref{eq:oracle_score_expansion_sphere} therefore yields
\begin{align*}
 0&=-\frac1n\sum_{i=1}^n\xi_{1i}\eps_{1i}
       +\Phi_1(\widehat\delta-\delta_0)+o_p(n^{-1/2}),\\
 0&=-\frac1n\sum_{i=1}^nP_D^{-1}D_i\xi_{2i}\eps_{2i}
       +\Sigma_{21}(\widehat\delta-\delta_0)
       +\Phi_2(\widehat\beta-\beta_0)+o_p(n^{-1/2}).
\end{align*}
It remains to solve these equations on the tangent spaces.
Since $\widehat\delta$ and $\delta_0$ have unit norm,
\[
 \delta_0^{\top}(\widehat\delta-\delta_0)
 =-\frac12\norm{\widehat\delta-\delta_0}^2=O_p(n^{-1}),
\]
so $\Proj{\delta_0}(\widehat\delta-\delta_0)
 =\widehat\delta-\delta_0+O_p(n^{-1})$.
Also, $\Tinv_{\delta_0}(\Phi_1)\Phi_1=\Proj{\delta_0}$.
Multiplying the first equation by $\Tinv_{\delta_0}(\Phi_1)$
thus gives
\[
 \widehat\delta-\delta_0
 =\frac1n\sum_{i=1}^n
       \Tinv_{\delta_0}(\Phi_1)\xi_{1i}\eps_{1i}
       +o_p(n^{-1/2}),
\]
which is \eqref{eq:firststage_ALR_sphere}.
Using the identical unit-norm argument for $\widehat\beta$ and
multiplying the second equation by $\Tinv_{\beta_0}(\Phi_2)$ gives
\[
 \widehat\beta-\beta_0
 =\Tinv_{\beta_0}(\Phi_2)
   \left\{\frac1n\sum_{i=1}^nP_D^{-1}D_i\xi_{2i}\eps_{2i}
          -\Sigma_{21}(\widehat\delta-\delta_0)\right\}
   +o_p(n^{-1/2}).
\]
Substitution of the first-stage representation proves
\eqref{eq:secondstage_ALR_sphere}, including the negative sign of
the generated-index correction.
\end{proof}

\begin{proof}[Proof of \autoref{cor:joint_clt}]
Stacking \eqref{eq:firststage_ALR_sphere} and
\eqref{eq:secondstage_ALR_sphere} gives
\[
 \sqrt n
 \begin{pmatrix}
  \widehat\delta-\delta_0\\
  \widehat\beta-\beta_0
 \end{pmatrix}
 =\frac1{\sqrt n}\sum_{i=1}^n\varphi_i+o_p(1).
\]
The vectors $\varphi_i$ are i.i.d. By conditional expectation there hold 
$\E[\xi_{1i}\eps_{1i}]=0$ and
$\E[D_i\xi_{2i}\eps_{2i}]=0$, so $\E[\varphi_i]=0$.
Bounded regressors and binary responses, together with the bounded
structural derivatives and nonsingular tangent blocks, give
$\E\norm{\varphi_i}^2<\infty$.
The multivariate central limit theorem and Slutsky's theorem
therefore prove \eqref{eq:joint_clt}.
\end{proof}

\section{Proofs for Feasible Inference}
\label{app:inference}

\begin{lemma}[Residual-weighted derivative agreement]
\label{lem:weighted_extension_agreement}
Under  \autoref{ass:fixed_sampling}, \ref{ass:index_regular},
and \ref{ass:variation}(i), with the smoothness orders used for inference,
\begin{align}
 &[\partial_aF(A_{0i};\delta_0)-F_0'(A_{0i})]\xi_{1i}=0,
 \label{eq:weighted_extension_first}\\
 &[\partial_bG(A_{0i},B_{0i};\delta_0,\beta_0)
                  -\partial_2G_0(A_{0i},B_{0i})]\xi_{2i}=0,
 \label{eq:weighted_extension_second_b}\\
 &[\partial_aG(A_{0i},B_{0i};\delta_0,\beta_0)
                  -\partial_1G_0(A_{0i},B_{0i})]\zeta_{2i}=0.
 \label{eq:weighted_extension_second_a}
\end{align}
The first identity holds almost surely, and the last two hold almost
surely under the law given $D_i=1$.
\end{lemma}

\begin{proof}
At the true directions,
$F(A_{0i};\delta_0)=F_0(A_{0i})$ almost surely and
$G(A_{0i},B_{0i};\delta_0,\beta_0)=G_0(A_{0i},B_{0i})$
almost surely given $D_i=1$.
We apply \eqref{eq:profile_fitted_derivative} with the zero
response $T=0$ to these differences.

For the first stage, take
$m_0(a)=F(a;\delta_0)-F_0(a)$,
$\mathcal X=\sigma(Z_i)$, $J_0=A_{0i}$, $R=W=Z_i$, and
$J_u=Z_i^\top\Retr(\delta_0+uh)$ for
$h\in\mathcal T_{\delta_0}$, with no additional variable $S$.
Then $m_0(J_0)=0$ almost surely and
$\E[T\mid J_u]=0$ for every $u$.
The index path and the $L_2$ continuity of
$\E[Z_i\mid J_u]$ were verified in the proof of
\autoref{prop:primitive_geometry}.
The response-extension bounds in \autoref{ass:index_regular}
and the structural smoothness in \autoref{ass:variation}(i)
give the bounded, Lipschitz first derivative on the required
short segments. Thus \eqref{eq:profile_fitted_derivative} gives
\[
 [\partial_aF(A_{0i};\delta_0)-F_0'(A_{0i})]
 \xi_{1i}^\top h=0
 \quad\text{almost surely}.
\]
Since $\xi_{1i}\in\mathcal T_{\delta_0}$, taking $h$ to be each
column of $Q_{\delta_0}$ proves \eqref{eq:weighted_extension_first}.

For the second stage, work under the law given $D_i=1$ and take
$\mathcal X=\sigma(Z_i,X_i)$.
First use
$m_0(b,a)=G(a,b;\delta_0,\beta_0)-G_0(a,b)$,
$J_0=B_{0i}$, $S=A_{0i}$, $R=W=X_i$, and
$J_u=X_i^\top\Retr(\beta_0+uh)$ for
$h\in\mathcal T_{\beta_0}$.
The required conditional-mean continuity follows from the bounds
for $\mu_2$, as in the primitive-geometry proof.
Since the fitted zero response is identically zero, the same lemma gives
\[
 [\partial_bG(A_{0i},B_{0i};\delta_0,\beta_0)
    -\partial_2G_0(A_{0i},B_{0i})]\xi_{2i}^\top h=0.
\]
Taking the columns of $Q_{\beta_0}$ and using
$\xi_{2i}\in\mathcal T_{\beta_0}$ proves
\eqref{eq:weighted_extension_second_b}.

Finally, use
$m_0(a,b)=G(a,b;\delta_0,\beta_0)-G_0(a,b)$,
$J_0=A_{0i}$, $S=B_{0i}$, $R=W=Z_i$, and
$J_u=Z_i^\top\Retr(\delta_0+uh)$ for
$h\in\mathcal T_{\delta_0}$.
Here the conditional-mean continuity follows from the bounds for
$\nu_2$. The lemma yields
\[
 [\partial_aG(A_{0i},B_{0i};\delta_0,\beta_0)
    -\partial_1G_0(A_{0i},B_{0i})]\zeta_{2i}^\top h=0.
\]
Taking the columns of $Q_{\delta_0}$ and using
$\zeta_{2i}\in\mathcal T_{\delta_0}$ proves
\eqref{eq:weighted_extension_second_a}.
\end{proof}

Define the uniform nuisance rates
\begin{align}
 \iota_{1n}
 &=q_{1n}^{-(s_1-3)}
   +q_{1n}^{9/2}\sqrt{\frac{\log n}{n}}
   +q_{1n}^{6}\frac{\log n}{n}
   +n^{-1/2}+q_{1n}^{-2s_1}+\tau_{1,n},
 \label{eq:iota1n}\\
 \iota_{2n}
 &=q_{2n}^{-(s_2-4)}
   +q_{2n}^{7}\sqrt{\frac{\log n}{n}}
   +q_{2n}^{10}\frac{\log n}{n}
   +n^{-1/2}+q_{1n}^{-2s_1}+q_{2n}^{-2s_2}
   +\tau_{1,n}+\tau_{2,n}.
 \label{eq:iota2n}
\end{align}

\begin{lemma}[Final nuisance fits]
\label{lem:final_nuisance_consistency}
Under the conditions of \autoref{thm:feasible_jacobians} there hold 
\begin{align}
 \max_{1\le i\le n}\bigl\{
 &\abs{\widehat F_i-F_0(A_{0i})}
 +\abs{\widehat F_i^{\prime}-\partial_aF(A_{0i};\delta_0)}
 +\norm{\widehat\mu_{1i}-\mu_1(A_{0i};\delta_0)}\bigr\}
 =O_p(\iota_{1n}),
 \label{eq:final_nuisance_first_rate}\\
 \max_{i:D_i=1}\bigl\{
 &\abs{\widehat G_i-G_0(A_{0i},B_{0i})}
 +\abs{\widehat G_i^{(a)}
                -\partial_aG(A_{0i},B_{0i};\delta_0,\beta_0)}
 \notag\\
 &+\abs{\widehat G_i^{(b)}
                -\partial_bG(A_{0i},B_{0i};\delta_0,\beta_0)}
 +\norm{\widehat\mu_{2i}-\mu_2(A_{0i},B_{0i};\beta_0)}
 \notag\\
 &+\norm{\widehat\nu_{2i}
                -\nu_2(A_{0i},B_{0i};\delta_0,\beta_0)}\bigr\}
 =O_p(\iota_{2n}).
 \label{eq:final_nuisance_second_rate}
\end{align}
Consequently,
\begin{align}
 &\max_i\norm{\widehat\xi_{1i}-\xi_{1i}}=o_p(1),
 \label{eq:xi_delta_uniform}\\
 &\max_{i:D_i=1}
 \left(\norm{\widehat\xi_{2i}-\xi_{2i}}
       +\norm{\widehat\zeta_{2i}-\zeta_{2i}}\right)=o_p(1).
 \label{eq:xi_beta_zeta_uniform}
\end{align}
\end{lemma}

\begin{proof}
We first compare the sample fits with their population sieve
projections at the same candidate parameters.
\autoref{lem:coefficient_concentration} bounds the normalized
coefficient errors by
$O_p(q_{1n}^{3/2}\sqrt{\log n/n}+q_{1n}^3\log n/n)$ in the first
stage and
$O_p(q_{2n}^3\sqrt{\log n/n}+q_{2n}^6\log n/n)$ in the second.
Multiplying these errors by the raw-index derivative envelopes
$q_{1n}^3$ and $q_{2n}^4$ in
\autoref{ass:sieve_stability}(ii) gives
\begin{align}
 &\sup_{\substack{\delta\in\mathcal C_1\\
                  a\in\mathcal S_1(\{\delta\})}}
 \abs{\partial_a\widehat f_n(a;\delta)
                -\partial_a f_{1,n}(a;\delta)}
 =O_p\!\left(q_{1n}^{9/2}\sqrt{\frac{\log n}{n}}
                         +q_{1n}^6\frac{\log n}{n}\right),
 \label{eq:final_fit_stochastic_first_derivative}\\
 &\sup_{\substack{(\delta,\beta)\in\mathcal C_1\times\mathcal C_2\\
       (a,b)\in\mathcal S_2(\{\delta\},\{\beta\})}}
 \norm{\nabla_{a,b}\widehat f_n(a,b;\delta,\beta)
                 -\nabla_{a,b}f_{2,n}(a,b;\delta,\beta)}
 =O_p\!\left(q_{2n}^{7}\sqrt{\frac{\log n}{n}}
                         +q_{2n}^{10}\frac{\log n}{n}\right),
 \label{eq:final_fit_stochastic_second_derivative}
\end{align}
where $f=F$ in the first display and $f=G$ in the second.
The corresponding level envelopes are $q_{1n}$ and $q_{2n}^2$,
so the level errors are smaller by factors $q_{1n}^2$ and
$q_{2n}^2$. These level bounds also apply to the fitted conditional
regressor means. The raw-index derivatives hold the candidate
parameters and normalization matrix fixed, as required in the
statement.

We next compare each population projection with its conditional mean.
For any of the response or regressor conditional means, let
$f_q^J$ be the polynomial approximate in
 \autoref{lem:jackson_approximation}, composed with $t$ in the
raw-index arguments. The difference $f_{j,n}-f_q^J$ is the
population least-squares projection of $f-f_q^J$.
Its normalized coefficient norm equals its $L_2$ norm and is
therefore at most $Cq_{jn}^{-s_j}$. Multiplication by the derivative
envelopes, followed by the simultaneous approximation bound for
$f_q^J$, gives
\begin{align}
 & \sup_{\substack{\delta\in\mathcal C_1\\
                  a\in\mathcal S_1(\{\delta\})}}
 \bigl\{\abs{f_{1,n}(a;\delta)-f(a;\delta)}
       +\abs{\partial_a f_{1,n}(a;\delta)-\partial_a f(a;\delta)}\bigr\}
\lesssim q_{1n}^{-(s_1-3)},
 \label{eq:population_fit_first_derivative}\\
& \sup_{\substack{(\delta,\beta)\in\mathcal C_1\times\mathcal C_2\\
        (a,b)\in\mathcal S_2(\{\delta\},\{\beta\})}}
 \bigl\{\abs{f_{2,n}-f}(a,b;\delta,\beta)
       +\norm{\nabla_{a,b}(f_{2,n}-f)(a,b;\delta,\beta)}\bigr\}
 \lesssim q_{2n}^{-(s_2-4)}.
 \label{eq:population_fit_second_derivative}
\end{align}
For example, the first derivative error in the first stage is at
most of order $(q_{1n}^3q_{1n}^{-s_1}+q_{1n}^{-(s_1-1)})$.
The same calculation with $q_{2n}^4$ gives the second-stage rate.
For the regressor conditional means only the level bounds are needed.

The reported estimates belong to the local neighborhoods with
probability approaching one. We may therefore evaluate all the
preceding uniform bounds at $\widehat\delta$ and
$(\widehat\delta,\widehat\beta)$ and at their observed indices.
To compare these conditional means with their values at the truth,
use the chosen smooth extensions in
 \autoref{ass:index_regular}. For example, its derivative
bounds give
\begin{align*}
 \abs{\partial_aF(\widehat A_i;\widehat\delta)
                 -\partial_aF(A_{0i};\delta_0)}
 &\le C\left(\abs{\widehat A_i-A_{0i}}
                    +\norm{\widehat\delta-\delta_0}\right)\le C\norm{\widehat\delta-\delta_0}.
\end{align*}
 The first-stage levels satisfy the same
bound. The second-stage levels and raw-index derivatives similarly
change by at most
$C(\Vert \widehat\delta-\delta_0\Vert +\Vert \widehat\beta-\beta_0\Vert )$,
uniformly over the observed indices. At the truth, the response
levels equal $F_0(A_{0i})$ and $G_0(A_{0i},B_{0i})$.

By  \autoref{thm:sphere_consistency}, the first-stage parameter
contribution is
$O_p(n^{-1/2}+q_{1n}^{-2s_1}+\tau_{1,n})$, and the joint
contribution is
$O_p(n^{-1/2}+q_{1n}^{-2s_1}+q_{2n}^{-2s_2}
        +\tau_{1,n}+\tau_{2,n})$.
Adding the sample, approximation, and parameter contributions
proves \eqref{eq:final_nuisance_first_rate} and
\eqref{eq:final_nuisance_second_rate} with the stated $\iota_{jn}$.
The sieve growth conditions and $s_1\ge4$, $s_2\ge5$ imply
$\iota_{1n}+\iota_{2n}\to0$.
Finally, $\xi_{1i}=\Proj{\delta_0}\xi_{1i}$ gives
\begin{align*}
 \norm{\widehat\xi_{1i}-\xi_{1i}}
 &\le\norm{\Proj{\widehat\delta}-\Proj{\delta_0}}_{\op}
                 \norm{\xi_{1i}}
       +\norm{\widehat\mu_{1i}-\mu_1(A_{0i};\delta_0)}\\
 &\le4C_Z\norm{\widehat\delta-\delta_0}
       +\norm{\widehat\mu_{1i}-\mu_1(A_{0i};\delta_0)}.
\end{align*}
Taking the maximum proves \eqref{eq:xi_delta_uniform}.
The same argument for $\xi_{2i}$ and $\zeta_{2i}$ proves
\eqref{eq:xi_beta_zeta_uniform}.
\end{proof}

\begin{proof}[Proof of  \autoref{thm:feasible_jacobians}]

We first prove consistency of the three estimated matrices.
 \autoref{lem:final_nuisance_consistency} gives uniform convergence
of the fitted residuals and raw-index derivatives to their population
counterparts. In particular,
\begin{align*}
 \norm{\widehat\Phi_1
       -\frac1n\sum_{i=1}^n\partial_aF(A_{0i};\delta_0)
                         \xi_{1i}\xi_{1i}^{\top}}_{\op}
 &\le\max_i\abs{\widehat F_i^{\prime}-\partial_aF(A_{0i};\delta_0)}
                 \frac1n\sum_{i=1}^n\norm{\widehat\xi_{1i}}^2\\
 &\quad+C\frac1n\sum_{i=1}^n
      \norm{\widehat\xi_{1i}\widehat\xi_{1i}^{\top}
                    -\xi_{1i}\xi_{1i}^{\top}}_{\op}
 =o_p(1).
\end{align*}
For the second term, use
\[
 \norm{\widehat\xi_{1i}\widehat\xi_{1i}^{\top}
                    -\xi_{1i}\xi_{1i}^{\top}}_{\op}
 \le(\norm{\widehat\xi_{1i}}+\norm{\xi_{1i}})
                       \norm{\widehat\xi_{1i}-\xi_{1i}}.
\]
 \autoref{lem:weighted_extension_agreement} implies that the
remaining summand is exactly
$F_0'(A_{0i})\xi_{1i}\xi_{1i}^{\top}$.
The law of large numbers therefore proves
$\widehat\Phi_1\to_p\Phi_1$.
The same product calculation, including both residual factors in
$\widehat\Sigma_{21}$, applies to the selected averages.
The last two identities in
 \autoref{lem:weighted_extension_agreement} replace their extension
derivatives by $\partial_2G_0$ and $\partial_1G_0$.
Since $S_n/n\to_pP_D>0$, the law of large numbers for these selected
averages proves the remaining assertions in
\eqref{eq:Psi_consistency} and \eqref{eq:Sigma_consistency}.

We next prove consistency of the tangent inverses.
For any orthonormal tangent basis $Q_\theta$,
\[
 \Proj{\theta}A\Proj{\theta}+\theta\theta^{\top}
 =(Q_\theta,\theta)
   \begin{pmatrix}
    Q_\theta^{\top}AQ_\theta&0\\0&1
   \end{pmatrix}
   (Q_\theta,\theta)^{\top}.
\]
When the tangent block is nonsingular, inverting this identity gives
\begin{equation}
 \Tinv_\theta(A)
 =\bigl(\Proj{\theta}A\Proj{\theta}
                  +\theta\theta^{\top}\bigr)^{-1}
                  -\theta\theta^{\top}.
 \label{eq:tangent_inverse_basis_free}
\end{equation}
The estimated residuals are tangent to the reported directions,
so $\widehat\Phi_1\widehat\delta=0$ and
$\widehat\Phi_2\widehat\beta=0$ exactly.
The preceding consistency results consequently give
\[
 \widehat\Phi_1+\widehat\delta\widehat\delta^{\top}
 \to_p\Phi_1+\delta_0\delta_0^{\top},
 \qquad
 \widehat\Phi_2+\widehat\beta\widehat\beta^{\top}
 \to_p\Phi_2+\beta_0\beta_0^{\top}.
\]
The two limits are positive definite, with smallest eigenvalues
at least $\min(v_1,1)$ and $\min(v_2,1)$.
Hence the augmented sample matrices, and therefore their tangent
blocks, are positive definite with probability approaching one.
Continuity of matrix inversion in
\eqref{eq:tangent_inverse_basis_free} now proves
\eqref{eq:Jdelta_consistency} and \eqref{eq:Jbeta_consistency}.

\end{proof}

\begin{proof}[Proof of  \autoref{thm:plugin_covariance}]
We first prove \eqref{eq:L2_IF_delta}.
By  \autoref{lem:final_nuisance_consistency},
$\max_i\abs{\widehat\eps_{1i}-\eps_{1i}}=o_p(1)$ and
$\max_i\Vert\widehat\xi_{1i}-\xi_{1i}\Vert =o_p(1)$.
The population residuals are bounded, so their fitted counterparts
are uniformly bounded in probability. It follows that
\begin{align*}
 \max_i\norm{\widehat\xi_{1i}\widehat\eps_{1i}
                         -\xi_{1i}\eps_{1i}}
 \le\max_i\norm{\widehat\xi_{1i}-\xi_{1i}}
                  \max_i\abs{\widehat\eps_{1i}}+\max_i\norm{\xi_{1i}}
                  \max_i\abs{\widehat\eps_{1i}-\eps_{1i}}
 =o_p(1).
\end{align*}
By  \autoref{thm:feasible_jacobians},
\begin{align*}
 \max_i\norm{\widehat\varphi_{1i}-\varphi_{1i}}
 \le\norm{\Tinv_{\widehat\delta}(\widehat\Phi_1)
                  -\Tinv_{\delta_0}(\Phi_1)}_{\op}
           \max_i\norm{\widehat\xi_{1i}\widehat\eps_{1i}}+\norm{\Tinv_{\delta_0}(\Phi_1)}_{\op}
           \max_i\norm{\widehat\xi_{1i}\widehat\eps_{1i}
                            -\xi_{1i}\eps_{1i}}
 =o_p(1).
\end{align*}
This proves the first empirical mean-square bound.

For the second stage, the same residual calculation gives
\[
 \max_iD_i\norm{\widehat\xi_{2i}\widehat\eps_{2i}
                         -\xi_{2i}\eps_{2i}}=o_p(1),
\]
with products defined to be zero for $D_i=0$ as in the main text.
The first-stage conclusion also implies
\begin{align*}
 \max_i\norm{\widehat\Sigma_{21}\widehat\varphi_{1i}
                         -\Sigma_{21}\varphi_{1i}}
 \le\norm{\widehat\Sigma_{21}-\Sigma_{21}}_{\op}
                     \max_i\norm{\widehat\varphi_{1i}}+\norm{\Sigma_{21}}_{\op}
                     \max_i\norm{\widehat\varphi_{1i}-\varphi_{1i}}
 =o_p(1).
\end{align*}
Together with $\widehat P_D^{-1}\to_pP_D^{-1}$, these two bounds
show that the entire bracket in the definition of
$\widehat\varphi_{2i}$ converges uniformly in $i$ to the bracket
in $\varphi_{2i}$. Both brackets are uniformly bounded in
probability. The convergence of
$\Tinv_{\widehat\beta}(\widehat\Phi_2)$ to
$\Tinv_{\beta_0}(\Phi_2)$ therefore gives
$\max_i\norm{\widehat\varphi_{2i}-\varphi_{2i}}=o_p(1)$,
proving \eqref{eq:L2_IF_beta}.

We finally prove \eqref{eq:Vhat_consistency}.
For the stacked vectors, the two mean-square bounds and
Cauchy-Schwarz inequality give
\begin{align*}
 \norm{\frac1n\sum_{i=1}^n
   (\widehat\varphi_i\widehat\varphi_i^{\top}
                          -\varphi_i\varphi_i^{\top})}_{\op}\le
  \left(\frac1n\sum_{i=1}^n
                  \norm{\widehat\varphi_i-\varphi_i}^2\right)^{1/2}
  \left(\frac1n\sum_{i=1}^n
                  (\norm{\widehat\varphi_i}+\norm{\varphi_i})^2\right)^{1/2}
 =o_p(1).
\end{align*}
Since $\E\varphi_i=0$ and $\E\norm{\varphi_i}^2<\infty$,
the law of large numbers gives
$n^{-1}\sum_i\varphi_i\varphi_i^{\top}\to_pV$ and
$n^{-1}\sum_i\varphi_i\to_p0$.
Moreover,
\[
 \norm{\overline{\widehat\varphi}-\frac1n\sum_{i=1}^n\varphi_i}
 \le\left(\frac1n\sum_{i=1}^n
             \norm{\widehat\varphi_i-\varphi_i}^2\right)^{1/2}
 =o_p(1).
\]
Thus $\overline{\widehat\varphi}=o_p(1)$, and
$\widehat V=n^{-1}\sum_i\widehat\varphi_i\widehat\varphi_i^{\top}
-\overline{\widehat\varphi}\,\overline{\widehat\varphi}^{\top}
\to_pV$, as required.
\end{proof}

\begin{proof}[Proof of  \autoref{thm:wald_inference}]
\autoref{cor:joint_clt} gives
$\sqrt n(\widehat\vartheta-\vartheta_0)\Longrightarrow N(0,V)$,
and  \autoref{thm:plugin_covariance} gives
$\widehat V\to_pV$.
For part (i), differentiability of $\mathcal F$ and
$\mathcal F(\vartheta_0)=f_0$ imply
\begin{align*}
 \sqrt n\{\mathcal F(\widehat\vartheta)-f_0\}
 =\partial\mathcal F(\vartheta_0)
          \sqrt n(\widehat\vartheta-\vartheta_0)+o_p(1)\Longrightarrow N\!\left(0,
   \partial\mathcal F(\vartheta_0)V
   \partial\mathcal F(\vartheta_0)^{\top}\right).
\end{align*}
Continuity of $\partial\mathcal F$ also gives
\[
 \widehat{\partial\mathcal F}\widehat V
       \widehat{\partial\mathcal F}^{\top}
 \to_p\partial\mathcal F(\vartheta_0)V
       \partial\mathcal F(\vartheta_0)^{\top}.
\]
The limiting matrix is positive definite by assumption. Its sample counterpart is therefore invertible
with probability approaching one, and Slutsky's theorem applied
to the quadratic form proves \eqref{eq:general_wald_limit}.
For part (ii), take $\mathcal F(\vartheta)=a^{\top}\vartheta$.
Then
$\sqrt n\,a^{\top}(\widehat\vartheta-\vartheta_0)
 \Longrightarrow N(0,a^{\top}Va)$ and
$a^{\top}\widehat Va\to_p a^{\top}Va>0$.
Dividing by the estimated standard deviation proves
\eqref{eq:linear_contrast_normal}.
\end{proof}

\end{document}